\documentclass{aa}

\usepackage{booktabs}
\usepackage{graphicx}
\usepackage{txfonts}
\usepackage{xcolor}
\usepackage{capt-of}
\usepackage{lastpage}
\usepackage{lineno}

\usepackage{braket}
\usepackage{amsmath}
\usepackage{bm}
\usepackage[colorlinks,allcolors=blue]{hyperref}
\usepackage[a]{esvect}
\makeatletter
\renewcommand*\aa@pageof{, page \thepage{} of \pageref*{LastPage}}

\makeatother
\usepackage{amstext}
\usepackage[normalem]{ulem}

\usepackage{tabularx}
\usepackage{array}

\makeatletter
\DeclareRobustCommand*{\fieldName}[1]{\begingroup\@fieldName\scantokens{\texttt{\small {#1}}\noexpand}\endgroup}
\begingroup\lccode`\~=`\_\relax
   \lowercase{\endgroup\def\@fieldName{\catcode`\_=\active \let~\_}}
\makeatother

\newcommand\gaia{\textit{Gaia}\xspace}

\newcommand{\orcit}[1]{\protect\href{https://orcid.org/#1}{\protect\includegraphics[width=8pt]{Figures/orcid.png}}}

\bibpunct{(}{)}{;}{a}{}{,}

\def\ltsim{\ifmmode\stackrel{<}{_{\sim}}\else$\stackrel{<}{_{\sim}}$\fi}

\def\a0{$A_{\rm 0}$}

\def\gmag{$G$\xspace}
\def\gbp{$G_{\rm BP}$}
\def\grp{$G_{\rm RP}$}

\def\apjl{ApJ}\def\apjs{ApJS}\def\ao{Appl.~Opt.}\def\aap{A\&A}

\begin{document}

\title{\gaia Data Release 4: New transiting planet candidates and \gaia's view of known exoplanets}

\author{
A.\ Binnenfeld\thanks{Corresponding author. \email{avrahambinn@gmail.com}}\inst{\ref{inst1}}
\and S.\ Zucker\inst{\ref{inst2},\ref{inst3}}
\and T.\ Mazeh\inst{\ref{inst3}}
\and Y.\ Damerdji\inst{\ref{inst6},\ref{inst9}}
\and M.\ Audard\inst{\ref{inst4}}
\and C.\ Chaudet\inst{\ref{inst:ecogia}}
\and N.\ Chornay\inst{\ref{inst:ecogia}}
\and B.\ Holl\inst{\ref{inst4},\ref{inst:ecogia}}
\and G.~Jevardat~de~Fombelle\inst{\ref{inst:ecogia}}
\and N.\ Mowlavi\inst{\ref{inst4}}
\and L.\ Rimoldini\inst{\ref{inst:ecogia}}
\and K.\ Nienartowicz\inst{\ref{inst:ecogia},\ref{inst:sednai}}
\and P.\ Gavras\inst{\ref{inst:starion}}
\and P.\ Garc\'ia-Lario\inst{\ref{inst:esac}}
\and D.~W.~Evans\inst{\ref{inst5}}
\and M.\ Riello\inst{\ref{inst5}}
\and S.~Shahaf\inst{\ref{inst7}}
\and R.\ I.\ Anderson\inst{\ref{inst8}}
\and L.\ Eyer\inst{\ref{inst4}}
}
\institute{
Institute of Physics, Laboratory of Astrophysics,
\'Ecole Polytechnique F\'ed\'erale de Lausanne (EPFL),
Observatoire de Sauverny, 1290 Versoix, Switzerland
\label{inst1}
\and
Department of Earth and Planetary Sciences,
Tel Aviv University,
Tel Aviv 6997801, Israel
\label{inst2}
\and
School of Physics and Astronomy,
Tel Aviv University,
Tel Aviv 6997801, Israel
\label{inst3}
\and
CRAAG -- Centre de Recherche en Astronomie,
Astrophysique et G\'eophysique,
16340 Algiers, Algeria
\label{inst6}
\and
Institut d'Astrophysique et de G\'eophysique,
Universit\'e de Li\`ege,
19c, All\'ee du 6 Ao\^ut,
4000 Li\`ege, Belgium
\label{inst9}
\and
D\'epartement d'astronomie, Universit\'e de Gen\`eve,
Chemin Pegasi 51, 1290 Versoix, Switzerland
\label{inst4}
\and
D\'epartement d'astronomie, Universit\'e de Gen\`eve,
Chemin d'Ecogia 16, 1290 Versoix, Switzerland
\label{inst:ecogia}
\and
Sednai S\`arl,
Rue des Marbriers 4, 1204 Geneva, Switzerland
\label{inst:sednai}
\and
Starion for European Space Agency (ESA),
Villanueva de la Ca\~nada, Madrid, Spain
\label{inst:starion}
\and
European Space Agency (ESA),
European Space Astronomy Centre (ESAC),
Villanueva de la Ca\~nada, Madrid, Spain
\label{inst:esac}
\and
Institute of Astronomy, University of Cambridge,
Madingley Road, Cambridge CB3 0HA, United Kingdom
\label{inst5}
\and
Max-Planck-Institut f\"ur Astronomie,
K\"onigstuhl 17, 69117 Heidelberg, Germany
\label{inst7}
\and
Institut f\"ur Astrophysik und Geophysik,
Georg-August-Universit\"at G\"ottingen,
Friedrich-Hund-Platz 1, 37077 G\"ottingen, Germany
\label{inst8}
}

\date{Received 26 August 2026 / Accepted 29 November 2026}

\abstract
{
\gaia Data Release 4 (DR4) provides unprecedented epoch photometry across the entire sky. 
Its photometric sensitivity, long baseline, and high angular resolution 
make \gaia a valuable resource for exoplanet-transit studies, despite sparse, irregular sampling.
}
{
We investigate three complementary samples in the \gaia DR4 epoch photometry: sources in the known-planet reference group, previously reported transit-like sources, and newly identified transit-like candidates.
}
{
We first performed a directed search around the published ephemerides of known transiting planets. We then conducted a blind period search on sources supplied by the \gaia variability-classification pipeline, whose development included known transiting-planet examples. The resulting sources were examined using additional \gaia information and, where available, observations from the Transiting Exoplanet Survey Satellite (TESS).
}
{
Our analysis includes 436 sources in the known-planet reference group, providing an empirical characterization of the sensitivity and selection effects of \gaia epoch photometry. Another 355 sources were previously reported as transit candidates, providing complementary information on transit parameters and localization. Among 448 sources without a match in the published transit catalogs, we excluded 86 following additional vetting, leaving 362 candidates. We find repeated transit-like dimming in TESS apertures for
155 candidates (more than 40\%); 52 have adopted periods agreeing
with \gaia within 0.1\%.
}
{
Our results highlight both the capabilities and limitations of \gaia for transit detection. While its sparse sampling often prevents the unique recovery of orbital periods, it enables independent detections of transit signals and extends the temporal baseline available for ephemeris refinement. These properties, together with its high angular resolution and complementary observing strategy, make \gaia a valuable resource for exoplanet detection, validation, and characterization.
}


\titlerunning{\gaia Data Release 4: Transiting planets}
\authorrunning{A. Binnenfeld}

\maketitle
\nolinenumbers

\section{Introduction}
\label{sec:intro}

Among the principal exoplanet detection methods, transit photometry is distinctive because it directly constrains the planetary radius and orbital geometry \citep{2010exop.book...55W}. The detection of the transit of HD~209458~b \citep{2000ApJ...529L..45C, 2000ApJ...529L..41H} demonstrated the power of this approach, opening the way to both detailed characterization of individual systems and statistical studies of planetary populations.

The known population of transiting exoplanets has been assembled from surveys conducted with different instruments, cadences, angular resolutions, and temporal baselines. In particular, the space-based surveys \textit{Kepler} and the Transiting Exoplanet Survey Satellite (TESS) have shaped much of our view of transiting planets: \textit{Kepler} through its long, high-precision monitoring of selected fields \citep{Koch2010,Borucki2010}, and TESS through its nearly all-sky search for transiting planets around bright stars \citep{Ricker2015}. Together with CoRoT \citep{Auvergne2009}, K2 \citep{Howell2014}, and ground-based transit surveys \citep[e.g.,][]{2004PASP..116..266B,2006PASP..118.1407P}, these missions have produced a large and diverse sample of systems for which transits provide planetary radii and orbital ephemerides and identify targets for spectroscopic follow-up \citep[e.g.,][]{2003ApJ...585.1038S}.

Transit detections are inseparable from the observational context in which they were made. The interpretation of both individual candidates and the resulting population depends not only on the shape and depth of the observed transit, but also on the angular resolution of the observations, blending with nearby sources, temporal sampling, and the survey selection function.
Instruments with different designs and survey strategies therefore provide complementary information at the level of both the light curve and the population.

Unlike dedicated transit surveys, the \gaia mission \citep{GaiaCollaboration2016,GaiaCollaboration2023} observes transiting systems with sparse and irregular sampling \citep{2022A&A...663A.101P}. Its observation times are determined by the scanning law, which was optimized for astrometry. At the same time, it provides an all-sky dataset with a long temporal baseline and a source model defined at a substantially higher angular resolution than that of most wide-field transit surveys. \gaia epoch photometry also includes detailed information on the local source environment.

A relevant precedent is the ESA \textit{Hipparcos} mission \citep{1997A&A...323L..49P}, the astrometric predecessor of \gaia. Following the discovery of HD~209458~b, archival \textit{Hipparcos} photometry was found to sample several of its transits. The long temporal baseline between these observations and the discovery data enabled a much improved determination of the orbital period \citep{Robichon2000}.

The feasibility of detecting exoplanetary transits in \gaia photometry has been demonstrated in the discoveries of \gaia-1b and \gaia-2b, showing how planetary transits can indeed be identified in sparsely sampled \gaia epoch photometry \citep{2022A&A...663A.101P,eyer2023}. Related searches have used \gaia data to identify and characterize eclipsing stellar companions \citep{Mowlavi2023}, and have considered the detectability of transiting brown dwarfs \citep{2022A&A...661A.151H}. The synergy between \gaia and TESS has also become increasingly important \citep{2022A&A...667A..14P}: TESS provides high-cadence light curves for large numbers of stars, while \gaia provides the astrometric, photometric, and source-environment information needed to interpret those signals at the level of individual sources.

\gaia Data Release 4 \citep[DR4;][]{DR4-DPACP-297,2026gdr4.reptE....V} allows us to extend these analyses to a substantially larger sample. The DR4 photometric time series span 66 months, from July 2014 to January 2020, and contain on average approximately 70 field-of-view photometric observations per source \citep{DR4-DPACP-255,2026gdr4.reptE..15A}. The release of such epoch photometry for a large number of sources makes it possible to move beyond individual discoveries and examine transiting systems within a uniform \gaia framework. 
In particular, the DR4 data allow the population of known transiting planets to be revisited under the \gaia sampling, while the search for additional transit-like signals both yields systems previously identified as TESS objects of interest (TOIs) and identifies new transit-like signals.

The paper is structured as follows. Section~\ref{sec:Methods} describes the transit-search and validation procedures. Section~\ref{sec:conf} presents the analysis of known transiting planets, Sect.~\ref{sec:tois} examines previously reported candidates and their TESS comparisons, and Sect.~\ref{sec:new} presents the new transiting-planet candidates. Finally, Sect.~\ref{sec:dis} summarizes and discusses our results, and Sect.~\ref{sec:conc} presents our final conclusions. 
Appendix~\ref{appendix_table_planets} identifies all 436 sources in the known-planet reference group and 355 previously reported sources in the updated analysis sample, with one host name or catalog identifier per source, and Appendix~\ref{app:spectroscopic_false_positives} lists sources rejected in the additional analysis. 

\section{Methods}
\label{sec:Methods}

We adapted the transit-search strategy of \citet{2022A&A...663A.101P} to the longer \gaia DR4 time series and a larger source sample. Previously known transiting systems were first used to construct a representative training set. A supervised variability classifier then identified sources with transit-like photometric properties, after which a dedicated period search and visual vetting procedure were applied to the selected light curves.

Searching the full \gaia source catalog for box-shaped transit signals with the box-fitting least squares algorithm \citep[\texttt{BLS};][]{2002A&A...391..369K} would be computationally infeasible. We therefore used the variability classifier to select sources for a dedicated period search. The classifier itself was not treated as evidence for the periodicity or planetary nature of a signal.

The analysis was based on the calibrated \gaia DR4 epoch photometry in the \gmag, \gbp, and \grp\ bands \citep{DR4-DPACP-281,2026dr4reptE...5B}. Measurements in the three bands were normalized and placed on a common scale before being combined for the transit search. Combining the bands increases the number of measurements available for sparsely sampled sources, under the first-order approximation that a planetary transit is achromatic \citep{2002ApJ...580L.171M}. For vetting, we also measured the transit depths separately in $G$, $G_{\rm BP}$, and $G_{\rm RP}$ at the original \gaia period, epoch, and duration. These depths and their uncertainties can be estimated directly from the public epoch photometry (Sect.~\ref{subsec:crossmatch}); their comparison is presented in Sect.~\ref{subsec:new_candidate_population}. Although additional candidates are expected at fainter magnitudes (Sect.~\ref{subsec:future}), we restricted the new-candidate analysis to sources brighter than $G=15$~mag, for reasons of photometric precision and relevance for spectroscopic follow-up.

\subsection{Training set and classifier preselection}
\label{subsec:training_set}

Known transiting planets with detectable \gaia signals provided
training examples of transit morphology, sampling, scatter,
and band-to-band behavior. For the targeted search, we used
TEPCat \citep{Southworth2026}, archived on 1 April 2025,
with 3620 entries associated with 2712 distinct host systems.
Identifiers and classifications were cross-matched against
the NASA Exoplanet Archive \citep{christiansen2025nasa},
which also supplies the reference population in
Sect.~\ref{subsec:known_recovery}.

Following \citet{2022A&A...663A.101P}, we searched within
$\pm3\sigma$ of the published period, epoch, and duration.
Requiring a transit signal-to-noise ratio $\mathrm{S/N}_{\rm T}>6$
(Eq.~\ref{eq:detection_metrics}) and visual acceptance yielded
434 reference hosts. Additional quality cuts were applied during classifier
development \citep{DR4-DPACP-258}.

The DR4 variability-classification pipeline uses \texttt{XGBoost}
one-versus-rest classifiers for 48 classes and class groups,
together with a multiclass model \citep{DR4-DPACP-258,2026gdr4.reptE..15A}. Its training pool contains
approximately one million sources, with model-specific subsets.
Feature families include colors, variability amplitudes,
time-series statistics, period-search and Fourier-model results,
astrometry, and source-environment information
\citep[Sect.~15.4.3.1]{2026gdr4.reptE..15A}.

We used the 7185 sources selected by the classifier for our period search and vetting. For the planetary-transit specific object study (SOS) input, the DR4 CU7 documentation reports
thresholds of 0.8 for \texttt{Ovr(Cv)} and 0.9 for
\texttt{Multiclass(Cv)}, including cross-validation variants for
training sources \citep[Sect.~15.4.4 and Table~15.6]{2026gdr4.reptE..15A}.

The training sample, feature selection, and
validation of the classifier, including its performance on shallow eclipsing
binaries (EBs), will be described by \citet{DR4-DPACP-258}.
Because known transiting planets contributed to classifier
training, the targeted recovery reported here is not an independent
measure of classifier precision or recall. We therefore do not
infer catalog completeness or purity from these recovery results.

\subsection{Transit search and initial candidate selection}
\label{subsec:candidate_selection}

We jointly searched the \gmag, \gbp, and \grp\ time series
using \texttt{SparseBLS} \citep{2021PASP..133b4502P}, an
implementation of \texttt{BLS} \citep{2002A&A...391..369K}
that uses observation times to define trial transit phases,
making it efficient for sparse sampling.
We searched periods of $0.5$--$100$~d with
$\Delta f=10^{-5}\,\mathrm{d}^{-1}$, corresponding to
approximately 50-fold oversampling relative to $1/T$
for $T\simeq2000$~d.
In our \texttt{SparseBLS} search, box boundaries were placed
midway between adjacent folded observations, with
$\tau_{\max}=0.15\,{\rm d}\,(P/{\rm d})^{1/3}$.
Durations therefore depend on the sampling rather than
a fixed grid. We quantified the preferred peak using the signal detection efficiency (SDE)
and the transit S/N,

\begin{equation}
    \mathrm{SDE}
    =
    \frac{\mathrm{SR}_{\mathrm{peak}}-\left\langle\mathrm{SR}\right\rangle}
         {\sigma_{\mathrm{SR}}},
    \qquad
    \mathrm{S/N}_{\mathrm{T}}
    =
    \frac{d}{\sigma_{\mathrm{oot}}}
    \sqrt{N_{\mathrm{it}}},
    \label{eq:detection_metrics}
\end{equation}
\noindent
where $\mathrm{SR}_{\mathrm{peak}}$ is the maximum signal-residue
value, $\left\langle\mathrm{SR}\right\rangle$ is its mean over the
periodogram, $\sigma_{\mathrm{SR}}$ is the corresponding standard
deviation, and $d$ is the fit transit depth.
We calculated $\sigma_{\mathrm{oot}}$ as the unweighted sample
standard deviation of the input magnitudes outside the fit
transit box.
$N_{\mathrm{it}}$ counts individual in-transit measurements,
including separate measurements in different bands.
We applied no explicit correction for time-correlated noise or correlations
between bands.

The initial new-candidate selection required $S/N_{\rm T}\geq7$
and at least three sampled transit events in the cleaned
$G$-band photometry, with no SDE or transit-depth threshold.
After catalog cross-matches identified previously reported
systems, 448 sources remained in the new-source group. Sources already identified as known systems or TOIs were retained independently of the new-candidate selection requirements. We used the pipeline
period, epoch, and duration to identify in-transit measurements.
We used the CU7-cleaned, recomputed field-of-view $G$
photometry described in
\citet[Sect.~15.2.3.2]{2026gdr4.reptE..15A},
with no additional quality-flag cuts.
An event was counted if its median flux deficit exceeded $5\sigma_G$, where $\sigma_G=1.4826\,\mathrm{MAD}(F_{G,\mathrm{oot}})$,
with MAD denoting the median absolute deviation from the median.
We required at least ten out-of-transit
measurements and at least one such measurement between
successive counted events.
The fit parameters describe a periodic box, as the sparse
sampling generally cannot independently constrain detailed
transit geometry or limb darkening.

The lower threshold used for known planets reflects the
availability of external ephemerides and independent confirmation.
For new candidates, the significance and sampled-event requirements
were combined with visual inspection and served as operational
selection criteria rather than calibrated false-alarm probabilities.

\subsection{Candidate vetting and period selection}
\label{subsec:candidate_vetting}

All selected sources were visually inspected by one author
and either accepted or rejected based on the selection criteria
and the morphology of the transit-like signal. We examined
the unfolded and folded light curves, the \texttt{SparseBLS}
periodogram, and the temporal and phase distribution of dimming
measurements. The inspection considered the sampling and
consistency across bands, as well as possible alternatives such as
long-term variability, isolated artifacts, deep or V-shaped
eclipses, and secondary eclipses. We applied stricter
significance requirements to new candidates than to known planets,
allowing known
systems with visible signals to be retained below the full
new-candidate thresholds.

The retained sources remain transit-like candidates:
EBs, stellar variability, and chance alignments
of sparse measurements can produce false positives.
Compared with wide-field surveys, the higher angular
resolution of \gaia substantially reduces confusion with resolved
neighbors. Unresolved blends remain possible, particularly
with the wider blue photometer (BP) and red photometer (RP) windows. We therefore examined neighbors
and astrometric indicators of blending or multiplicity.

The periods, epochs, depths, and durations derived from \gaia
are preliminary estimates for catalog characterization
and follow-up selection. Precise ephemerides and event
geometries might require additional observations and individual modeling.

\begin{figure}
\centering
  \includegraphics[width=\hsize]{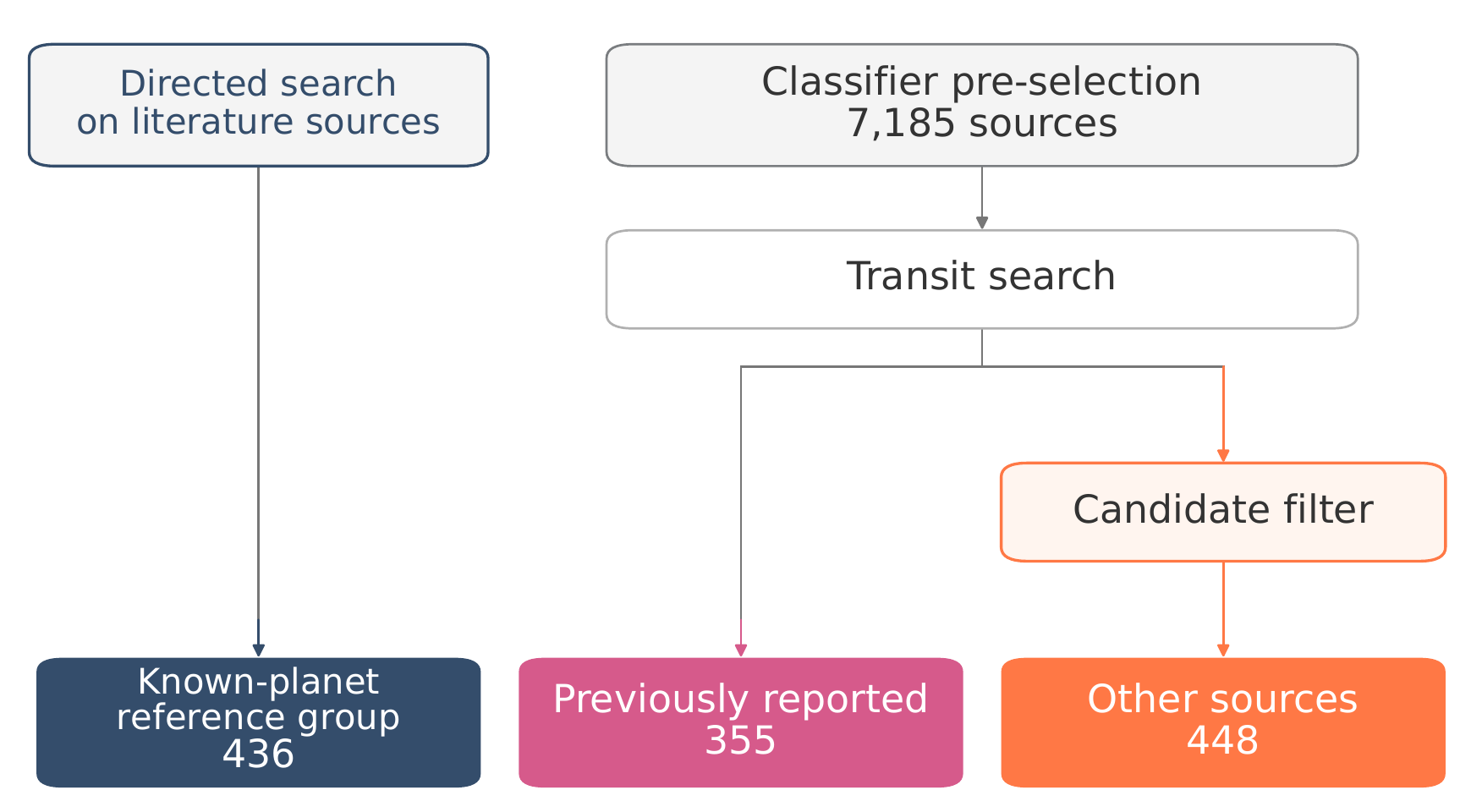}
  \caption{Construction of the analysis sample. The known-planet reference group includes all 232 sources from the training reference list that are absent from the official transit table.}
  \label{fig:funnel}
\end{figure}

\subsection{Cross-matching and final catalog}
\label{subsec:crossmatch}

Each \gaia source was assigned to one of three mutually exclusive groups. The known-planet reference group contains hosts associated with a confirmed transiting planet and all 232 training-reference sources absent from the official transit table. Among the remaining sources, previously reported candidates or transit-like
detections in the catalogs listed below were assigned to the
previously reported group. Sources without a match in these catalogs were classified as new transit-like candidates.

The known-planet reference group is based on the TEPCat
snapshot of 1 April 2025. Later confirmations did not change
table membership; the confirmation of TOI-4492~b
\citep{LilloBox2026} is noted in
Sect.~\ref{subsec:toi_rv_flags}, while its original
assignment in Table~A.1 is retained.

We cross-matched the sample against the TOI list
\citep{Guerrero2021} and the list of community TESS objects of interest (CTOIs) available through
ExoFOP,\footnote{\url{https://exofop.ipac.caltech.edu/tess/}}
the DIAmante \citep{Montalto2020,Montalto2023},
DTARPS \citep{Melton2024}, quick-look pipeline (QLP) \citep{Kunimoto2022}, and
RAVEN \citep{Lafarga2026} catalogs, the candidate lists of
\citet{Olmschenk2021} and \citet{Salinas2025}, the \gaia DR3 planetary-transit catalog \citep{eyer2023}, and the
\gaia DR3 EB catalog \citep{Mowlavi2023}.
Matches were checked using both source identifiers and sky positions.
\gaia source identifiers can change between releases, so cross-release
matches require position and identifier checks.

The full analysis sample considered in this work contains
1239 sources: 436 sources in the known-planet reference group, 355 sources
with previously reported candidates or transit-like detections,
and 448 other sources. The latter include 362 retained candidates and 86 sources excluded following catalog
checks and additional vetting described in Sect.~\ref{sec:new}. The analysis sample also includes 232 sources from the original
reference list that are absent from the
\texttt{gaiadr4.vari\_planetary\_transit} table in the ESA \gaia
Archive; all 232 are included in the known-planet reference group. The transit table therefore contains 1007 of the 1239 sources,
including all 448 in the new-candidate group. 

\begin{figure*}
  \centering
  \includegraphics[width=0.85\textwidth]{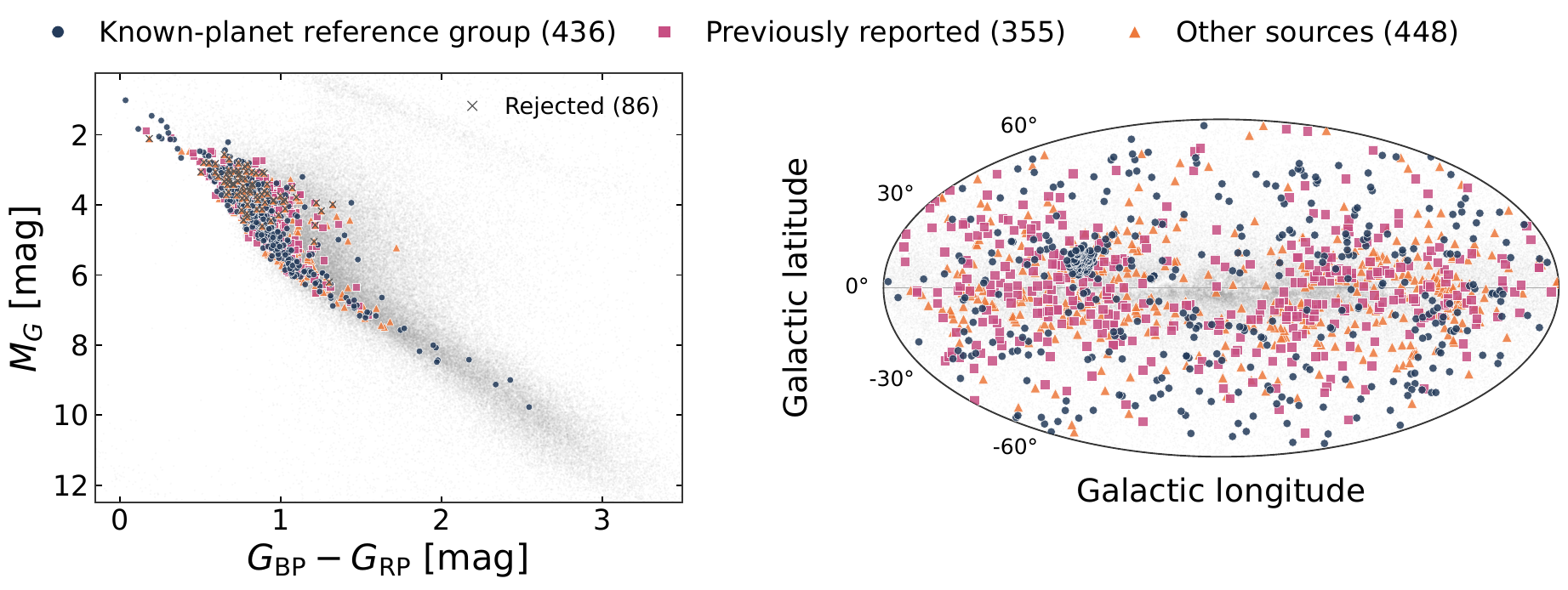}
  \caption{
  Color--magnitude diagram (left) and Galactic sky distribution
  (right) of the analysis sample.
  Markers distinguish the known-planet reference group (436),
  previously reported candidate or detection hosts (355),
  and other sources (448). Gray crosses in the CMD mark rejected sources in the latter group.
  The gray background shows a comparison sample of \gaia DR4
  sources selected with $\varpi > 0.2$~mas,
  $\varpi/\sigma_\varpi > 5$, and $3 \leq G \leq 21$~mag.
  }
  \label{fig:cmd}
\end{figure*}

Figure~\ref{fig:funnel} summarizes the construction of the full analysis sample. Figure~\ref{fig:cmd} shows the resulting population in a color--magnitude diagram (CMD) and its distribution across the sky.

The \texttt{gaiadr4.vari\_planetary\_transit} table in the
ESA \gaia Archive\footnote{\url{https://gea.esac.esa.int/archive/}}
\citep{DR4-DPACP-209,2026gdr4.reptE..23D} contains one row per
source, with source and processing-solution identifiers,
transit epoch, period, depth, duration, and the number of
in-transit measurements. Epochs are expressed as
$\mathrm{BJD(TCB)}-2455197.5\,\mathrm{d}$, where BJD is the
barycentric Julian date and TCB is the barycentric coordinate
timescale; periods and durations are in days, and depths
in millimagnitudes. The \texttt{num\_in\_transit} field counts
individual measurements across the combined $G$, $G_{\rm BP}$,
and $G_{\rm RP}$ series, rather than distinct transit events.
These are preliminary parameters derived from \gaia photometry.

Formal uncertainties on the original periods and reference epochs are
unavailable in the SOS outputs. Sparse sampling and competing aliases
can limit the use of these ephemerides for follow-up scheduling.

The public epoch photometry and quality flags allow readers to calculate
band depths, event counts, and the other photometric diagnostics used here.
The \texttt{source\_id} links the transit table to \texttt{gaia\_source}
for positions and mean photometry and to the epoch-photometry service
for individual measurements. For an ephemeris $(P,t_0,\tau)$, the event index is
$n_i=\operatorname{round}[(t_i-t_0)/P]$ and observations are in transit when
$|t_i-t_0-n_iP|<\tau/2$. Fitting an out-of-transit level and a box depth
in each band gives separate depths and uncertainties at that ephemeris.
Distinct $n_i$ values in $G$ count sampled events; the significance and
gap requirements are given in Sect.~\ref{subsec:candidate_selection}.
Shifting the window by half a period or splitting events by parity gives
secondary-eclipse and odd--even tests where the coverage is sufficient.

Stellar parameters can be used to estimate companion radii as described
in Sect.~\ref{subsec:new_candidate_population}. A new ephemeris fit also
allows transit-time predictions, $t_N=t_0+NP$, with uncertainty
$\sigma^2(t_N)=\sigma^2(t_0)+N^2\sigma^2(P)+2N\operatorname{Cov}(t_0,P)$.
This uncertainty applies to the fit solution and selected period alias.
Comparisons with TESS require a common barycentric timescale
(Sect.~\ref{subsec:toi_parameter_agreement}).

\subsection{\gaia radial-velocity validation}
\label{subsec:rvs}

We used epoch radial-velocity (RV) measurements from the \gaia Radial Velocity
Spectrometer \citep[RVS;][]{Cropper2018,Katz2023} as an
independent diagnostic of the photometric candidates.
The inputs were per-transit
\texttt{EPOCH\_PARAMETERS\_RVS\_SINGLE} measurements with finite
values and positive uncertainties, rather than combined
catalog RVs. We searched for RV variability using weighted
generalized Lomb--Scargle periodograms \citep[GLS;][]{GLSpaper}
over 0.8--100~d, treating Baluev false-alarm probabilities (FAPs)
as diagnostics rather than applying a uniform acceptance threshold.
We folded the RVs using the pipeline photometric ephemerides.
For source screening, we excluded measurements deviating by more than
$8\sigma$ from the median, using the standard deviation when the MAD
was zero. We retained the full series if fewer than four measurements
remained.
For the GLS FAPs in Sect.~\ref{subsec:toi_rv_flags} and the candidate
sensitivity calculations in Sect.~\ref{subsec:new_candidate_population}, we
used all valid unique epochs without clipping, except for TOI-6115, for which one extreme outlier was removed.

Most planetary reflex signals lie below the RVS sensitivity,
although massive short-period planets can be detectable.
Variability at the photometric period or its aliases can therefore
indicate a stellar or substellar companion
\citep{2023A&A...674A..34G,2025A&A...693A.124G}.
Sparse sampling, measurement errors, and template selection
can also produce spurious or aliased solutions
\citep{Katz2023,Bashi2022}. An RV non-detection therefore
does not exclude a massive companion. Individual results
are discussed with the corresponding source populations.

\section{Known-planet reference group}
\label{sec:conf}

The known-planet search provided examples for classifier
development, an empirical view of transit detectability,
and source identifications for independent studies. The extended baseline
between \gaia and dedicated surveys can also support ephemeris
refinement and transit-timing studies. The reference analysis
contains 436 sources in the known-planet reference group, including the training-reference sources defined in Sect.~\ref{subsec:crossmatch}. The directed search used literature ephemerides and less
restrictive significance requirements than the new-candidate search
(Sect.~\ref{subsec:training_set}).

\subsection{Reference sample and representation}
\label{subsec:known_recovery}

The reference sample was constructed using the procedure described in Sect.~\ref{subsec:training_set}. The analysis sample contains one entry per source, but a source may host several confirmed planets. We therefore evaluated host-star properties at the source level and planetary properties at the planet level.

Of the 3573 confirmed transiting-planet hosts in the NASA
reference sample with an identified \gaia counterpart,
422 are represented in our analysis sample, corresponding to approximately 12\%. At the planet level, these represented hosts contain 531 of the 4679 evaluable confirmed transiting planets, corresponding to approximately 11\%. Since known planets contributed to classifier training and were searched for using prior ephemerides and less restrictive thresholds, these fractions measure representation in the analysis sample rather than blind-search completeness.

\begin{figure*}
\centering
  \includegraphics[width=\hsize]{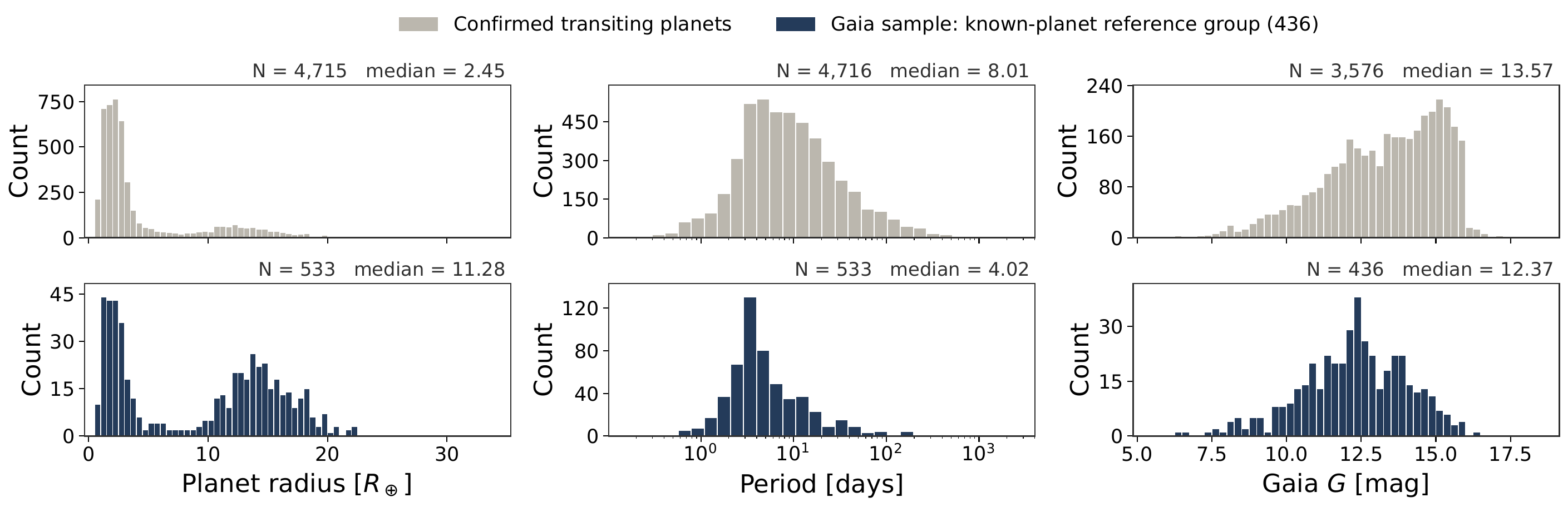}
  \caption{Comparison between the population of confirmed transiting planets in the NASA Exoplanet Archive and the subset of hosts in our reference analysis sample, using literature values. The upper row shows the reference population and the lower row the \gaia sample. The panels show planetary radius, orbital period, and host \gaia $G$ magnitude. In multiplanet systems, each planet contributes to the radius and period distributions, whereas each host contributes only once to the magnitude distribution. Only objects with an available value for the relevant parameter are included.}
  \label{fig:known_planets_population_comparison}
\end{figure*}

The 436-source known-planet reference group includes systems listed
in TEPCat \citep{Southworth2026}, but retains five entries that should
not be classified as confirmed planet hosts:
EPIC~219388192 and TOI-3755 host brown dwarfs
\citep{Nowak2017EPIC219388192,Vowell2025TOI3755};
KELT-25 and TOI-4081 have uncertain planetary classifications
\citep{RodriguezMartinez2020KELT25,Heidari2025TOI4081};
and TOI-1113, labeled as a false positive (FP) in Table~A.1, was mistakenly associated
with the neighboring confirmed host HD~207496 (TOI-1099)
\citep{Barros2023HD207496}.
The remaining 431 entries are confirmed planetary systems, including
nine listed in TEPCat but absent from the adopted NASA reference sample.

\subsection{Empirical selection effects}
\label{subsec:known_selection}

Figure~\ref{fig:known_planets_population_comparison} compares the properties of the represented systems with those of the underlying population of confirmed transiting planets. The differences are substantial. The median planet radius is $11.28\,R_{\oplus}$ for planets around represented hosts, compared with $2.45\,R_{\oplus}$ in the reference population. The corresponding median orbital periods are $4.02$ and $8.01$~d, while the represented hosts are also systematically brighter, with median $G=12.37$~mag compared with $G=13.57$~mag for the reference hosts.

\begin{figure}
\centering
  \includegraphics[width=0.9\hsize]{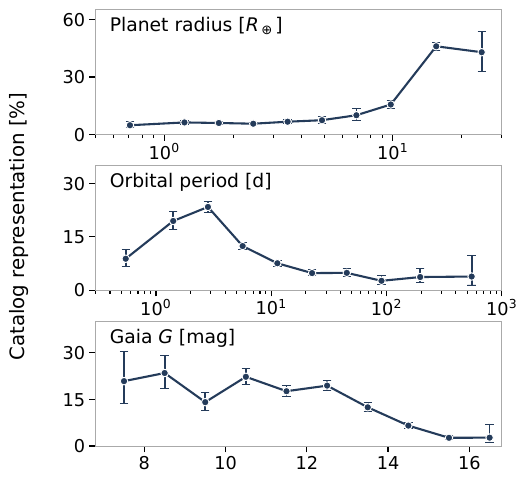}
  \caption{Representation fraction of known transiting systems in the reference analysis sample
as a function of planet radius, orbital period, and host-star \gaia $G$
magnitude, from top to bottom. Error bars show 68\% Wilson confidence
intervals. Bins with fewer than 20 reference objects are omitted.
The vertical scales differ between panels.}
  \label{fig:known_representation_1d}
\end{figure}

Figure~\ref{fig:known_representation_1d} shows the analysis-sample
representation fraction versus planet radius, period, and
host magnitude. The strongest dependence is on radius:
representation is below approximately 10\% for planets smaller
than several Earth radii and exceeds 40\% in the largest-radius
bins, consistent with the increase in transit depth with
the square of the planet-to-star radius ratio. Representation declines
toward fainter hosts, particularly beyond $G\simeq13$~mag,
as photometric precision decreases \citep{Hodgkin2021}.
It peaks at orbital periods of a few days and is lower at
shorter and longer periods.

\begin{figure}
\centering
  \includegraphics[width=0.9\columnwidth]{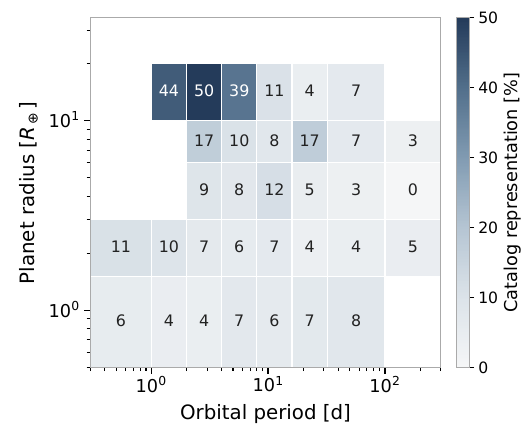}
  \caption{Representation fraction of known transiting planets in the orbital-period--planet-radius plane. Each cell gives the fraction of confirmed planets whose host star is in our reference analysis sample. Only bins containing at least 20 evaluable planets are shown.}
  \label{fig:known_representation_period_radius}
\end{figure}

The period dependence is also coupled to planet radius.
Figure~\ref{fig:known_representation_period_radius} shows
representation approaching 50\% for giant planets on orbits
of a few days, but only a few percent for smaller planets
across most periods. These trends reflect the combined effects
of transit depth and duration, host brightness, photometric
precision, the number and timing of sampled transits, and
the analysis-sample selection. They characterize the adopted
procedure rather than an independently calibrated completeness.

\subsection{Recovery of the parameters of known transiting planets}
\label{sec:known_recovery}

We tested transit recovery for 434 known hosts in two ways: a targeted search
around published periods, epochs, and durations, and a blind
search without prior transit parameters. These tests distinguish
between detecting a known signal and recovering its parameters
independently.

\begin{figure}
\centering
\includegraphics[width=0.9\columnwidth]{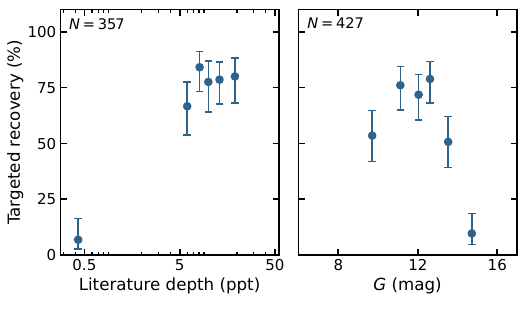}
\caption{Targeted recovery fraction at $\mathrm{S/N}_{\rm T}>6$
versus literature transit depth (left) and \gaia $G$ magnitude
(right). 
Points mark bin medians,
and error bars show 95\% Wilson intervals.}
\label{fig:targeted_recovery_depth_g}
\end{figure}

With the expected timing supplied, 242 of the 427 sources
with usable ephemerides satisfy $\mathrm{S/N}_{\rm T}>6$
(56.7\%). Figure~\ref{fig:targeted_recovery_depth_g} shows
the dependence on literature depth and \gaia $G$ magnitude.
Prior ephemerides similarly enabled transit recovery in
\textit{Hipparcos} photometry \citep{Robichon2000}.
Because external ephemerides also helped define our sample,
these fractions describe targeted recovery within it,
not independent blind-search completeness.

We then performed a blind \texttt{BLS} search using only the combined $G$, $G_{\rm BP}$, and $G_{\rm RP}$ epoch photometry. The search covered periods between 0.5 and 100~d on a uniform frequency grid and did not use literature information on the period, transit epoch, or duration. This separate recovery experiment used \texttt{Astropy BLS}
with 28 logarithmically spaced trial durations from 0.010 to
2.0~d, restricted to $0.003\leq T_{\rm dur}/P\leq0.12$,
and phase oversampling of 10. Literature information was introduced only after the search to evaluate the recovered solutions.

\begin{figure*}
\centering
  \includegraphics[width=1\hsize]{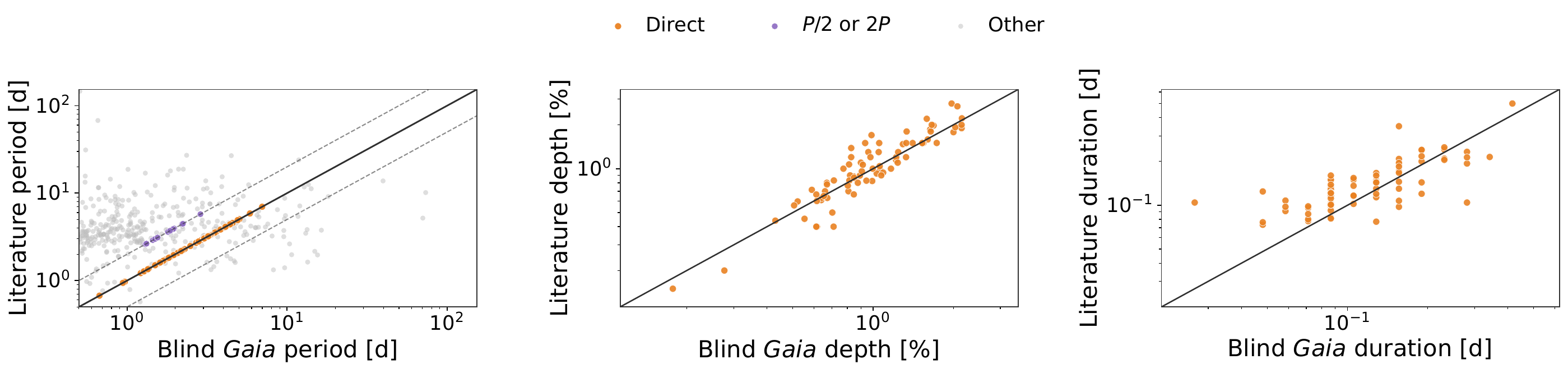}
  \caption{Blind recovery of the transit parameters of known transiting planets using only \gaia epoch photometry. Left: Orbital period obtained from the blind \texttt{BLS} search compared with the literature period. Orange points indicate direct period recoveries and purple points indicate half- or double-period aliases; gray points show the remaining solutions. The solid line marks equality and the dashed lines indicate $P/2$ and $2P$. Middle and right: Recovered transit depth and duration, respectively, for systems with a direct period recovery. The solid lines indicate equality.}
  \label{fig:known_blind_recovery}
\end{figure*}

A blind solution was considered a direct period recovery when it agreed with the literature period to within 0.1\%. Approximately 18\% of the evaluable systems satisfy this criterion, increasing to approximately 21\% when the common $P/2$ and $2P$ aliases are included. Figure~\ref{fig:known_blind_recovery} shows the resulting parameter comparison. The period panel illustrates the difficulty of uniquely identifying the orbital period from sparse photometry, with many systems producing alternative \texttt{BLS} solutions.
For systems in which the period is recovered directly, however, the inferred transit depths agree closely with the literature values, whereas the recovered durations show greater scatter and discretization. The finite duration grid contributes to this discretization.
Tests on a subset showed that finer duration sampling can slightly
change some recovery classifications; the quoted blind-recovery
fractions therefore refer to the adopted grid.

\begin{figure}
\centering
  \includegraphics[width=0.9\hsize]{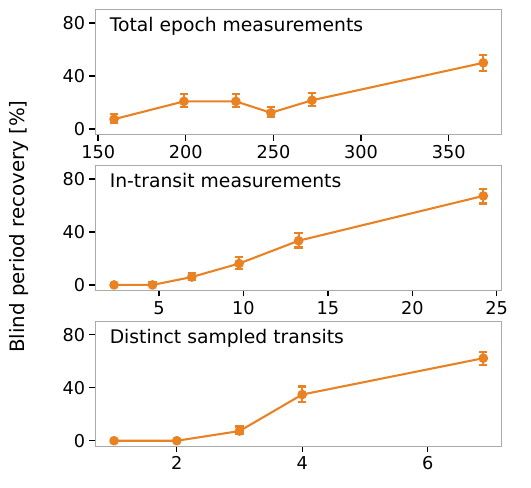}
  \caption{Dependence of blind period recovery on the \gaia sampling.
From top to bottom, the panels show the recovery fraction as a function
of the total number of epoch measurements, the number of measurements
within transit, and the number of distinct sampled transit events.}
  \label{fig:known_blind_sampling}
\end{figure}

Blind period recovery depends weakly on the total number
of epoch measurements in the one-dimensional comparison,
but strongly on the number of in-transit measurements and
distinct sampled events (Fig.~\ref{fig:known_blind_sampling}).
One or two events can reveal dimming at a supplied ephemeris
while remaining insufficient to determine the period
independently.

To test the role of the \gaia scanning law, we examined the recovery fraction as a function of ecliptic latitude. The recovery fraction varies with absolute ecliptic latitude, peaking at intermediate $|\beta|$ values, where the number of epoch measurements is also largest. This variation is largely accounted for by the sampling itself, and no clear residual effect of latitude remains once the number and cadence of the observations are considered.

\begin{figure}[t]
\centering
  \includegraphics[width=0.9\columnwidth]{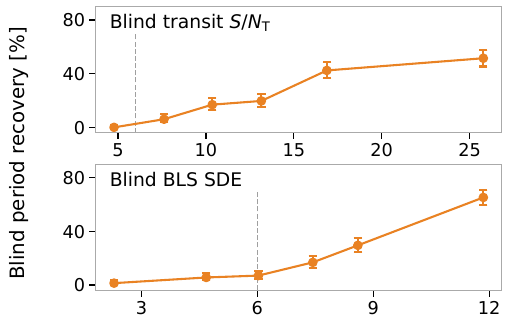}
  \caption{Reliability of the blind period solution as a function of signal
significance. The panels show the fraction of systems recovered at the
literature period, $P/2$, or $2P$, as a function of transit $\mathrm{S/N}_{\rm T}$
(top) and \texttt{BLS} SDE (bottom). Dashed lines mark a value of 6.}
  \label{fig:known_blind_significance}
\end{figure}

We also examined how period recovery depends on the significance of the blind \texttt{BLS} solution. The period-recovery fraction increases strongly with both $\mathrm{S/N}_{\rm T}$ and the \texttt{BLS} SDE, reaching approximately 52\% and 65\%, respectively, in the highest-significance bins (Fig.~\ref{fig:known_blind_significance}). Thus, although sparse \gaia sampling frequently admits competing aliases, a prominent blind \texttt{BLS} solution is substantially more likely to trace the true orbital period.

\subsection{Noteworthy RV systems}
\label{subsec:known_rvs}

The known-planet reference group was also included in the \gaia RV validation described in Sect.~\ref{subsec:rvs}. Two particularly illustrative cases are WASP-18~b and KELT-24~b, for which the \gaia epoch RVs recover the expected stellar reflex motion at high significance. For both systems, we fixed the orbital period and mid-transit epoch to the literature ephemeris and fit a circular, phase-locked sinusoidal model to the \gaia RV measurements. 

\begin{figure}
\centering
  \includegraphics[width=1\hsize]{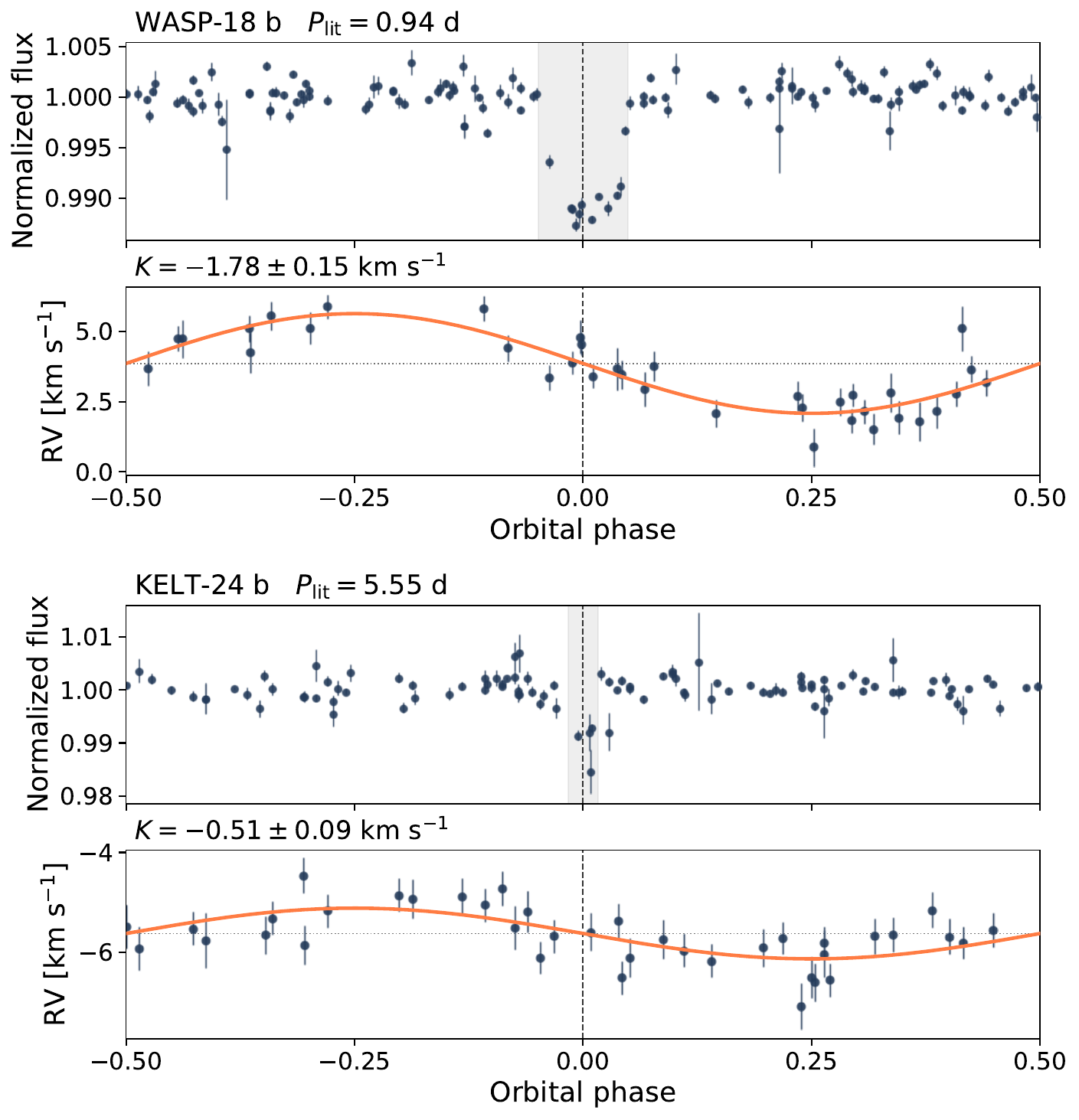}
    \caption{Phase-folded \gaia photometry and RVs for WASP-18~b
    (upper pair) and KELT-24~b (lower pair). Each pair shows
    normalized $G$-band photometry above the epoch RVs.
    Orange curves are circular, phase-locked fits at the literature period and transit epoch.
    The fit amplitudes agree with the
    literature measurements.}  \label{fig:known_planet_rv_recovery}
\end{figure}

The resulting folded photometry and RV curves are shown in Fig.~\ref{fig:known_planet_rv_recovery}. For WASP-18~b, the \gaia RVs yield a signed semi-amplitude of $K_{\rm Gaia}=-1.78\pm0.15$~km\,s$^{-1}$, corresponding to a $12.2\sigma$ detection. Its absolute amplitude agrees with the literature value of $1.8167\pm0.0019$~km\,s$^{-1}$ \citep{2010A&A...524A..25T}. For KELT-24~b, we obtain $K_{\rm Gaia}=-0.51\pm0.09$~km\,s$^{-1}$, a $5.5\sigma$ detection, likewise consistent with the literature value of $0.4491^{+0.0072}_{-0.0077}$~km\,s$^{-1}$ \citep{Giovinazzi2024}. These examples demonstrate that, for sufficiently massive short-period planets with adequate RVS sampling, the \gaia epoch data can recover planetary-scale Doppler signals in addition to the photometric transit.

\section{Previously reported candidates}
\label{sec:tois}

Our sample includes 355 previously reported hosts: 346 with TESS-based
candidate or transit-like detections and nine additional \gaia DR3 transit
candidates. The comparisons with TESS below use the 346-source subset.
Their \gaia parameters were derived independently from
\gaia photometry and are generally less precise and reliable
than the TESS estimates.

\begin{figure*}
\centering
  \includegraphics[width=\hsize]{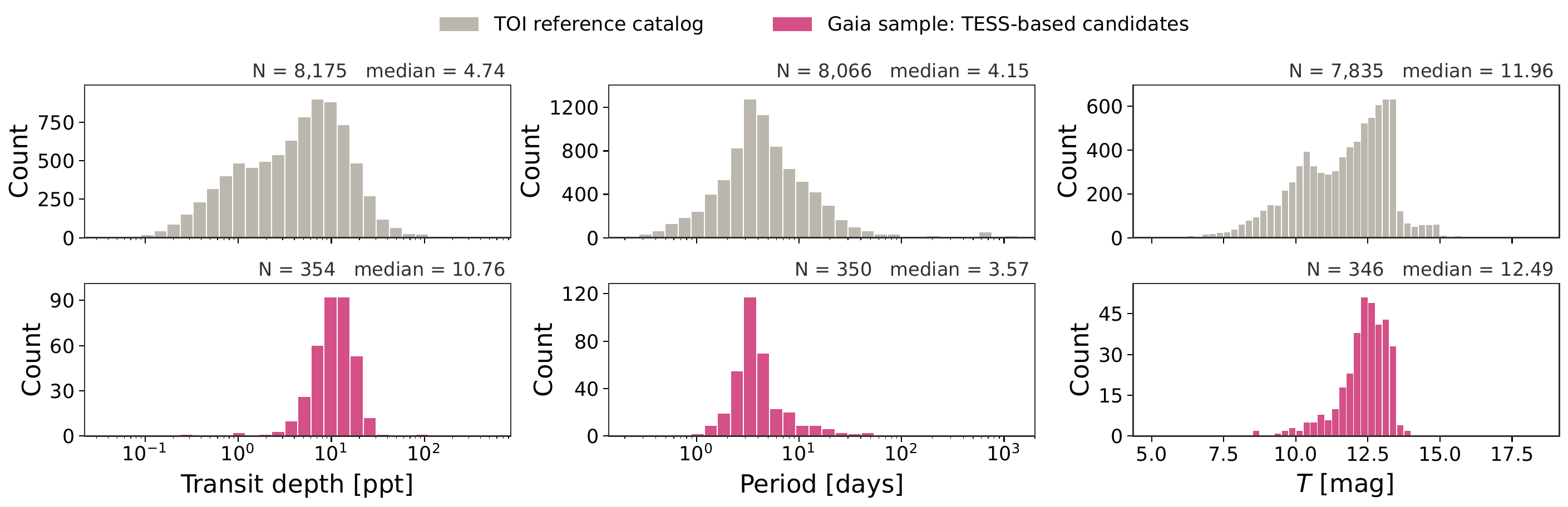}
    \caption{Comparison between the TOI catalog (top row) and the TESS-based candidates associated with the 346 sources in our sample (bottom row), using TOI, CTOI, and RAVEN catalog values.
    The panels show transit depth, orbital period, and TESS magnitude.
    The depth and period distributions count catalog entries; the magnitude distribution counts unique hosts.}
\label{fig:tois_population_comparison}
    
\end{figure*}

Figure~\ref{fig:tois_population_comparison} compares these TESS-associated
sources with the full TOI population using external
TOI, CTOI, and RAVEN values \citep{Guerrero2021,Lafarga2026}.
The TOI and CTOI lists were downloaded from ExoFOP on
13 November 2026. The \gaia sample has deeper transits
(median 10.76 versus 4.74 parts per thousand), somewhat shorter periods
(3.57 versus 4.15~d), and slightly fainter hosts
($T=12.49$ versus 11.96~mag). The period distributions
nevertheless overlap substantially. These differences reflect
the combined TESS catalog selection and \gaia sampling
and sensitivity.

\subsection{Agreement with TESS transit parameters}
\label{subsec:toi_parameter_agreement}

\begin{figure*}
\centering
  \includegraphics[width=\hsize]{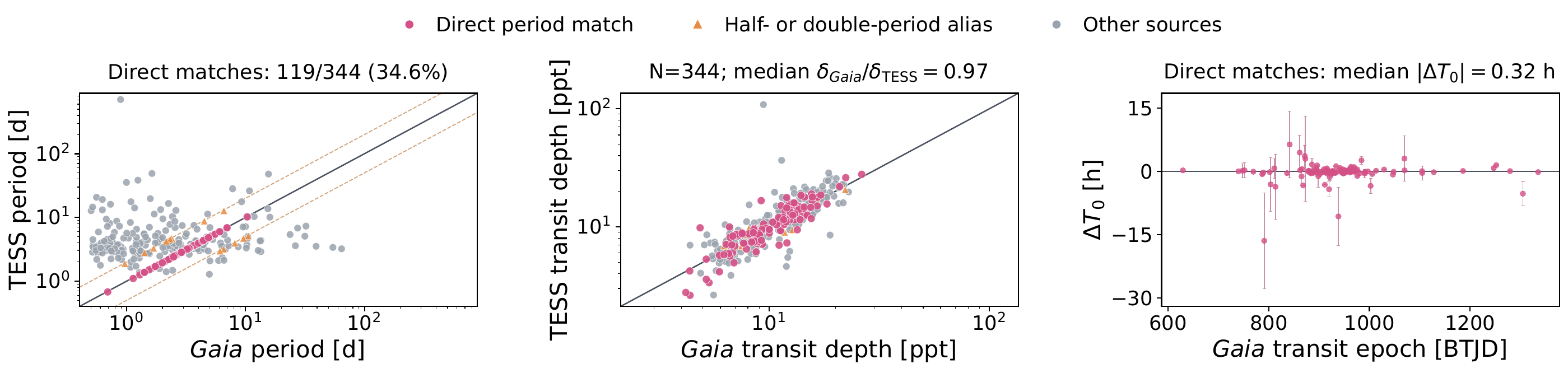}
    \caption{Comparison of \gaia and TESS-based transit parameters for the 346 TESS-associated previously reported sources. Left: Orbital period measured by \gaia versus the TESS period. Pink, orange, and gray points show direct period matches, half- or double-period aliases, and the remaining sources, respectively. The dashed lines indicate the half- and double-period aliases. Middle: \gaia transit depth versus the TESS transit depth. The solid black line marks equality. Right: Transit epoch residual, $\Delta T_0=T_{0,\rm Gaia}-T_{0,\rm TESS}$. The horizontal line marks zero residual.} \label{fig:toi_gaia_tess_parameter_comparison}
\end{figure*}

We compared the orbital period, transit depth, and reference transit epoch derived from the \gaia photometry with the corresponding values in the TOI, CTOI, and RAVEN catalogs. We used one entry per host, keeping the previous TOI association where available and otherwise selecting the first numbered entry. Figure~\ref{fig:toi_gaia_tess_parameter_comparison} shows the 344 sources with both period and depth measurements.

We defined period agreement as a difference of less than 0.1\% of the TESS-based period. Under this criterion, 119 sources (34.6\%) show direct period agreement. Of the remaining sources, eight have half the reported period, five have twice the period, and 212 have other solutions. Among the systems with direct period agreement, the median absolute relative period difference is only 0.0032\%. The transit depths also show good agreement, with $\mathrm{median}(\delta_{\rm Gaia}/\delta_{\rm TESS})=0.97$ for the full sample and 1.01 for the direct period matches.

To compare the transit epochs, we converted the ephemerides to barycentric dynamical time (TDB) and propagated the TESS-based ephemeris to the transit nearest the \gaia reference epoch. We express these epochs as $\mathrm{BTJD}=\mathrm{BJD}_{\mathrm{TDB}}-2457000$. The median absolute residual is 0.33~h for direct period matches, 31.36~h for half-period aliases, 0.45~h for double-period aliases, and 22.72~h for the remaining solutions.

The right panel of Fig.~\ref{fig:toi_gaia_tess_parameter_comparison} shows the 115 direct matches with available catalog uncertainties. Their median absolute timing residual is 0.32~h, compared with a median propagated TESS-based uncertainty of 0.15~h. For 76 of these sources, the residual is within three times the propagated uncertainty. We assumed zero period--epoch covariance, which is not provided in the catalogs. The error bars include only the TESS-based uncertainties, as the original \gaia uncertainties are unavailable.

\subsection{RV flags and noteworthy cases}
\label{subsec:toi_rv_flags}

We assessed possible massive companions individually, using
the RV variability, its relation to the photometric ephemeris,
and the robustness of the fit solution. The conventional
$13\,M_{\rm Jup}$ boundary \citep{2011ApJ...727...57S}
served as a reference rather than a uniform rejection threshold.

Five systems identified as hosting massive companions, TOI-425, TOI-577, TOI-673, TOI-5746, and TOI-7093, have previously reported spectroscopic evidence or false-positive classifications in the ExoFOP-TESS portal \citep{Guerrero2021}.
The RV analysis also identified six additional systems with evidence against a planetary interpretation: TOI-2757, TOI-2836, TOI-3793, TOI-4244, TOI-5768, and TOI-6115. For these systems, we fit circular RV models at the periods reported by TESS, allowing the amplitude, orbital phase, and systemic velocity to vary. Table~\ref{tab:six_toi_rv} lists the fit semi-amplitudes, the number of RV measurements, and the GLS false-alarm probabilities from a blind period search. Here, $\Delta\phi=(T_{\rm conj,RV}-T_{0,\rm TESS})/P$ is the circular-fit conjunction offset in cycles.

\begin{figure*}
\centering
  \includegraphics[width=\hsize]{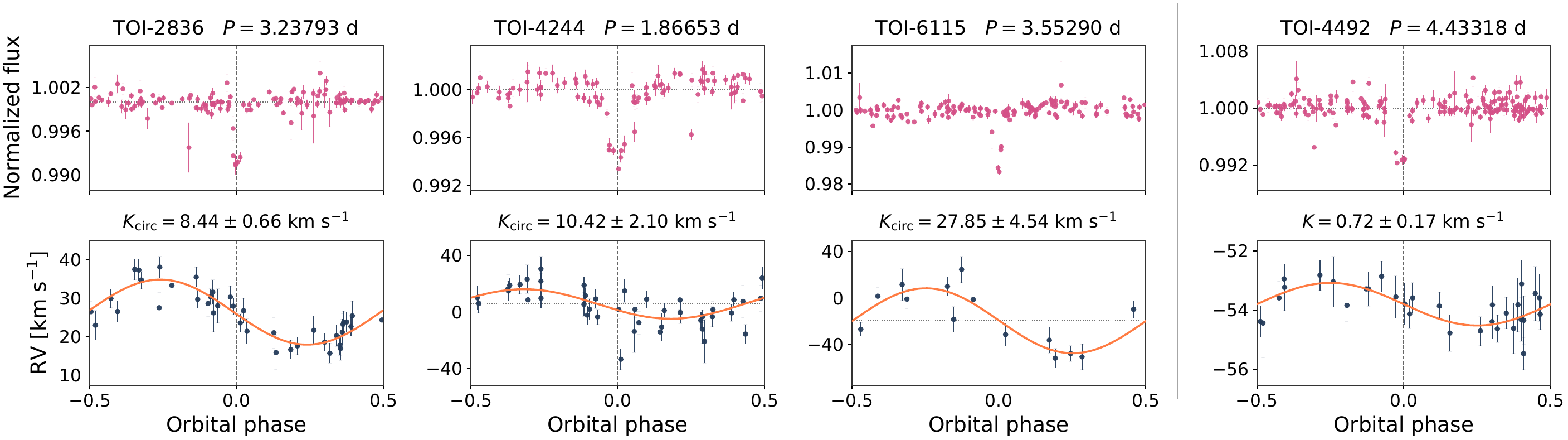}
    \caption{\gaia $G$-band photometry (top) and RVs (bottom) for
TOI-2836, TOI-4244, and TOI-6115 (left three columns), folded
at the TESS ephemerides, and the confirmed planet TOI-4492~b
(right), detected by \gaia in both photometry and RVs and folded
at the TESS period and \gaia epoch. Orange curves show circular
RV fits, with free phase for the three RV-flagged systems and
fixed phase for TOI-4492. For TOI-6115, one RV outlier was excluded, leaving 14 measurements for the fit.}
    \label{fig:four_tois_toi_period_photometry}
\end{figure*}

The three leftmost columns of Fig.~\ref{fig:four_tois_toi_period_photometry} show three examples: TOI-2836, TOI-4244, and TOI-6115. For TOI-6115, one measurement deviating by more than five times its quoted uncertainty from the initial model was excluded before refitting. The fit to the remaining 14 measurements gives $K_{\rm circ}=27.85\pm4.54$~km\,s$^{-1}$. The fit conjunction phases agree with the TESS transit
ephemerides to within about $1\sigma$, except for TOI-4244,
which shows an approximately $2\sigma$ offset
(Table~\ref{tab:six_toi_rv}).

\begin{table}[t]
\centering
\caption{Circular fits to \gaia RVs at the TESS periods for six TOIs.}
\label{tab:six_toi_rv}
\begin{tabular}{ccccc}
\hline\hline
TOI & $N_{\rm RV}$ & $K_{\rm circ}$ [km\,s$^{-1}$] & GLS FAP & $\Delta\phi$ \\
\hline
2757 & 31 & $16.19\pm6.05$ & $\approx 1$ & $-0.066\pm0.054$ \\
2836 & 39 & $8.44\pm0.66$ & $\approx 10^{-10}$ & $-0.010\pm0.012$ \\
3793 & 17 & $22.60\pm7.12$ & $\approx 10^{-2}$ & $-0.051\pm0.047$ \\
4244 & 42 & $10.42\pm2.10$ & $\approx 0.5$ & $-0.070\pm0.031$ \\
5768 & 60 & $9.94\pm2.32$ & $\approx 0.5$ & $-0.025\pm0.043$ \\
6115 & 14 & $27.85\pm4.54$ & $\approx 0.1$ & $+0.002\pm0.026$ \\
\hline
\end{tabular}
\end{table}

The RV analysis also independently recovered TOI-4492~b,
initially selected here for confirmation and confirmed during
this work by \citet{LilloBox2026}.
The right-hand column of
Fig.~\ref{fig:four_tois_toi_period_photometry} shows its
\gaia photometry and RVs folded at the TESS period and
\gaia epoch.
The phase-locked RV fit gives
$K_{\rm Gaia}=0.72\pm0.17$~km\,s$^{-1}$, consistent with
their $0.7128\pm0.0067$~km\,s$^{-1}$ measurement for the
$5.92^{+0.67}_{-0.64}\,M_{\rm Jup}$ planet.
This is an independent \gaia detection in both photometry
and RVs, demonstrating
the combined transit and dynamical information available
for massive short-period planets.

\section{New planet candidates}
\label{sec:new}

\begin{figure*}
\centering
  \includegraphics[width=\hsize]{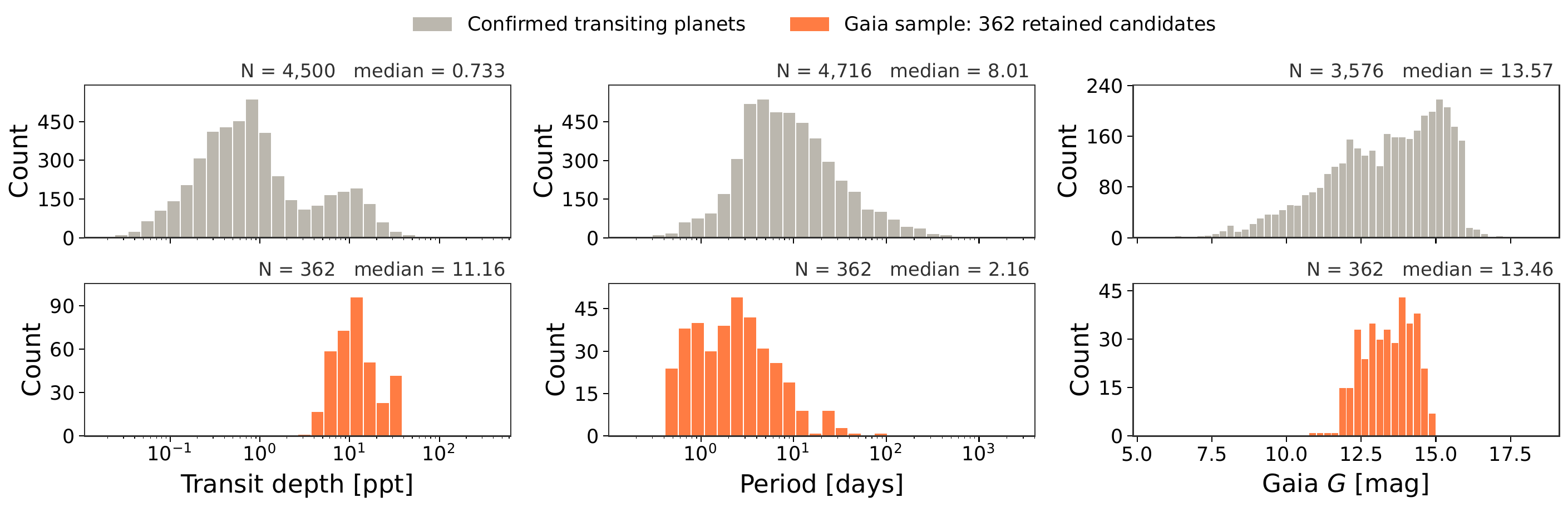}
\caption{Comparison between confirmed transiting planets in the NASA
Exoplanet Archive (top row) and the 362 retained candidates in this work
(bottom row). Candidate periods and depths
are the \gaia pipeline estimates.
}
\label{fig:new_candidates_population_comparison}
\end{figure*}

\subsection{Candidate population}
\label{subsec:new_candidate_population}

After the catalog cross-matches
(Sect.~\ref{subsec:crossmatch}), 448 sources remained
outside the known-planet reference group and the previously reported
candidate group. We excluded 86 using RV information,
literature classifications, and \gaia and TESS
photometry, including eight likely EBs identified in the additional TESS review.
This leaves 362 new transit-like candidates.
Figure~\ref{fig:new_candidates_population_comparison}
compares their properties with those of confirmed
transiting planets. The candidates generally have
deeper transits and shorter periods, as expected from
the sparse \gaia sampling, while the host magnitude
distributions are similar. Appendix~\ref{app:spectroscopic_false_positives} lists all 86 exclusions from this new-candidate group.
These exclusions reflect our own vetting of the available data and should
not be regarded as definitive classifications. We encourage the community
to independently examine these sources and the evidence for their rejection.

Among the 362 retained candidates, 292 have at least
six valid unique RV epochs. For these sources, we
estimated the sensitivity to a circular signal with
$K=5\,\mathrm{km\,s^{-1}}$ at the original \gaia period,
fitting a constant velocity and free phase. We used
a fixed-frequency significance threshold of
$\alpha=0.001$ and averaged the detection probability
over 256 phases. Under the assumption of independent Gaussian errors,
91 candidates reach a mean detection probability of
at least 90\%; this number falls to 18 when the uncertainties
are doubled. These estimates describe the sensitivity
of the available RV data and do not rule out massive
companions in individual systems. Alternative
ephemerides and doubled periods were examined separately.

We also searched the \gaia $G$, $G_{\rm BP}$, and
$G_{\rm RP}$ photometry for secondary eclipses at
phase 0.5, repeating the $G$-band test on the cleaned
data. At the original ephemerides, 266 retained
candidates had sufficient coverage for a $G$-band
secondary-eclipse check, and 110 allowed a comparison of odd- and even-transit
depths. These checks required at least
two sampled events in the secondary window or in
each parity, respectively. We also searched for
modulation at $P$ and $P/2$ in \gaia and available
TESS light curves. Insufficient coverage was
distinguished from a non-detection. 

Band-depth comparisons were possible for 355 retained candidates. Since the covariance between bands is unknown, we conservatively used the sum of the individual depth uncertainties. Three sources show differences above $3\sigma$ in at least one band pair, but none remains significant after correcting for multiple comparisons. This does not rule out EBs or blends.

We estimated the occulting-body radius assuming
an undiluted transit across a uniform stellar disk
with negligible companion light:
\begin{equation}
R_{\rm occ}=R_\star
\sqrt{1-10^{-0.4d_{\rm mmag}/1000}}.
\end{equation}
Here, $R_\star$ is the stellar radius and
$d_{\rm mmag}$ is the transit depth in millimagnitudes.
Stellar radii were taken from the final luminosity age mass estimator (FLAME), with TESS input catalog (TIC) or QLP values used where unavailable. Among the
354 retained candidates with radius estimates,
48 have $R_{\rm occ}>2\,R_{\rm Jup}$.
These estimates depend on the adopted stellar radius
and host identification and can be affected by
dilution and grazing geometry. Individual review did not establish
a non-planetary origin for these 48 signals; they remain candidates
requiring further characterization.

We compared the fit transit durations with those
expected for central transits on circular orbits,
using the stellar parameters and orbital periods.
Of the 266 candidates for which this comparison
was possible, 33 have durations more than 1.5 times
the expected value. Such discrepancies may indicate
incorrect transit parameters or a non-planetary
signal, although eccentric orbits and sparse sampling
can also explain them.

We also examined nearby sources and astrometric
indicators of binarity. Among the 362 retained
candidates, 51 have a \gaia DR3 neighbor within
4~arcsec and
$\Delta G=G_{\rm neighbor}-G_{\rm target}<5$~mag,
including 37 within 2~arcsec. These correspond to
approximately 14\% and 10\% of the sample, respectively.
The presence of a resolved neighbor does not establish
blending, and unresolved companions are not included
in these counts. Four candidates have a renormalized
unit-weight error (RUWE) $>1.4$, 53 have
\texttt{ipd\_frac\_multi\_peak}$>2\%$, and two have
\texttt{ipd\_frac\_odd\_win}$>0$; 56 satisfy at least
one of these criteria. None of the 362 retained candidates has a
published DR3 non-single-star (NSS) solution in the cross-match.
The DR3 \texttt{rv\_chisq\_pvalue} is available for 89 candidates;
12 have nominal $p$-values below 0.01 under the catalog error model.
These flags do not by themselves link RV variability to the transit-like
signal.

\subsection{TESS counterparts and follow-up}
\label{subsec:tess_followup}

We inspected the available TESS photometry for 358 of the
362 retained candidates.
We used QLP and TGLC light curves and custom aperture photometry,
with sectors screened for quality and timing.
We applied the same repeated-dip criteria to trial ephemerides
from TESS \texttt{BLS} searches and \gaia-based solutions, including
periods and epochs refined using TESS.
We required at least two events, positive
depths in at least 70\% of the events, and a combined signal that was not
dominated by a single event. The depth S/N had to be at least
5 with both constant and linear local baselines, and at least
7 with one of them. After removing harmonic variability,
we still required two events and S/N $\geq5$ with both baselines.
Following these checks and vetting, we found repeated
transit-like dips for 155 candidates, with 1--20 TESS sectors
per source (median three). Agreement with the \gaia period
and epoch was not required.

\begin{figure*}[t]
\centering
\includegraphics[width=\textwidth]{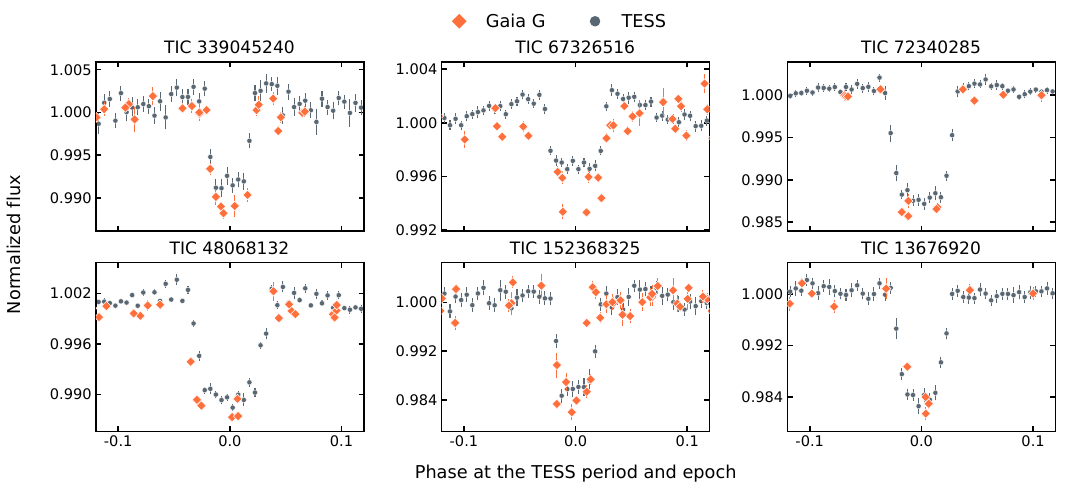}
\caption{
\gaia $G$ measurements (orange diamonds) and TESS photometry
(gray points), folded on the same TESS ephemeris.
In panel order (left to right, top to bottom),
$(P\,[\mathrm{d}],T_0\,[\mathrm{BTJD}])$ are
$(3.437030174,3509.588791)$,
$(3.156955397,1572.076703)$,
$(2.387425052,1469.513478)$,
$(1.999297146,2770.090019)$,
$(2.769450590,1575.793172)$, and
$(1.868439751,1518.872902)$.
The TESS photometry is shown in 200 uniform phase bins; the \gaia measurements are unbinned.
In the same order, the \gaia DR4 source identifiers are
4322678498023745792, 6072024480174541056, 3004014068012680960,
4188862366637869056, 5383190963746554240, and 5757073536218017408.
}
\label{fig:tess_examples}
\end{figure*}

Of these 155 sources with repeated dimming in TESS apertures,
52 have adopted periods agreeing with \gaia within 0.1\%. For 42 of the 52, all predicted \gaia
transit centers in sampled transit cycles fall within the
TESS transit windows in a nominal comparison, without
propagated ephemeris uncertainties.
These aperture-level signals do not by themselves establish
that the dimming originates from the \gaia targets.
These numbers and the six examples in Fig.~\ref{fig:tess_examples} illustrate that a substantial fraction of the new candidates also exhibit transit-like signals in TESS. A detailed discussion of individual sources and the exact TESS search procedure is beyond the scope of this paper, but we encourage the community to consult the available TESS photometry when planning follow-up observations.

\section{Discussion and future prospects}
\label{sec:dis}

\subsection{\gaia's empirical sensitivity to transits}

The known-planet reference group illustrates the sensitivity of \gaia
to transits under its sparse sampling. Detection relies on
significant individual measurements and repeated sampling
of distinct events, favoring deep transits and large planets.
The magnitude dependence also reflects photometric precision
and the catalog selection, which must be considered together
for a quantitative interpretation.

Detecting a transit signal does not necessarily establish its
period, whose recovery depends on the number and temporal
distribution of in-transit measurements. When the correct period
is recovered, transit depths are relatively robust, while
durations show substantially larger scatter.

\subsection{Scientific use and limitations}

Despite not being designed as a transit survey, \gaia provides
a valuable independent dataset for detecting and studying
transiting planets.
The sampling and angular resolution of \gaia complement
dedicated transit surveys, allowing for independent comparisons
with TESS and extending the search to additional sources.
The 2014--2020 observations also extend the photometric baseline
and can improve periods and transit predictions when combined
with later data.

For bright sources, epoch RVs provide additional constraints.
We flag six additional TOIs with evidence for possible massive
companions, with varying robustness of the orbital interpretation.
The recovery of the expected reflex motion of WASP-18~b,
KELT-24~b, and TOI-4492~b also demonstrates the combined
photometric and dynamical information available from \gaia.

The pipeline combines classifier selection, period search,
and visual vetting, with the new-candidate search restricted
to $G<15$~mag. Aliases remain common and the transit parameters
are preliminary. Our checks exclude 86 sources from the new-candidate sample.
The possible TESS counterparts motivate follow-up even
when the relation between their TESS and \gaia signals is unresolved.

We examined whether the classifications of previously reported
TOIs could help assess the reliability of our new candidates. Among the 317
TOI-associated hosts in the initial sample, 111 have reported TOI
periods agreeing with the \gaia pipeline periods within $0.1\%$.
We compared these reference sources with the 155 candidates with repeated dimming in TESS apertures using
bins in \gaia period (boundaries at 2, 5, and 10~d) and transit depth
(boundaries at 10, 20, and 40~mmag). In each cell containing at least
five reference sources, we weighted each reference source by the
ratio of these candidates to reference sources. This provided a
comparison for 109 of these 155 candidates.
Even when planet confirmations reported in preprints are included, 103 of
the 111 reference sources have no resolved planet or false-positive
classification, and 90.5\% of the weight in the matched reference
sample remains unresolved. This describes the classification status
of the reference sample, not the false-positive fraction of our
candidates. Given the incomplete and heterogeneous follow-up,
we cannot derive a calibrated false-positive fraction or expected
planetary yield. The 362 retained sources therefore remain transit-like candidates requiring
further validation.

\subsection{Comparison with predicted yields}

Early studies predicted that \gaia photometry could detect and
characterize transiting substellar companions, estimating
yields ranging from hundreds to tens of thousands of planets
\citep{Hog2002,Robichon2002,DziganZucker2012}.
\citet{DziganZucker2013} further showed that even sparsely
sampled \gaia photometry could help constrain transit
ephemerides for follow-up observations.

For an illustrative hot-Jupiter yield estimate, a public
\gaia DR3 query gives $N_\star=1.38\times10^7$ sources with
$G<15$~mag, $4000\leq T_{\rm eff}\leq7000$~K, and
$\log g\geq4.0$, using GSP-Phot parameters
\citep{Andrae2023GSPPhot} as a proxy for bright FGK dwarfs.
Adopting a hot-Jupiter occurrence rate
$f_{\rm HJ}=0.5$--$1\%$
\citep{Petigura2018CKS,Wright2012HJ},
a transit probability $p_{\rm tr}=0.1$, and an assumed overall
detection efficiency $\epsilon=5\%$ gives
$N_{\rm det}\approx N_\star f_{\rm HJ}p_{\rm tr}\epsilon
=345$--$691$ detections.

Of our 362 new candidates, 204 meet these stellar cuts and
have \gaia pipeline periods of 1--10~d; 97 show repeated
dimming in TESS apertures. These are unvalidated new
candidates, whereas the prediction counts all detected hot
Jupiters, including known systems. Because the detection
efficiency is assumed rather than measured, this calculation
does not estimate how many of our candidates are genuine
planets.

Predictions for transiting brown dwarfs also depend strongly
on the assumed companion population and detection thresholds
\citep{2022A&A...661A.151H,2014MNRAS.439.2781M}.
The empirical representation fraction found here is of the
same order as that predicted for bright \gaia sources by
\citet{2022A&A...661A.151H}.

\subsection{Prospects for \gaia DR5 and community science}
\label{subsec:future}

The public DR4 data offer several ways to extend this search.
Per-CCD photometry \citep{GaiaCollaboration2023,eyer2023}
preserves information within individual field-of-view transits
that may help identify short dimming events and reject
instrumental or calibration outliers. Broader period searches
or likelihood-based, machine-learning, and anomaly-detection
methods could recover signals missed by the current
classifier selection. Extending the search beyond
$G=15$~mag could also reveal sufficiently deep transits,
despite the lower photometric precision and the challenges of ground-based follow-up.

We also tested simple asymmetry measures sensitive to recurring
dimming without corresponding brightening. Preliminary results
suggest that they can distinguish transit sources from matched
field stars and may help select sources before a full period
search. These approaches could support community searches
in DR4 and future transit processing for \gaia DR5.

\section{Conclusions}
\label{sec:conc}

Beyond the specific catalog presented in this work, our results highlight the broader potential of \gaia photometry for exoplanet science. While \gaia epoch data have already been exploited as a time-domain resource in other contexts \citep[e.g.,][]{2024A&A...688A..93H}, their systematic use for transiting exoplanets has remained limited. In this work, we analyzed 436 sources in the known-planet reference group and 355 previously reported transit-like sources, and retain 362 transit candidates without a match in the checked catalogs after vetting.
Repeated transit-like dimming is found in TESS apertures for
155 candidates; 52 have adopted periods agreeing with \gaia
within 0.1\%, of which 42 also pass the nominal timing-window test. The \gaia epoch RVs also provide an effective identification of massive companions, allowing us to reject candidates as spectroscopic false positives.
Together, these results demonstrate that \gaia epoch photometry can independently detect transit-like signals, constrain their parameters, and provide complementary information for the validation and characterization of transiting exoplanets.

\begin{acknowledgements}
We are grateful to the anonymous referee for their thoughtful and constructive comments, which helped us significantly improve the manuscript.
This work presents results from the European Space Agency (ESA) space mission {\it Gaia}. {\it Gaia} data are being processed by the {\it Gaia} Data Processing and Analysis Consortium (DPAC). Funding for the DPAC is provided by national institutions, in particular the institutions participating in the {\it Gaia} Multilateral Agreement (MLA). The {\it Gaia} mission website is \url{https://www.cosmos.esa.int/gaia}. The {\it Gaia} archive website is \url{https://archives.esac.esa.int/gaia}. The detailed list of acknowledgments for the {\it Gaia} mission and data processing can be found in the paper by \citet{DR4-DPACP-297} and at \url{https://gea.esac.esa.int/archive/documentation/GDR4/Miscellaneous/sec_acknowl}. Instructions for how to acknowledge the use of {\it Gaia} data are given at \url{https://www.cosmos.esa.int/web/gaia-users/credits}.

This paper includes data collected with the TESS mission, obtained from the Mikulski Archive for Space Telescopes (MAST) at the Space Telescope Science Institute (STScI). Funding for US institutions for the TESS mission is provided by the NASA Explorer Program. STScI is operated by the Association of Universities for Research in Astronomy, Inc., under NASA contract NAS 5--26555.

This research was supported by the Israel Science Foundation (grant No. 1404/22) and Israel's Ministry of Innovation, Science \& Technology (grant 3-18143). RIA is funded by zukunft.niedersachsen, the joint science funding program of the Lower Saxony Ministry of Science and Culture and the Volkswagen Foundation.
The analyses performed for this paper made use of the software packages \texttt{NumPy} \citep{numpy}, \texttt{SciPy} \citep{2020SciPy}, and \texttt{SPARTA} \citep{SPARTA2020}.
\end{acknowledgements}

\bibliographystyle{aa}
\bibliography{Gaia_TP}

@article{Andrae2023GSPPhot,
  author = {Andrae, R. and Fouesneau, M. and Sordo, R. and others},
  title = {{Gaia Data Release 3: Analysis of the Gaia BP/RP spectra
            using the General Stellar Parameterizer from Photometry}},
  journal = {\aap},
  year = {2023},
  volume = {674},
  pages = {A27},
  doi = {10.1051/0004-6361/202243462}
}

@article{Petigura2018CKS,
  author = {Petigura, Erik A. and Marcy, Geoffrey W.
            and Winn, Joshua N. and others},
  title = {{The California-Kepler Survey. IV.
            Metal-rich Stars Host a Greater Diversity of Planets}},
  journal = {\aj},
  year = {2018},
  volume = {155},
  pages = {89},
  doi = {10.3847/1538-3881/aaa54c}
}

@article{Wright2012HJ,
  author = {Wright, J. T. and Marcy, G. W. and Howard, A. W.
            and Johnson, John Asher and Morton, T. and Fischer, D. A.},
  title = {{The Frequency of Hot Jupiters Orbiting Nearby Solar-Type Stars}},
  journal = {\apj},
  year = {2012},
  volume = {753},
  pages = {160},
  doi = {10.1088/0004-637X/753/2/160}
}

@article{Guerrero2021,
  author = {Guerrero, Natalia M. and Seager, S. and Huang, Chelsea X. and Vanderburg, Andrew and Soto, Aylin Garcia and Mireles, Ismael and Hesse, Katharine and Fong, William and Glidden, Ana and Shporer, Avi and Latham, David W. and Collins, Karen A. and Quinn, Samuel N. and Burt, Jennifer and Dragomir, Diana and Crossfield, Ian and Vanderspek, Roland and Fausnaugh, Michael and Burke, Christopher J. and Ricker, George and Daylan, Tansu and Essack, Zahra and G{\"{u}}nther, Maximilian N. and Osborn, Hugh P. and Pepper, Joshua and Rowden, Pamela and Sha, Lizhou and Villanueva Jr., Steven and Yahalomi, Daniel A. and Yu, Liang and Ballard, Sarah and Batalha, Natalie M. and Berardo, David and Chontos, Ashley and Dittmann, Jason A. and Esquerdo, Gilbert A. and Mikal-Evans, Thomas and Jayaraman, Rahul and Krishnamurthy, Akshata and Louie, Dana R. and Mehrle, Nicholas and Niraula, Prajwal and Rackham, Benjamin V. and Rodriguez, Joseph E. and Rowden, Stephen J. L. and Sousa-Silva, Clara and Watanabe, David and Wong, Ian and Zhan, Zhuchang and Zivanovic, Goran and Christiansen, Jessie L. and Ciardi, David R. and Swain, Melanie A. and Lund, Michael B. and Mullally, Susan E. and Fleming, Scott W. and Rodriguez, David R. and Boyd, Patricia T. and Quintana, Elisa V. and Barclay, Thomas and Col{\'{o}}n, Knicole D. and Rinehart, S. A. and Schlieder, Joshua E. and Clampin, Mark and Jenkins, Jon M. and Twicken, Joseph D. and Caldwell, Douglas A. and Coughlin, Jeffrey L. and Henze, Chris and Lissauer, Jack J. and Morris, Robert L. and Rose, Mark E. and Smith, Jeffrey C. and Tenenbaum, Peter and Ting, Eric B. and Wohler, Bill and Bakos, G. {\'{A}}. and Bean, Jacob L. and Berta-Thompson, Zachory K. and Bieryla, Allyson and Bouma, Luke G. and Buchhave, Lars A. and Butler, Nathaniel and Charbonneau, David and Doty, John P. and Ge, Jian and Holman, Matthew J. and Howard, Andrew W. and Kaltenegger, Lisa and Kane, Stephen R. and Kjeldsen, Hans and Kreidberg, Laura and Lin, Douglas N. C. and Minsky, Charlotte and Narita, Norio and Paegert, Martin and P{\'{a}}l, Andr{\'{a}}s and Palle, Enric and Sasselov, Dimitar D. and Spencer, Alton and Sozzetti, Alessandro and Stassun, Keivan G. and Torres, Guillermo and Udry, Stephane and Winn, Joshua N.},
  title = {{The TESS Objects of Interest Catalog from the TESS Prime Mission}},
  journal = {ApJS},
  year = {2021},
  volume = {254},
  pages = {39},
  doi = {10.3847/1538-4365/abefe1}
}

@article{Montalto2020,
  author = {Montalto, M. and Borsato, L. and Granata, V. and Lacedelli, G. and Malavolta, L. and Manthopoulou, E. E. and Nardiello, D. and Nascimbeni, V. and Piotto, G.},
  title = {{A search for transiting planets around FGKM dwarfs and subgiants in the TESS full frame images of the Southern ecliptic hemisphere}},
  journal = {MNRAS},
  year = {2020},
  volume = {498},
  pages = {1726--1749},
  doi = {10.1093/mnras/staa2438}
}

@article{Montalto2023,
  author = {Montalto, M},
  title = {{A search for planetary transits on a set of 1.4 million multisector DIAmante light curves}},
  journal = {MNRAS},
  year = {2023},
  volume = {518},
  pages = {L31--L35},
  doi = {10.1093/mnrasl/slac131}
}

@article{Melton2024,
  author = {Melton, Elizabeth J. and Feigelson, Eric D. and Montalto, Marco and Caceres, Gabriel A. and Rosenswie, Andrew W. and Abelson, Cullen S.},
  title = {{DIAmante TESS AutoRegressive Planet Search (DTARPS). II. Hundreds of New TESS Candidate Exoplanets}},
  journal = {AJ},
  year = {2024},
  volume = {167},
  pages = {203},
  doi = {10.3847/1538-3881/ad29f1}
}

@article{Kunimoto2022,
  author = {Kunimoto, Michelle and Daylan, Tansu and Guerrero, Natalia and Fong, William and Bryson, Steve and Ricker, George R. and Fausnaugh, Michael and Huang, Chelsea X. and Sha, Lizhou and Shporer, Avi and Vanderburg, Andrew and Vanderspek, Roland K. and Yu, Liang},
  title = {{The TESS Faint-star Search: 1617 TOIs from the TESS Primary Mission}},
  journal = {ApJS},
  year = {2022},
  volume = {259},
  pages = {33},
  doi = {10.3847/1538-4365/ac5688}
}

@article{Lafarga2026,
  author = {Lafarga, M and Armstrong, D J and Cui, K and Hadjigeorghiou, A and Kunovac, V and Doyle, L and Bryant, E M and D{\'{i}}az, R F and Nieto, L A and Osborn, A},
  title = {{Automatic search for transiting planets in TESS-SPOC FFIs with RAVEN: over 100 newly validated planets and over 2000 vetted candidates}},
  journal = {MNRAS},
  year = {2026},
  volume = {548},
  pages = {stag512},
  doi = {10.1093/mnras/stag512}
}

@article{Olmschenk2021,
  author = {Olmschenk, Greg and Ishitani Silva, Stela and Rau, Gioia and Barry, Richard K. and Kruse, Ethan and Cacciapuoti, Luca and Kostov, Veselin and Powell, Brian P. and Wyrwas, Edward and Schnittman, Jeremy D. and Barclay, Thomas},
  title = {{Identifying Planetary Transit Candidates in TESS Full-frame Image Light Curves via Convolutional Neural Networks}},
  journal = {AJ},
  year = {2021},
  volume = {161},
  pages = {273},
  doi = {10.3847/1538-3881/abf4c6}
}

@article{Salinas2025,
  author = {Salinas, Helem and Brahm, Rafael and Olmschenk, Greg and Barry, Richard K. and Pichara, Karim and Ishitani Silva, Stela and Araujo, Vladimir},
  title = {{Exoplanet transit candidate identification in TESS full-frame images via a transformer-based algorithm}},
  journal = {MNRAS},
  year = {2025},
  volume = {538},
  pages = {2031--2049},
  doi = {10.1093/mnras/staf347}
}

@article{Mowlavi2023,
  author = {Mowlavi, N. and Holl, B. and Lecoeur-Ta{\"{i}}bi, I. and Barblan, F. and Kochoska, A. and Pr{\v{s}}a, A. and Mazeh, T. and Rimoldini, L. and Gavras, P. and Audard, M. and Jevardat de Fombelle, G. and Nienartowicz, K. and Garc{\'{i}}a-Lario, P. and Eyer, L.},
  title = {{Gaia Data Release 3. The first Gaia catalogue of eclipsing-binary candidates}},
  journal = {A\&A},
  year = {2023},
  volume = {674},
  pages = {A16},
  doi = {10.1051/0004-6361/202245330}
}

@article{DziganZucker2013,
  author  = {Dzigan, Y. and Zucker, S.},
  year    = {2013},
  journal = {MNRAS},
  volume  = {428},
  pages   = {3641},
  doi     = {10.1093/mnras/sts301}
}

@article{LilloBox2026,
  author  = {Lillo-Box, J. and Cifuentes, C. and
             Balsalobre-Ruza, O. and others},
  year    = {2026},
  journal = {A\&A},
  volume  = {713},
  pages   = {A272},
  doi     = {10.1051/0004-6361/202660710}
}

@ARTICLE{2011ApJ...727...57S,
       author = {{Spiegel}, David S. and {Burrows}, Adam and {Milsom}, John A.},
        title = "{The Deuterium-burning Mass Limit for Brown Dwarfs and Giant Planets}",
      journal = {\apj},
         year = 2011,
        month = jan,
       volume = {727},
       number = {1},
          eid = {57},
        pages = {57},
          doi = {10.1088/0004-637X/727/1/57},
archivePrefix = {arXiv},
       eprint = {1008.5150},
 primaryClass = {astro-ph.EP},
       adsurl = {https://ui.adsabs.harvard.edu/abs/2011ApJ...727...57S}
}

@article{DR4-DPACP-281,
	author = {{Evans}, D. W. and {Riello}, M. and {Burgess}, P. and others},
	title = "{Gaia Data Release 4: Photometric calibrations and catalogue}",
	year = 2026,
	journal = {\aap},
	note = {{Gaia} DR4 SI}
}

@article{DR4-DPACP-297,
	author = {{Gaia Collaboration} and {Brown}, A. G. A. and {Vallenari}, A. and others},
	title = "{Gaia Data Release 4: content and properties}",
	year = 2026,
	journal = {\aap},
	note = {{Gaia} DR4 SI}
}

@article{DR4-DPACP-209,
	author = {{de Bruijne}, J. H. J. and {Massalkhi}, S. and {C{\'a}novas}, H. and others},
	title = "{Gaia Data Release 4: the Gaia ESA Archive}",
	year = 2026,
	journal = {\aap},
	note = {{Gaia} DR4 SI}
}

@ARTICLE{2023A&A...674A..34G,
       author = {{Gaia Collaboration} and {Arenou}, F. and {Babusiaux}, C. and {Barstow}, M.~A. and {Faigler}, S. and {Jorissen}, A. and {Kervella}, P. and {Mazeh}, T. and {Mowlavi}, N. and {Panuzzo}, P. and {Sahlmann}, J. and {Shahaf}, S. and {Sozzetti}, A. and {Bauchet}, N. and {Damerdji}, Y. and {Gavras}, P. and {Giacobbe}, P. and {Gosset}, E. and {Halbwachs}, J.-L. and {Holl}, B. and {Lattanzi}, M.~G. and {Leclerc}, N. and {Morel}, T. and {Pourbaix}, D. and {Re Fiorentin}, P. and {Sadowski}, G. and {S{\'e}gransan}, D. and {Siopis}, C. and {Teyssier}, D. and {Zwitter}, T. and {Planquart}, L. and {Brown}, A.~G.~A. and {Vallenari}, A. and {Prusti}, T. and {de Bruijne}, J.~H.~J. and {Biermann}, M. and {Creevey}, O.~L. and {Ducourant}, C. and {Evans}, D.~W. and {Eyer}, L. and {Guerra}, R. and {Hutton}, A. and {Jordi}, C. and {Klioner}, S.~A. and {Lammers}, U.~L. and {Lindegren}, L. and {Luri}, X. and {Mignard}, F. and {Panem}, C. and {Randich}, S. and {Sartoretti}, P. and {Soubiran}, C. and {Tanga}, P. and {Walton}, N.~A. and {Bailer-Jones}, C.~A.~L. and {Bastian}, U. and {Drimmel}, R. and {Jansen}, F. and {Katz}, D. and {van Leeuwen}, F. and {Bakker}, J. and {Cacciari}, C. and {Casta{\~n}eda}, J. and {De Angeli}, F. and {Fabricius}, C. and {Fouesneau}, M. and {Fr{\'e}mat}, Y. and {Galluccio}, L. and {Guerrier}, A. and {Heiter}, U. and {Masana}, E. and {Messineo}, R. and {Nicolas}, C. and {Nienartowicz}, K. and {Pailler}, F. and {Riclet}, F. and {Roux}, W. and {Seabroke}, G.~M. and {Sordo}, R. and {Th{\'e}venin}, F. and {Gracia-Abril}, G. and {Portell}, J. and {Altmann}, M. and {Andrae}, R. and {Audard}, M. and {Bellas-Velidis}, I. and {Benson}, K. and {Berthier}, J. and {Blomme}, R. and {Burgess}, P.~W. and {Busonero}, D. and {Busso}, G. and {C{\'a}novas}, H. and {Carry}, B. and {Cellino}, A. and {Cheek}, N. and {Clementini}, G. and {Davidson}, M. and {de Teodoro}, P. and {Nu{\~n}ez Campos}, M. and {Delchambre}, L. and {Dell'Oro}, A. and {Esquej}, P. and {Fern{\'a}ndez-Hern{\'a}ndez}, J. and {Fraile}, E. and {Garabato}, D. and {Garc{\'\i}a-Lario}, P. and {Haigron}, R. and {Hambly}, N.~C. and {Harrison}, D.~L. and {Hern{\'a}ndez}, J. and {Hestroffer}, D. and {Hodgkin}, S.~T. and {Jan{\ss}en}, K. and {Jevardat de Fombelle}, G. and {Jordan}, S. and {Krone-Martins}, A. and {Lanzafame}, A.~C. and {L{\"o}ffler}, W. and {Marchal}, O. and {Marrese}, P.~M. and {Moitinho}, A. and {Muinonen}, K. and {Osborne}, P. and {Pancino}, E. and {Pauwels}, T. and {Recio-Blanco}, A. and {Reyl{\'e}}, C. and {Riello}, M. and {Rimoldini}, L. and {Roegiers}, T. and {Rybizki}, J. and {Sarro}, L.~M. and {Smith}, M. and {Utrilla}, E. and {van Leeuwen}, M. and {Abbas}, U. and {{\'A}brah{\'a}m}, P. and {Abreu Aramburu}, A. and {Aerts}, C. and {Aguado}, J.~J. and {Ajaj}, M. and {Aldea-Montero}, F. and {Altavilla}, G. and {{\'A}lvarez}, M.~A. and {Alves}, J. and {Anders}, F. and {Anderson}, R.~I. and {Anglada Varela}, E. and {Antoja}, T. and {Baines}, D. and {Baker}, S.~G. and {Balaguer-N{\'u}{\~n}ez}, L. and {Balbinot}, E. and {Balog}, Z. and {Barache}, C. and {Barbato}, D. and {Barros}, M. and {Bartolom{\'e}}, S. and {Bassilana}, J.-L. and {Becciani}, U. and {Bellazzini}, M. and {Berihuete}, A. and {Bernet}, M. and {Bertone}, S. and {Bianchi}, L. and {Binnenfeld}, A. and {Blanco-Cuaresma}, S. and {Blazere}, A. and {Boch}, T. and {Bombrun}, A. and {Bossini}, D. and {Bouquillon}, S. and {Bragaglia}, A. and {Bramante}, L. and {Breedt}, E. and {Bressan}, A. and {Brouillet}, N. and {Brugaletta}, E. and {Bucciarelli}, B. and {Burlacu}, A. and {Butkevich}, A.~G. and {Buzzi}, R. and {Caffau}, E. and {Cancelliere}, R. and {Cantat-Gaudin}, T. and {Carballo}, R. and {Carlucci}, T. and {Carnerero}, M.~I. and {Carrasco}, J.~M. and {Casamiquela}, L. and {Castellani}, M. and {Castro-Ginard}, A. and {Chaoul}, L. and {Charlot}, P. and {Chemin}, L. and {Chiaramida}, V. and {Chiavassa}, A. and {Chornay}, N. and {Comoretto}, G.},
        title = "{Gaia Data Release 3. Stellar multiplicity, a teaser for the hidden treasure}",
      journal = {\aap},
         year = 2023,
        month = jun,
       volume = {674},
          eid = {A34},
        pages = {A34},
          doi = {10.1051/0004-6361/202243782},
archivePrefix = {arXiv},
       eprint = {2206.05595},
 primaryClass = {astro-ph.SR},
       adsurl = {https://ui.adsabs.harvard.edu/abs/2023A&A...674A..34G}
}

@ARTICLE{1997A&A...323L..49P,
       author = {{Perryman}, M.~A.~C. and {Lindegren}, L. and {Kovalevsky}, J. and {Hoeg}, E. and {Bastian}, U. and {Bernacca}, P.~L. and {Cr{\'e}z{\'e}}, M. and {Donati}, F. and {Grenon}, M. and {Grewing}, M. and {van Leeuwen}, F. and {van der Marel}, H. and {Mignard}, F. and {Murray}, C.~A. and {Le Poole}, R.~S. and {Schrijver}, H. and {Turon}, C. and {Arenou}, F. and {Froeschl{\'e}}, M. and {Petersen}, C.~S.},
        title = "{The HIPPARCOS Catalogue}",
      journal = {\aap},
         year = 1997,
        month = jul,
       volume = {323},
        pages = {L49-L52},
       adsurl = {https://ui.adsabs.harvard.edu/abs/1997A&A...323L..49P}
}

@ARTICLE{2014MNRAS.439.2781M,
       author = {{Ma}, Bo and {Ge}, Jian},
        title = "{Statistical properties of brown dwarf companions: implications for different formation mechanisms}",
      journal = {\mnras},
         year = 2014,
        month = apr,
       volume = {439},
       number = {3},
        pages = {2781-2789},
          doi = {10.1093/mnras/stu134},
archivePrefix = {arXiv},
       eprint = {1303.6442},
 primaryClass = {astro-ph.EP},
       adsurl = {https://ui.adsabs.harvard.edu/abs/2014MNRAS.439.2781M}
}

@ARTICLE{Hodgkin2021,
       author = {{Hodgkin}, S.~T. and {Harrison}, D.~L. and {Breedt}, E. and {Wevers}, T. and {Rixon}, G. and {Delgado}, A. and {Yoldas}, A. and {Kostrzewa-Rutkowska}, Z. and {Wyrzykowski}, {\L}. and {van Leeuwen}, M. and {Blagorodnova}, N. and {Campbell}, H. and {Eappachen}, D. and {Fraser}, M. and {Ihanec}, N. and {Koposov}, S.~E. and {Kruszy{\'n}ska}, K. and {Marton}, G. and {Rybicki}, K.~A. and {Brown}, A.~G.~A. and {Burgess}, P.~W. and {Busso}, G. and {Cowell}, S. and {De Angeli}, F. and {Diener}, C. and {Evans}, D.~W. and {Gilmore}, G. and {Holland}, G. and {Jonker}, P.~G. and {van Leeuwen}, F. and {Mignard}, F. and {Osborne}, P.~J. and {Portell}, J. and {Prusti}, T. and {Richards}, P.~J. and {Riello}, M. and {Seabroke}, G.~M. and {Walton}, N.~A. and {{\'A}brah{\'a}m}, P. and {Altavilla}, G. and {Baker}, S.~G. and {Bastian}, U. and {O'Brien}, P. and {de Bruijne}, J. and {Butterley}, T. and {Carrasco}, J.~M. and {Casta{\~n}eda}, J. and {Clark}, J.~S. and {Clementini}, G. and {Copperwheat}, C.~M. and {Cropper}, M. and {Damljanovic}, G. and {Davidson}, M. and {Davis}, C.~J. and {Dennefeld}, M. and {Dhillon}, V.~S. and {Dolding}, C. and {Dominik}, M. and {Esquej}, P. and {Eyer}, L. and {Fabricius}, C. and {Fridman}, M. and {Froebrich}, D. and {Garralda}, N. and {Gomboc}, A. and {Gonz{\'a}lez-Vidal}, J.~J. and {Guerra}, R. and {Hambly}, N.~C. and {Hardy}, L.~K. and {Holl}, B. and {Hourihane}, A. and {Japelj}, J. and {Kann}, D.~A. and {Kiss}, C. and {Knigge}, C. and {Kolb}, U. and {Komossa}, S. and {K{\'o}sp{\'a}l}, {\'A}. and {Kov{\'a}cs}, G. and {Kun}, M. and {Leto}, G. and {Lewis}, F. and {Littlefair}, S.~P. and {Mahabal}, A.~A. and {Mundell}, C.~G. and {Nagy}, Z. and {Padeletti}, D. and {Palaversa}, L. and {Pigulski}, A. and {Pretorius}, M.~L. and {van Reeven}, W. and {Ribeiro}, V.~A.~R.~M. and {Roelens}, M. and {Rowell}, N. and {Schartel}, N. and {Scholz}, A. and {Schwope}, A. and {Sip{\H{o}}cz}, B.~M. and {Smartt}, S.~J. and {Smith}, M.~D. and {Serraller}, I. and {Steeghs}, D. and {Sullivan}, M. and {Szabados}, L. and {Szegedi-Elek}, E. and {Tisserand}, P. and {Tomasella}, L. and {van Velzen}, S. and {Whitelock}, P.~A. and {Wilson}, R.~W. and {Young}, D.~R.},
        title = "{Gaia Early Data Release 3. Gaia photometric science alerts}",
      journal = {\aap},
         year = 2021,
        month = aug,
       volume = {652},
          eid = {A76},
        pages = {A76},
          doi = {10.1051/0004-6361/202140735},
archivePrefix = {arXiv},
       eprint = {2106.01394},
 primaryClass = {astro-ph.IM},
       adsurl = {https://ui.adsabs.harvard.edu/abs/2021A&A...652A..76H}
}

@ARTICLE{Bashi2022,
       author = {{Bashi}, D. and {Shahaf}, S. and {Mazeh}, T. and {Faigler}, S. and {Dong}, S. and {El-Badry}, K. and {Rix}, H.~W. and {Jorissen}, A.},
        title = "{Gaia spectroscopic orbits validated with LAMOST and GALAH radial velocities}",
      journal = {\mnras},
         year = 2022,
        month = dec,
       volume = {517},
       number = {3},
        pages = {3888-3903},
          doi = {10.1093/mnras/stac2928},
archivePrefix = {arXiv},
       eprint = {2207.08832},
 primaryClass = {astro-ph.SR},
       adsurl = {https://ui.adsabs.harvard.edu/abs/2022MNRAS.517.3888B}
}

@ARTICLE{Auvergne2009,
  author  = {{Auvergne}, M. and {Bodin}, P. and {Boisnard}, L. and
             {Buey}, J.-T. and {Chaintreuil}, S. and others},
  title   = {The CoRoT satellite in flight: Description and performance},
  journal = {\aap},
  year    = {2009},
  volume  = {506},
  pages   = {411--424},
  doi     = {10.1051/0004-6361/200810860},
  eprint  = {0901.2206}
}

@article{DR4-DPACP-258,
	author = {{Chornay}, N. and {Holl}, B. and {Rimoldini}, L. and others},
	title = "{Gaia Data Release 4: Supervised classification of variable sources}",
	year = 2026,
	journal = {\aap},
	note = {{Gaia} DR4 SI}
}

@article{DR4-DPACP-255,
	author = {{Eyer}, L. and {Audard}, M. and {Chaudet}, C. and {Chornay}, N. and others},
	title = "{Gaia Data Release 4: Summary of the variability processing and analysis}",
	year = 2026,
	journal = {\aap},
	note = {{Gaia} DR4 SI}
}

@article{Giovinazzi2024,
  author = {Giovinazzi, Mark R. and Cale, Bryson and Eastman, Jason D. and Rodriguez, Joseph E. and Blake, Cullen H. and Stassun, Keivan G. and Beatty, Thomas G. and McCrady, Nate and Vanderburg, Andrew and Kunimoto, Michelle and Kraus, Adam L. and Twicken, Joseph and Dedrick, Cayla M. and Horner, Jonathan and Johnson, John A. and Johnson, Samson A. and Plavchan, Peter and Sliski, David H. and Wilson, Maurice L. and Wittenmyer, Robert A. and Wright, Jason T. and Johnson, Marshall C. and Rose, Mark E. and Cornachione, Matthew},
  title = {{Trials and Tribulations in the Reanalysis of KELT-24 b: A Case Study for the Importance of Stellar Modeling}},
  journal = {\aj},
  year = {2024},
  volume = {168},
  pages = {118},
  doi = {10.3847/1538-3881/ad55ec}
}

@ARTICLE{2010A&A...524A..25T,
       author = {{Triaud}, A.~H.~M.~J. and {Collier Cameron}, A. and {Queloz}, D. and {Anderson}, D.~R. and {Gillon}, M. and {Hebb}, L. and {Hellier}, C. and {Loeillet}, B. and {Maxted}, P.~F.~L. and {Mayor}, M. and {Pepe}, F. and {Pollacco}, D. and {S{\'e}gransan}, D. and {Smalley}, B. and {Udry}, S. and {West}, R.~G. and {Wheatley}, P.~J.},
        title = "{Spin-orbit angle measurements for six southern transiting planets. New insights into the dynamical origins of hot Jupiters}",
      journal = {\aap},
         year = 2010,
        month = dec,
       volume = {524},
          eid = {A25},
        pages = {A25},
          doi = {10.1051/0004-6361/201014525},
archivePrefix = {arXiv},
       eprint = {1008.2353},
 primaryClass = {astro-ph.EP},
       adsurl = {https://ui.adsabs.harvard.edu/abs/2010A&A...524A..25T}
}

@ARTICLE{Southworth2026,
  author  = {{Southworth}, J.},
  title   = {{TEPCat}: The Transiting Extrasolar Planet Catalogue},
  journal = {Universe},
  year    = {2026},
  volume  = {12},
  number  = {3},
  eid     = {62},
  pages   = {62},
  doi     = {10.3390/universe12030062},
  eprint  = {2602.23102},
  archivePrefix = {arXiv},
  primaryClass  = {astro-ph.EP}
}

@article{christiansen2025nasa,
  title={The nasa exoplanet archive and exoplanet follow-up observing program: Data, tools, and usage},
  author={Christiansen, Jessie L and McElroy, Douglas L and Harbut, Marcy and Ciardi, David R and Crane, Megan and Good, John and Hardegree-Ullman, Kevin K and Kesseli, Aurora Y and Lund, Michael B and Lynn, Meca and others},
  journal={PSJ},
  volume={6},
  number={8},
  pages={186},
  year={2025},
  publisher={The American Astronomical Society}
}

@ARTICLE{GaiaCollaboration2016,
       author = {{Gaia Collaboration} and {Prusti}, T. and {de Bruijne}, J.~H.~J. and {Brown}, A.~G.~A. and {Vallenari}, A. and {Babusiaux}, C. and {Bailer-Jones}, C.~A.~L. and {Bastian}, U. and {Biermann}, M. and {Evans}, D.~W. and {Eyer}, L. and {Jansen}, F. and {Jordi}, C. and {Klioner}, S.~A. and {Lammers}, U. and {Lindegren}, L. and {Luri}, X. and {Mignard}, F. and {Milligan}, D.~J. and {Panem}, C. and {Poinsignon}, V. and {Pourbaix}, D. and {Randich}, S. and {Sarri}, G. and {Sartoretti}, P. and {Siddiqui}, H.~I. and {Soubiran}, C. and {Valette}, V. and {van Leeuwen}, F. and {Walton}, N.~A. and {Aerts}, C. and {Arenou}, F. and {Cropper}, M. and {Drimmel}, R. and {H{\o}g}, E. and {Katz}, D. and {Lattanzi}, M.~G. and {O'Mullane}, W. and {Grebel}, E.~K. and {Holland}, A.~D. and {Huc}, C. and {Passot}, X. and {Bramante}, L. and {Cacciari}, C. and {Casta{\~n}eda}, J. and {Chaoul}, L. and {Cheek}, N. and {De Angeli}, F. and {Fabricius}, C. and {Guerra}, R. and {Hern{\'a}ndez}, J. and {Jean-Antoine-Piccolo}, A. and {Masana}, E. and {Messineo}, R. and {Mowlavi}, N. and {Nienartowicz}, K. and {Ord{\'o}{\~n}ez-Blanco}, D. and {Panuzzo}, P. and {Portell}, J. and {Richards}, P.~J. and {Riello}, M. and {Seabroke}, G.~M. and {Tanga}, P. and {Th{\'e}venin}, F. and {Torra}, J. and {Els}, S.~G. and {Gracia-Abril}, G. and {Comoretto}, G. and {Garcia-Reinaldos}, M. and {Lock}, T. and {Mercier}, E. and {Altmann}, M. and {Andrae}, R. and {Astraatmadja}, T.~L. and {Bellas-Velidis}, I. and {Benson}, K. and {Berthier}, J. and {Blomme}, R. and {Busso}, G. and {Carry}, B. and {Cellino}, A. and {Clementini}, G. and {Cowell}, S. and {Creevey}, O. and {Cuypers}, J. and {Davidson}, M. and {De Ridder}, J. and {de Torres}, A. and {Delchambre}, L. and {Dell'Oro}, A. and {Ducourant}, C. and {Fr{\'e}mat}, Y. and {Garc{\'\i}a-Torres}, M. and {Gosset}, E. and {Halbwachs}, J.-L. and {Hambly}, N.~C. and {Harrison}, D.~L. and {Hauser}, M. and {Hestroffer}, D. and {Hodgkin}, S.~T. and {Huckle}, H.~E. and {Hutton}, A. and {Jasniewicz}, G. and {Jordan}, S. and {Kontizas}, M. and {Korn}, A.~J. and {Lanzafame}, A.~C. and {Manteiga}, M. and {Moitinho}, A. and {Muinonen}, K. and {Osinde}, J. and {Pancino}, E. and {Pauwels}, T. and {Petit}, J.-M. and {Recio-Blanco}, A. and {Robin}, A.~C. and {Sarro}, L.~M. and {Siopis}, C. and {Smith}, M. and {Smith}, K.~W. and {Sozzetti}, A. and {Thuillot}, W. and {van Reeven}, W. and {Viala}, Y. and {Abbas}, U. and {Abreu Aramburu}, A. and {Accart}, S. and {Aguado}, J.~J. and {Allan}, P.~M. and {Allasia}, W. and {Altavilla}, G. and {{\'A}lvarez}, M.~A. and {Alves}, J. and {Anderson}, R.~I. and {Andrei}, A.~H. and {Anglada Varela}, E. and {Antiche}, E. and {Antoja}, T. and {Ant{\'o}n}, S. and {Arcay}, B. and {Atzei}, A. and {Ayache}, L. and {Bach}, N. and {Baker}, S.~G. and {Balaguer-N{\'u}{\~n}ez}, L. and {Barache}, C. and {Barata}, C. and {Barbier}, A. and {Barblan}, F. and {Baroni}, M. and {Barrado y Navascu{\'e}s}, D. and {Barros}, M. and {Barstow}, M.~A. and {Becciani}, U. and {Bellazzini}, M. and {Bellei}, G. and {Bello Garc{\'\i}a}, A. and {Belokurov}, V. and {Bendjoya}, P. and {Berihuete}, A. and {Bianchi}, L. and {Bienaym{\'e}}, O. and {Billebaud}, F. and {Blagorodnova}, N. and {Blanco-Cuaresma}, S. and {Boch}, T. and {Bombrun}, A. and {Borrachero}, R. and {Bouquillon}, S. and {Bourda}, G. and {Bouy}, H. and {Bragaglia}, A. and {Breddels}, M.~A. and {Brouillet}, N. and {Br{\"u}semeister}, T. and {Bucciarelli}, B. and {Budnik}, F. and {Burgess}, P. and {Burgon}, R. and {Burlacu}, A. and {Busonero}, D. and {Buzzi}, R. and {Caffau}, E. and {Cambras}, J. and {Campbell}, H. and {Cancelliere}, R. and {Cantat-Gaudin}, T. and {Carlucci}, T. and {Carrasco}, J.~M. and {Castellani}, M. and {Charlot}, P. and {Charnas}, J. and {Charvet}, P. and {Chassat}, F. and {Chiavassa}, A. and {Clotet}, M. and {Cocozza}, G. and {Collins}, R.~S. and {Collins}, P. and {Costigan}, G.},
        title = "{The Gaia mission}",
      journal = {\aap},
         year = 2016,
        month = nov,
       volume = {595},
          eid = {A1},
        pages = {A1},
          doi = {10.1051/0004-6361/201629272},
archivePrefix = {arXiv},
       eprint = {1609.04153},
 primaryClass = {astro-ph.IM},
       adsurl = {https://ui.adsabs.harvard.edu/abs/2016A&A...595A...1G}
}

@ARTICLE{GaiaCollaboration2023,
       author = {{Gaia Collaboration} and {Vallenari}, A. and {Brown}, A.~G.~A. and {Prusti}, T. and {de Bruijne}, J.~H.~J. and {Arenou}, F. and {Babusiaux}, C. and {Biermann}, M. and {Creevey}, O.~L. and {Ducourant}, C. and {Evans}, D.~W. and {Eyer}, L. and {Guerra}, R. and {Hutton}, A. and {Jordi}, C. and {Klioner}, S.~A. and {Lammers}, U.~L. and {Lindegren}, L. and {Luri}, X. and {Mignard}, F. and {Panem}, C. and {Pourbaix}, D. and {Randich}, S. and {Sartoretti}, P. and {Soubiran}, C. and {Tanga}, P. and {Walton}, N.~A. and {Bailer-Jones}, C.~A.~L. and {Bastian}, U. and {Drimmel}, R. and {Jansen}, F. and {Katz}, D. and {Lattanzi}, M.~G. and {van Leeuwen}, F. and {Bakker}, J. and {Cacciari}, C. and {Casta{\~n}eda}, J. and {De Angeli}, F. and {Fabricius}, C. and {Fouesneau}, M. and {Fr{\'e}mat}, Y. and {Galluccio}, L. and {Guerrier}, A. and {Heiter}, U. and {Masana}, E. and {Messineo}, R. and {Mowlavi}, N. and {Nicolas}, C. and {Nienartowicz}, K. and {Pailler}, F. and {Panuzzo}, P. and {Riclet}, F. and {Roux}, W. and {Seabroke}, G.~M. and {Sordo}, R. and {Th{\'e}venin}, F. and {Gracia-Abril}, G. and {Portell}, J. and {Teyssier}, D. and {Altmann}, M. and {Andrae}, R. and {Audard}, M. and {Bellas-Velidis}, I. and {Benson}, K. and {Berthier}, J. and {Blomme}, R. and {Burgess}, P.~W. and {Busonero}, D. and {Busso}, G. and {C{\'a}novas}, H. and {Carry}, B. and {Cellino}, A. and {Cheek}, N. and {Clementini}, G. and {Damerdji}, Y. and {Davidson}, M. and {de Teodoro}, P. and {Nu{\~n}ez Campos}, M. and {Delchambre}, L. and {Dell'Oro}, A. and {Esquej}, P. and {Fern{\'a}ndez-Hern{\'a}ndez}, J. and {Fraile}, E. and {Garabato}, D. and {Garc{\'\i}a-Lario}, P. and {Gosset}, E. and {Haigron}, R. and {Halbwachs}, J.-L. and {Hambly}, N.~C. and {Harrison}, D.~L. and {Hern{\'a}ndez}, J. and {Hestroffer}, D. and {Hodgkin}, S.~T. and {Holl}, B. and {Jan{\ss}en}, K. and {Jevardat de Fombelle}, G. and {Jordan}, S. and {Krone-Martins}, A. and {Lanzafame}, A.~C. and {L{\"o}ffler}, W. and {Marchal}, O. and {Marrese}, P.~M. and {Moitinho}, A. and {Muinonen}, K. and {Osborne}, P. and {Pancino}, E. and {Pauwels}, T. and {Recio-Blanco}, A. and {Reyl{\'e}}, C. and {Riello}, M. and {Rimoldini}, L. and {Roegiers}, T. and {Rybizki}, J. and {Sarro}, L.~M. and {Siopis}, C. and {Smith}, M. and {Sozzetti}, A. and {Utrilla}, E. and {van Leeuwen}, M. and {Abbas}, U. and {{\'A}brah{\'a}m}, P. and {Abreu Aramburu}, A. and {Aerts}, C. and {Aguado}, J.~J. and {Ajaj}, M. and {Aldea-Montero}, F. and {Altavilla}, G. and {{\'A}lvarez}, M.~A. and {Alves}, J. and {Anders}, F. and {Anderson}, R.~I. and {Anglada Varela}, E. and {Antoja}, T. and {Baines}, D. and {Baker}, S.~G. and {Balaguer-N{\'u}{\~n}ez}, L. and {Balbinot}, E. and {Balog}, Z. and {Barache}, C. and {Barbato}, D. and {Barros}, M. and {Barstow}, M.~A. and {Bartolom{\'e}}, S. and {Bassilana}, J.-L. and {Bauchet}, N. and {Becciani}, U. and {Bellazzini}, M. and {Berihuete}, A. and {Bernet}, M. and {Bertone}, S. and {Bianchi}, L. and {Binnenfeld}, A. and {Blanco-Cuaresma}, S. and {Blazere}, A. and {Boch}, T. and {Bombrun}, A. and {Bossini}, D. and {Bouquillon}, S. and {Bragaglia}, A. and {Bramante}, L. and {Breedt}, E. and {Bressan}, A. and {Brouillet}, N. and {Brugaletta}, E. and {Bucciarelli}, B. and {Burlacu}, A. and {Butkevich}, A.~G. and {Buzzi}, R. and {Caffau}, E. and {Cancelliere}, R. and {Cantat-Gaudin}, T. and {Carballo}, R. and {Carlucci}, T. and {Carnerero}, M.~I. and {Carrasco}, J.~M. and {Casamiquela}, L. and {Castellani}, M. and {Castro-Ginard}, A. and {Chaoul}, L. and {Charlot}, P. and {Chemin}, L. and {Chiaramida}, V. and {Chiavassa}, A. and {Chornay}, N. and {Comoretto}, G. and {Contursi}, G. and {Cooper}, W.~J. and {Cornez}, T. and {Cowell}, S. and {Crifo}, F. and {Cropper}, M. and {Crosta}, M. and {Crowley}, C. and {Dafonte}, C. and {Dapergolas}, A. and {David}, M. and {David}, P. and {de Laverny}, P. and {De Luise}, F. and {De March}, R.},
        title = "{Gaia Data Release 3. Summary of the content and survey properties}",
      journal = {\aap},
         year = 2023,
        month = jun,
       volume = {674},
          eid = {A1},
        pages = {A1},
          doi = {10.1051/0004-6361/202243940},
archivePrefix = {arXiv},
       eprint = {2208.00211},
 primaryClass = {astro-ph.GA},
       adsurl = {https://ui.adsabs.harvard.edu/abs/2023A&A...674A...1G}
}

@ARTICLE{2000ApJ...529L..41H,
       author = {{Henry}, Gregory W. and {Marcy}, Geoffrey W. and {Butler}, R. Paul and {Vogt}, Steven S.},
        title = "{A Transiting ``51 Peg-like'' Planet}",
      journal = {\apjl},
         year = 2000,
        month = jan,
       volume = {529},
       number = {1},
        pages = {L41-L44},
          doi = {10.1086/312458},
       adsurl = {https://ui.adsabs.harvard.edu/abs/2000ApJ...529L..41H}
}

@ARTICLE{2000ApJ...529L..45C,
       author = {{Charbonneau}, David and {Brown}, Timothy M. and {Latham}, David W. and {Mayor}, Michel},
        title = "{Detection of Planetary Transits Across a Sun-like Star}",
      journal = {\apjl},
         year = 2000,
        month = jan,
       volume = {529},
       number = {1},
        pages = {L45-L48},
          doi = {10.1086/312457},
archivePrefix = {arXiv},
       eprint = {astro-ph/9911436},
 primaryClass = {astro-ph},
       adsurl = {https://ui.adsabs.harvard.edu/abs/2000ApJ...529L..45C}
}

@ARTICLE{2002ApJ...580L.171M,
       author = {{Mandel}, Kaisey and {Agol}, Eric},
        title = "{Analytic Light Curves for Planetary Transit Searches}",
      journal = {\apjl},
         year = 2002,
        month = dec,
       volume = {580},
       number = {2},
        pages = {L171-L175},
          doi = {10.1086/345520},
archivePrefix = {arXiv},
       eprint = {astro-ph/0210099},
 primaryClass = {astro-ph},
       adsurl = {https://ui.adsabs.harvard.edu/abs/2002ApJ...580L.171M}
}

@ARTICLE{2002A&A...391..369K,
       author = {{Kov{\'a}cs}, G. and {Zucker}, S. and {Mazeh}, T.},
        title = "{A box-fitting algorithm in the search for periodic transits}",
      journal = {\aap},
         year = 2002,
        month = aug,
       volume = {391},
        pages = {369-377},
          doi = {10.1051/0004-6361:20020802},
archivePrefix = {arXiv},
       eprint = {astro-ph/0206099},
 primaryClass = {astro-ph},
       adsurl = {https://ui.adsabs.harvard.edu/abs/2002A&A...391..369K}
}

@ARTICLE{2021PASP..133b4502P,
       author = {{Panahi}, Aviad and {Zucker}, Shay},
        title = "{Sparse Box-fitting Least Squares}",
      journal = {\pasp},
         year = 2021,
        month = feb,
       volume = {133},
       number = {1020},
          eid = {024502},
        pages = {024502},
          doi = {10.1088/1538-3873/abd9ab},
archivePrefix = {arXiv},
       eprint = {2103.06193},
 primaryClass = {astro-ph.IM},
       adsurl = {https://ui.adsabs.harvard.edu/abs/2021PASP..133b4502P}
}

@ARTICLE{2025A&A...693A.124G,
       author = {{Gosset}, E. and {Damerdji}, Y. and {Morel}, T. and {Delchambre}, L. and {Halbwachs}, J.-L. and {Sadowski}, G. and {Pourbaix}, D. and {Sozzetti}, A. and {Panuzzo}, P. and {Arenou}, F.},
        title = "{Gaia Data Release 3: Spectroscopic binary-star orbital solutions: The SB1 processing chain}",
      journal = {\aap},
         year = 2025,
        month = jan,
       volume = {693},
          eid = {A124},
        pages = {A124},
          doi = {10.1051/0004-6361/202450600},
archivePrefix = {arXiv},
       eprint = {2410.14372},
 primaryClass = {astro-ph.SR},
       adsurl = {https://ui.adsabs.harvard.edu/abs/2025A&A...693A.124G}
}

@ARTICLE{Cropper2018,
       author = {{Cropper}, M. and {Katz}, D. and {Sartoretti}, P. and {Prusti}, T. and {de Bruijne}, J.~H.~J. and {Chassat}, F. and {Charvet}, P. and {Boyadjian}, J. and {Perryman}, M. and {Sarri}, G. and {Gare}, P. and {Erdmann}, M. and {Munari}, U. and {Zwitter}, T. and {Wilkinson}, M. and {Arenou}, F. and {Vallenari}, A. and {G{\'o}mez}, A. and {Panuzzo}, P. and {Seabroke}, G. and {Allende Prieto}, C. and {Benson}, K. and {Marchal}, O. and {Huckle}, H. and {Smith}, M. and {Dolding}, C. and {Jan{\ss}en}, K. and {Viala}, Y. and {Blomme}, R. and {Baker}, S. and {Boudreault}, S. and {Crifo}, F. and {Soubiran}, C. and {Fr{\'e}mat}, Y. and {Jasniewicz}, G. and {Guerrier}, A. and {Guy}, L.~P. and {Turon}, C. and {Jean-Antoine-Piccolo}, A. and {Th{\'e}venin}, F. and {David}, M. and {Gosset}, E. and {Damerdji}, Y.},
        title = "{Gaia Data Release 2. Gaia Radial Velocity Spectrometer}",
      journal = {\aap},
         year = 2018,
        month = aug,
       volume = {616},
          eid = {A5},
        pages = {A5},
          doi = {10.1051/0004-6361/201832763},
archivePrefix = {arXiv},
       eprint = {1804.09369},
 primaryClass = {astro-ph.IM},
       adsurl = {https://ui.adsabs.harvard.edu/abs/2018A&A...616A...5C}
}

@ARTICLE{Katz2023,
       author = {{Katz}, D. and {Sartoretti}, P. and {Guerrier}, A. and {Panuzzo}, P. and {Seabroke}, G.~M. and {Th{\'e}venin}, F. and {Cropper}, M. and {Benson}, K. and {Blomme}, R. and {Haigron}, R. and {Marchal}, O. and {Smith}, M. and {Baker}, S. and {Chemin}, L. and {Damerdji}, Y. and {David}, M. and {Dolding}, C. and {Fr{\'e}mat}, Y. and {Gosset}, E. and {Jan{\ss}en}, K. and {Jasniewicz}, G. and {Lobel}, A. and {Plum}, G. and {Samaras}, N. and {Snaith}, O. and {Soubiran}, C. and {Vanel}, O. and {Zwitter}, T. and {Antoja}, T. and {Arenou}, F. and {Babusiaux}, C. and {Brouillet}, N. and {Caffau}, E. and {Di Matteo}, P. and {Fabre}, C. and {Fabricius}, C. and {Fragkoudi}, F. and {Haywood}, M. and {Huckle}, H.~E. and {Hottier}, C. and {Lasne}, Y. and {Leclerc}, N. and {Mastrobuono-Battisti}, A. and {Royer}, F. and {Teyssier}, D. and {Zorec}, J. and {Crifo}, F. and {Jean-Antoine Piccolo}, A. and {Turon}, C. and {Viala}, Y.},
        title = "{Gaia Data Release 3. Properties and validation of the radial velocities}",
      journal = {\aap},
         year = 2023,
        month = jun,
       volume = {674},
          eid = {A5},
        pages = {A5},
          doi = {10.1051/0004-6361/202244220},
archivePrefix = {arXiv},
       eprint = {2206.05902},
 primaryClass = {astro-ph.GA},
       adsurl = {https://ui.adsabs.harvard.edu/abs/2023A&A...674A...5K}
}

@INCOLLECTION{2010exop.book...55W,
       author = {{Winn}, J.~N.},
        title = "{Exoplanet Transits and Occultations}",
    booktitle = {Exoplanets},
    publisher = {University of Arizona Press},
      address = {Tucson, AZ},
         year = 2010,
       editor = {{Seager}, S.},
        pages = {55-77},
          doi = {10.48550/arXiv.1001.2010},
       adsurl = {https://ui.adsabs.harvard.edu/abs/2010exop.book...55W}
}

@ARTICLE{DziganZucker2012,
       author = {{Dzigan}, Yifat and {Zucker}, Shay},
        title = "{Detection of Transiting Jovian Exoplanets by Gaia Photometry{\textemdash}Expected Yield}",
      journal = {\apjl},
         year = 2012,
        month = jul,
       volume = {753},
       number = {1},
          eid = {L1},
        pages = {L1},
          doi = {10.1088/2041-8205/753/1/L1},
archivePrefix = {arXiv},
       eprint = {1205.4725},
 primaryClass = {astro-ph.EP},
       adsurl = {https://ui.adsabs.harvard.edu/abs/2012ApJ...753L...1D}
}

@article{Hog2002,
author = {Høg, Erik},
year = {2002},
month = {04},
pages = {139-142},
title = {Detection of Extra-Solar Planets by GAIA Photometry},
volume = {280},
isbn = {978-94-010-3911-6},
journal = {Ap\&SS},
doi = {10.1023/A:1015587130229}
}

@ARTICLE{Robichon2000,
       author = {{Robichon}, N. and {Arenou}, F.},
        title = "{HD 209458 planetary transits from Hipparcos photometry}",
      journal = {\aap},
         year = 2000,
        month = mar,
       volume = {355},
        pages = {295-298},
       adsurl = {https://ui.adsabs.harvard.edu/abs/2000A&A...355..295R}
}

@PROCEEDINGS{HIPPARCOS,
        title = "{The HIPPARCOS and TYCHO catalogues. Astrometric and photometric star catalogues derived from the ESA HIPPARCOS Space Astrometry Mission}",
    booktitle = {ESA Special Publication},
         year = 1997,
       editor = {{ESA}},
       series = {ESA Special Publication},
       volume = {1200},
        month = jan,
       adsurl = {https://ui.adsabs.harvard.edu/abs/1997ESASP1200.....E}
}

@INPROCEEDINGS{Robichon2002,
       author = {{Robichon}, N.},
        title = "{Detection of Transits of Extrasolar Planets with GAIA}",
    booktitle = {EAS Publications Series},
         year = 2002,
       editor = {{Bienayme}, Olivier and {Turon}, Catherine},
       series = {EAS Publications Series},
       volume = {2},
        month = jan,
    publisher = {EDP},
        pages = {215-221},
          doi = {10.1051/eas:2002020},
       adsurl = {https://ui.adsabs.harvard.edu/abs/2002EAS.....2..215R}
}

@ARTICLE{2004PASP..116..266B,
       author = {{Bakos}, G. and {Noyes}, R.~W. and {Kov{\'a}cs}, G. and {Stanek}, K.~Z. and {Sasselov}, D.~D. and {Domsa}, I.},
        title = "{Wide-Field Millimagnitude Photometry with the HAT: A Tool for Extrasolar Planet Detection}",
      journal = {\pasp},
         year = 2004,
        month = mar,
       volume = {116},
       number = {817},
        pages = {266-277},
          doi = {10.1086/382735},
archivePrefix = {arXiv},
       eprint = {astro-ph/0401219},
 primaryClass = {astro-ph},
       adsurl = {https://ui.adsabs.harvard.edu/abs/2004PASP..116..266B}
}

@ARTICLE{2006PASP..118.1407P,
       author = {{Pollacco}, D.~L. and {Skillen}, I. and {Collier Cameron}, A. and {Christian}, D.~J. and {Hellier}, C. and {Irwin}, J. and {Lister}, T.~A. and {Street}, R.~A. and {West}, R.~G. and {Anderson}, D.~R. and {Clarkson}, W.~I. and {Deeg}, H. and {Enoch}, B. and {Evans}, A. and {Fitzsimmons}, A. and {Haswell}, C.~A. and {Hodgkin}, S. and {Horne}, K. and {Kane}, S.~R. and {Keenan}, F.~P. and {Maxted}, P.~F.~L. and {Norton}, A.~J. and {Osborne}, J. and {Parley}, N.~R. and {Ryans}, R.~S.~I. and {Smalley}, B. and {Wheatley}, P.~J. and {Wilson}, D.~M.},
        title = "{The WASP Project and the SuperWASP Cameras}",
      journal = {\pasp},
         year = 2006,
        month = oct,
       volume = {118},
       number = {848},
        pages = {1407-1418},
          doi = {10.1086/508556},
archivePrefix = {arXiv},
       eprint = {astro-ph/0608454},
 primaryClass = {astro-ph},
       adsurl = {https://ui.adsabs.harvard.edu/abs/2006PASP..118.1407P}
}

@article{2003ApJ...585.1038S,
  author = {Seager, S. and Mall{\'e}n-Ornelas, G.},
  title = {{A Unique Solution of Planet and Star Parameters from an Extrasolar Planet Transit Light Curve}},
  journal = {\apj},
  year = {2003},
  volume = {585},
  pages = {1038--1055},
  doi = {10.1086/346105}
}

@ARTICLE{Howell2014,
       author = {{Howell}, Steve B. and {Sobeck}, Charlie and {Haas}, Michael and {Still}, Martin and {Barclay}, Thomas and {Mullally}, Fergal and {Troeltzsch}, John and {Aigrain}, Suzanne and {Bryson}, Stephen T. and {Caldwell}, Doug and {Chaplin}, William J. and {Cochran}, William D. and {Huber}, Daniel and {Marcy}, Geoffrey W. and {Miglio}, Andrea and {Najita}, Joan R. and {Smith}, Marcie and {Twicken}, J.~D. and {Fortney}, Jonathan J.},
        title = "{The K2 Mission: Characterization and Early Results}",
      journal = {\pasp},
         year = 2014,
        month = apr,
       volume = {126},
       number = {938},
        pages = {398},
          doi = {10.1086/676406},
archivePrefix = {arXiv},
       eprint = {1402.5163},
 primaryClass = {astro-ph.IM},
       adsurl = {https://ui.adsabs.harvard.edu/abs/2014PASP..126..398H}
}

@ARTICLE{Borucki2010,
       author = {{Borucki}, William J. and {Koch}, David and {Basri}, Gibor and {Batalha}, Natalie and {Brown}, Timothy and {Caldwell}, Douglas and {Caldwell}, John and {Christensen-Dalsgaard}, J{\o}rgen and {Cochran}, William D. and {DeVore}, Edna and {Dunham}, Edward W. and {Dupree}, Andrea K. and {Gautier}, Thomas N. and {Geary}, John C. and {Gilliland}, Ronald and {Gould}, Alan and {Howell}, Steve B. and {Jenkins}, Jon M. and {Kondo}, Yoji and {Latham}, David W. and {Marcy}, Geoffrey W. and {Meibom}, S{\o}ren and {Kjeldsen}, Hans and {Lissauer}, Jack J. and {Monet}, David G. and {Morrison}, David and {Sasselov}, Dimitar and {Tarter}, Jill and {Boss}, Alan and {Brownlee}, Don and {Owen}, Toby and {Buzasi}, Derek and {Charbonneau}, David and {Doyle}, Laurance and {Fortney}, Jonathan and {Ford}, Eric B. and {Holman}, Matthew J. and {Seager}, Sara and {Steffen}, Jason H. and {Welsh}, William F. and {Rowe}, Jason and {Anderson}, Howard and {Buchhave}, Lars and {Ciardi}, David and {Walkowicz}, Lucianne and {Sherry}, William and {Horch}, Elliott and {Isaacson}, Howard and {Everett}, Mark E. and {Fischer}, Debra and {Torres}, Guillermo and {Johnson}, John Asher and {Endl}, Michael and {MacQueen}, Phillip and {Bryson}, Stephen T. and {Dotson}, Jessie and {Haas}, Michael and {Kolodziejczak}, Jeffrey and {Van Cleve}, Jeffrey and {Chandrasekaran}, Hema and {Twicken}, Joseph D. and {Quintana}, Elisa V. and {Clarke}, Bruce D. and {Allen}, Christopher and {Li}, Jie and {Wu}, Haley and {Tenenbaum}, Peter and {Verner}, Ekaterina and {Bruhweiler}, Frederick and {Barnes}, Jason and {Prsa}, Andrej},
        title = "{Kepler Planet-Detection Mission: Introduction and First Results}",
      journal = {Science},
         year = 2010,
        month = feb,
       volume = {327},
       number = {5968},
        pages = {977},
          doi = {10.1126/science.1185402},
       adsurl = {https://ui.adsabs.harvard.edu/abs/2010Sci...327..977B}
}

@ARTICLE{Koch2010,
       author = {{Koch}, David G. and {Borucki}, William J. and {Basri}, Gibor and {Batalha}, Natalie M. and {Brown}, Timothy M. and {Caldwell}, Douglas and {Christensen-Dalsgaard}, J{\o}rgen and {Cochran}, William D. and {DeVore}, Edna and {Dunham}, Edward W. and {Gautier}, III, Thomas N. and {Geary}, John C. and {Gilliland}, Ronald L. and {Gould}, Alan and {Jenkins}, Jon and {Kondo}, Yoji and {Latham}, David W. and {Lissauer}, Jack J. and {Marcy}, Geoffrey and {Monet}, David and {Sasselov}, Dimitar and {Boss}, Alan and {Brownlee}, Donald and {Caldwell}, John and {Dupree}, Andrea K. and {Howell}, Steve B. and {Kjeldsen}, Hans and {Meibom}, S{\o}ren and {Morrison}, David and {Owen}, Tobias and {Reitsema}, Harold and {Tarter}, Jill and {Bryson}, Stephen T. and {Dotson}, Jessie L. and {Gazis}, Paul and {Haas}, Michael R. and {Kolodziejczak}, Jeffrey and {Rowe}, Jason F. and {Van Cleve}, Jeffrey E. and {Allen}, Christopher and {Chandrasekaran}, Hema and {Clarke}, Bruce D. and {Li}, Jie and {Quintana}, Elisa V. and {Tenenbaum}, Peter and {Twicken}, Joseph D. and {Wu}, Hayley},
        title = "{Kepler Mission Design, Realized Photometric Performance, and Early Science}",
      journal = {\apjl},
         year = 2010,
        month = apr,
       volume = {713},
       number = {2},
        pages = {L79-L86},
          doi = {10.1088/2041-8205/713/2/L79},
archivePrefix = {arXiv},
       eprint = {1001.0268},
 primaryClass = {astro-ph.EP},
       adsurl = {https://ui.adsabs.harvard.edu/abs/2010ApJ...713L..79K}
}

@ARTICLE{Ricker2015,
       author = {{Ricker}, George R. and {Winn}, Joshua N. and {Vanderspek}, Roland and {Latham}, David W. and {Bakos}, G{\'a}sp{\'a}r {\'A}. and {Bean}, Jacob L. and {Berta-Thompson}, Zachory K. and {Brown}, Timothy M. and {Buchhave}, Lars and {Butler}, Nathaniel R. and {Butler}, R. Paul and {Chaplin}, William J. and {Charbonneau}, David and {Christensen-Dalsgaard}, J{\o}rgen and {Clampin}, Mark and {Deming}, Drake and {Doty}, John and {De Lee}, Nathan and {Dressing}, Courtney and {Dunham}, Edward W. and {Endl}, Michael and {Fressin}, Francois and {Ge}, Jian and {Henning}, Thomas and {Holman}, Matthew J. and {Howard}, Andrew W. and {Ida}, Shigeru and {Jenkins}, Jon M. and {Jernigan}, Garrett and {Johnson}, John Asher and {Kaltenegger}, Lisa and {Kawai}, Nobuyuki and {Kjeldsen}, Hans and {Laughlin}, Gregory and {Levine}, Alan M. and {Lin}, Douglas and {Lissauer}, Jack J. and {MacQueen}, Phillip and {Marcy}, Geoffrey and {McCullough}, Peter R. and {Morton}, Timothy D. and {Narita}, Norio and {Paegert}, Martin and {Palle}, Enric and {Pepe}, Francesco and {Pepper}, Joshua and {Quirrenbach}, Andreas and {Rinehart}, Stephen A. and {Sasselov}, Dimitar and {Sato}, Bun'ei and {Seager}, Sara and {Sozzetti}, Alessandro and {Stassun}, Keivan G. and {Sullivan}, Peter and {Szentgyorgyi}, Andrew and {Torres}, Guillermo and {Udry}, Stephane and {Villasenor}, Joel},
        title = "{Transiting Exoplanet Survey Satellite (TESS)}",
      journal = {JATIS},
         year = 2015,
        month = jan,
       volume = {1},
          eid = {014003},
        pages = {014003},
          doi = {10.1117/1.JATIS.1.1.014003},
archivePrefix = {arXiv},
       eprint = {1406.0151},
 primaryClass = {astro-ph.EP},
       adsurl = {https://ui.adsabs.harvard.edu/abs/2015JATIS...1a4003R}
}

@ARTICLE{2022A&A...667A..14P,
       author = {{Panahi}, Aviad and {Mazeh}, Tsevi and {Zucker}, Shay and {Latham}, David W. and {Collins}, Karen A. and {Rimoldini}, Lorenzo and {Evans}, Dafydd Wyn and {Eyer}, Laurent},
        title = "{Gaia-TESS synergy: improving the identification of transit candidates}",
      journal = {\aap},
         year = 2022,
        month = nov,
       volume = {667},
          eid = {A14},
        pages = {A14},
          doi = {10.1051/0004-6361/202244207},
archivePrefix = {arXiv},
       eprint = {2209.05845},
 primaryClass = {astro-ph.EP},
       adsurl = {https://ui.adsabs.harvard.edu/abs/2022A&A...667A..14P}
}

@ARTICLE{2022A&A...663A.101P,
       author = {{Panahi}, Aviad and {Zucker}, Shay and {Clementini}, Gisella and {Audard}, Marc and {Binnenfeld}, Avraham and {Cusano}, Felice and {Evans}, Dafydd Wyn and {Gomel}, Roy and {Holl}, Berry and {Ilyin}, Ilya and {de Fombelle}, Gr{\'e}gory Jevardat and {Mazeh}, Tsevi and {Mowlavi}, Nami and {Nienartowicz}, Krzysztof and {Rimoldini}, Lorenzo and {Shahaf}, Sahar and {Eyer}, Laurent},
        title = "{The detection of transiting exoplanets by Gaia}",
      journal = {\aap},
         year = 2022,
        month = jul,
       volume = {663},
          eid = {A101},
        pages = {A101},
          doi = {10.1051/0004-6361/202243497},
archivePrefix = {arXiv},
       eprint = {2205.10197},
 primaryClass = {astro-ph.EP},
       adsurl = {https://ui.adsabs.harvard.edu/abs/2022A&A...663A.101P}
}

@ARTICLE{2022A&A...661A.151H,
       author = {{Holl}, B. and {Perryman}, M. and {Lindegren}, L. and {Segransan}, D. and {Raimbault}, M.},
        title = "{Gaia-predicted brown dwarf detection rates around FGK stars in astrometry, radial velocity, and photometric transits}",
      journal = {\aap},
         year = 2022,
        month = may,
       volume = {661},
          eid = {A151},
        pages = {A151},
          doi = {10.1051/0004-6361/201936393},
archivePrefix = {arXiv},
       eprint = {2109.02647},
 primaryClass = {astro-ph.SR},
       adsurl = {https://ui.adsabs.harvard.edu/abs/2022A&A...661A.151H}
}

@ARTICLE{2024A&A...688A..93H,
       author = {{Hey}, Daniel and {Aerts}, Conny},
        title = "{Confronting sparse Gaia DR3 photometry with TESS for a sample of around 60 000 OBAF-type pulsators}",
      journal = {\aap},
         year = 2024,
        month = aug,
       volume = {688},
          eid = {A93},
        pages = {A93},
          doi = {10.1051/0004-6361/202450489},
archivePrefix = {arXiv},
       eprint = {2405.01539},
 primaryClass = {astro-ph.SR},
       adsurl = {https://ui.adsabs.harvard.edu/abs/2024A&A...688A..93H}
}

@ARTICLE{eyer2023,
       author = {{Eyer}, L. and {Audard}, M. and {Holl}, B. and {Rimoldini}, L. and {Carnerero}, M.~I. and {Clementini}, G. and {De Ridder}, J. and {Distefano}, E. and {Evans}, D.~W. and {Gavras}, P. and {Gomel}, R. and {Lebzelter}, T. and {Marton}, G. and {Mowlavi}, N. and {Panahi}, A. and {Ripepi}, V. and {Wyrzykowski}, {\L}. and {Nienartowicz}, K. and {Jevardat de Fombelle}, G. and {Lecoeur-Taibi}, I. and {Rohrbasser}, L. and {Riello}, M. and {Garc{\'\i}a-Lario}, P. and {Lanzafame}, A.~C. and {Mazeh}, T. and {Raiteri}, C.~M. and {Zucker}, S. and {{\'A}brah{\'a}m}, P. and {Aerts}, C. and {Aguado}, J.~J. and {Anderson}, R.~I. and {Bashi}, D. and {Binnenfeld}, A. and {Faigler}, S. and {Garofalo}, A. and {Karbevska}, L. and {K{\'o}sp{\'a}l}, {\'A}. and {Kruszy{\'n}ska}, K. and {Kun}, M. and {Lanza}, A.~F. and {Leccia}, S. and {Marconi}, M. and {Messina}, S. and {Molinaro}, R. and {Moln{\'a}r}, L. and {Muraveva}, T. and {Musella}, I. and {Nagy}, Z. and {Pagano}, I. and {Palaversa}, L. and {Plachy}, E. and {Pr{\v{s}}a}, A. and {Rybicki}, K.~A. and {Shahaf}, S. and {Szabados}, L. and {Szegedi-Elek}, E. and {Trabucchi}, M. and {Barblan}, F. and {Grenon}, M. and {Roelens}, M. and {S{\"u}veges}, M.},
        title = "{Gaia Data Release 3. Summary of the variability processing and analysis}",
      journal = {\aap},
         year = 2023,
        month = jun,
       volume = {674},
          eid = {A13},
        pages = {A13},
          doi = {10.1051/0004-6361/202244242},
archivePrefix = {arXiv},
       eprint = {2206.06416},
 primaryClass = {astro-ph.SR},
       adsurl = {https://ui.adsabs.harvard.edu/abs/2023A&A...674A..13E}
}

@ARTICLE{SPARTA2020,
       author = {{Shahaf}, Sahar and {Binnenfeld}, Avraham and {Mazeh}, Tsevi and {Zucker}, Shay},
        title = "{SPARTA: SPectroscopic vARiabiliTy Analysis}",
      journal = {Astrophysics Source Code Library},
         year = 2020,
        month = jul,
          eid = {ascl:2007.022},
        pages = {ascl:2007.022},
archivePrefix = {ascl},
       eprint = {2007.022},
       adsurl = {https://ui.adsabs.harvard.edu/abs/2020ascl.soft07022S}
}

@Article{         numpy,
 title         = {Array programming with {NumPy}},
 author        = {Charles R. Harris and K. Jarrod Millman and St{'{e}}fan J.
                 van der Walt and Ralf Gommers and Pauli Virtanen and David
                 Cournapeau and Eric Wieser and Julian Taylor and Sebastian
                 Berg and Nathaniel J. Smith and Robert Kern and Matti Picus
                 and Stephan Hoyer and Marten H. van Kerkwijk and Matthew
                 Brett and Allan Haldane and Jaime Fern{'{a}}ndez del
                 R{'{\i}}o and Mark Wiebe and Pearu Peterson and Pierre
                 G{'{e}}rard-Marchant and Kevin Sheppard and Tyler Reddy and
                 Warren Weckesser and Hameer Abbasi and Christoph Gohlke and
                 Travis E. Oliphant},
 year          = {2020},
 month         = sep,
 journal       = {\nat},
 volume        = {585},
 number        = {7825},
 pages         = {357--362},
 doi           = {10.1038/s41586-020-2649-2},
 publisher     = {Springer Science and Business Media {LLC}},
 url           = {https://doi.org/10.1038/s41586-020-2649-2}
}

@ARTICLE{2020SciPy,
  author  = {Virtanen, Pauli and Gommers, Ralf and Oliphant, Travis E. and
            Haberland, Matt and Reddy, Tyler and Cournapeau, David and
            Burovski, Evgeni and Peterson, Pearu and Weckesser, Warren and
            Bright, Jonathan and {van der Walt}, St{\'e}fan J. and
            Brett, Matthew and Wilson, Joshua and Millman, K. Jarrod and
            Mayorov, Nikolay and Nelson, Andrew R. J. and Jones, Eric and
            Kern, Robert and Larson, Eric and Carey, C J and
            Polat, {\.I}lhan and Feng, Yu and Moore, Eric W. and
            {VanderPlas}, Jake and Laxalde, Denis and Perktold, Josef and
            Cimrman, Robert and Henriksen, Ian and Quintero, E. A. and
            Harris, Charles R. and Archibald, Anne M. and
            Ribeiro, Ant{\^o}nio H. and Pedregosa, Fabian and
            {van Mulbregt}, Paul and {SciPy 1.0 Contributors}},
  title   = {{{SciPy} 1.0: Fundamental Algorithms for Scientific
            Computing in Python}},
  journal = {Nat.\ Methods},
  year    = {2020},
  volume  = {17},
  pages   = {261--272},
  adsurl  = {https://rdcu.be/b08Wh},
  doi     = {10.1038/s41592-019-0686-2},
}

@article{GLSpaper,
  title={The generalised Lomb-Scargle periodogram-a new formalism for the floating-mean and Keplerian periodograms},
  author={Zechmeister, M and K{\"u}rster, M},
  journal={\aap},
  volume={496},
  number={2},
  pages={577--584},
  year={2009},
  publisher={EDP Sciences}
}

@misc{2026gdr4.reptE....V,
  author       = {{van Leeuwen}, F. and others},
  year         = {2026},
  title        = {\href{https://gea.esac.esa.int/archive/documentation/GDR4/index.html}{\textit{Gaia} DR4 documentation}},
  howpublished = {ESA/DPAC}
}

@misc{2026gdr4.reptE..15A,
  author       = {{Audard}, M. and {Eyer}, L. and others},
  year         = {2026},
  title        = {\href{https://gea.esac.esa.int/archive/documentation/GDR4/Data_analysis/chap_cu7var/index.html}{\textit{Gaia} DR4 documentation, Chap.~15: Variability}},
  howpublished = {ESA/DPAC}
}

@misc{2026dr4reptE...5B,
  author       = {{Busso}, G. and others},
  year         = {2026},
  title        = {\href{https://gea.esac.esa.int/archive/documentation/GDR4/Data_processing/chap_cu5pho/index.html}{\textit{Gaia} DR4 documentation, Chap.~5: Photometric data}},
  howpublished = {ESA/DPAC}
}

@misc{2026gdr4.reptE..23D,
  author       = {{De Teodoro}, P. and others},
  year         = {2026},
  title        = {\href{https://gea.esac.esa.int/archive/documentation/GDR4/Gaia_archive/chap_archive/index.html}{\textit{Gaia} DR4 documentation, Chap.~23: Gaia ESA Archive}},
  howpublished = {ESA/DPAC}
}

@article{Nowak2017EPIC219388192,
  author  = {Nowak, G. and Pall{\'e}, E. and Gandolfi, D. and others},
  title   = {{EPIC 219388192b---An Inhabitant of the Brown Dwarf Desert
              in the Ruprecht 147 Open Cluster}},
  journal = {AJ},
  year    = {2017},
  volume  = {153},
  pages   = {131},
  doi     = {10.3847/1538-3881/aa5cb6}
}

@article{Vowell2025TOI3755,
  author  = {Vowell, N. and Rodriguez, J. E. and Latham, D. W. and others},
  title   = {{Eleven New Transiting Brown Dwarfs and Very-low-mass
              Stars from TESS}},
  journal = {AJ},
  year    = {2025},
  volume  = {170},
  pages   = {68},
  doi     = {10.3847/1538-3881/addd17}
}

@article{RodriguezMartinez2020KELT25,
  author  = {Rodr{\'i}guez Mart{\'i}nez, R. and Gaudi, B. S.
             and Rodriguez, J. E. and others},
  title   = {{KELT-25 b and KELT-26 b: A Hot Jupiter and a Substellar
              Companion Transiting Young A Stars Observed by TESS}},
  journal = {AJ},
  year    = {2020},
  volume  = {160},
  pages   = {111},
  doi     = {10.3847/1538-3881/ab9f2d}
}

@article{Heidari2025TOI4081,
  author  = {Heidari, N. and H{\'e}brard, G. and Martioli, E. and others},
  title   = {{Characterization of seven transiting systems, including
              four warm Jupiters from SOPHIE and TESS}},
  journal = {A\&A},
  year    = {2025},
  volume  = {694},
  pages   = {A36},
  doi     = {10.1051/0004-6361/202451519}
}

@article{Barros2023HD207496,
  author  = {Barros, S. C. C. and Demangeon, O. D. S.
             and Armstrong, D. J. and others},
  title   = {{The young mini-Neptune HD 207496b that is either a naked
              core or on the verge of becoming one}},
  journal = {A\&A},
  year    = {2023},
  volume  = {673},
  pages   = {A4},
  doi     = {10.1051/0004-6361/202245741}
}

\begin{appendix}
\onecolumn
\newcommand{\summarytablefont}{\fontsize{6.5}{7.4}\selectfont}
\newcommand{\summarycategory}[1]{\specialrule{0.55pt}{1.4pt}{0.6pt}\multicolumn{4}{c}{#1}\\[-0.2ex]\specialrule{0.30pt}{0.2pt}{0.8pt}}

\begin{table*}[!t]
\section{Known-planet reference group and previously reported hosts}
\label{appendix_table_planets}
\centering
{\summarytablefont
\setlength{\tabcolsep}{0pt}
\renewcommand{\arraystretch}{0.94}
\caption{Known-planet reference group (436) and hosts of
previously reported candidates or detections (355).}
\label{tab:master_df_summary}
\vspace{2pt}\noindent\makebox[\textwidth][s]{\setbox0=\hbox{\begin{minipage}[t]{0.326\textwidth}
\vspace{0pt}
\centering
\begin{tabularx}{\linewidth}{@{}r@{\hspace{2.2pt}}l@{\hspace{2.2pt}}r@{\hspace{4.0pt}}>{\raggedright\arraybackslash}X@{}}
\hline\hline
\multicolumn{1}{r@{\hspace{2.2pt}}}{\#} & \multicolumn{1}{c@{\hspace{4.0pt}}}{\gaia DR4 source ID} & \multicolumn{1}{c@{\hspace{5.0pt}}}{$G$ [mag]} & Host \\
\summarycategory{Known-planet reference group}
1 & 741184091114529792 & 6.33 & HD 88986 \\
2 & 6339097679918871168 & 6.59 & WASP-189 \\
3 & 5378886891123024512 & 7.42 & HD 101581 \\
4 & 2033123654092592384 & 7.61 & KELT-20 \\
5 & 2064327278651198336 & 7.61 & KELT-9 \\
6 & 1560420854826284928 & 7.92 & HD 118203 \\
7 & 2188906825165621120 & 8.00 & TOI-1431 \\
8 & 328636019723252096 & 8.10 & WASP-33 \\
9 & 4848767461548943104 & 8.15 & HD 22946 \\
10 & 5245968236116294016 & 8.20 & MASCARA-4 \\
11 & 6790773586275235200 & 8.25 & HD 202772 A \\
12 & 1076970406751899008 & 8.26 & KELT-24 \\
13 & 1744911763437512064 & 8.26 & MASCARA-1 \\
14 & 2056007995732413312 & 8.44 & HD 332231 \\
15 & 181908842994567936 & 8.47 & KELT-7 \\
16 & 4610267648427698816 & 8.54 & TOI-2134 \\
17 & 30398648945512960 & 8.61 & HD 20329 \\
18 & 4564566554995619072 & 8.79 & HD 152843 \\
19 & 2554032474712538880 & 8.79 & HD 3167 \\
20 & 2248126315275354496 & 8.80 & HD 191939 \\
21 & 2908664557091200768 & 8.82 & TOI-431 \\
22 & 5068777809824976256 & 8.88 & HD 15337 \\
23 & 2501948402746099456 & 9.06 & TOI-2443 \\
24 & 5765748511163751936 & 9.13 & HD 110082 \\
25 & 4955371367334610048 & 9.19 & WASP-18 \\
26 & 651935220461650560 & 9.23 & KELT-17 \\
27 & 4453211899986180352 & 9.23 & WASP-38 \\
28 & 4745660479479743488 & 9.34 & WASP-99 \\
29 & 4684205720883329920 & 9.54 & HD 2685 \\
30 & 846946629987527168 & 9.54 & HAT-P-22 \\
31 & 359678187913760384 & 9.58 & HAT-P-60 \\
32 & 5617241426979996800 & 9.61 & KELT-25\textsuperscript{a} \\
33 & 4895489043507741440 & 9.62 & TOI-444 \\
34 & 1242084170974175232 & 9.66 & WASP-14 \\
35 & 5313031504751276032 & 9.68 & TOI-677 \\
36 & 2288221003213039488 & 9.71 & HIP 97166 \\
37 & 470650560779277952 & 9.75 & XO-3 \\
38 & 806492023789218688 & 9.78 & KELT-3 \\
39 & 3080104185367102592 & 9.79 & HAT-P-69 \\
40 & 3231856379348299008 & 9.92 & WASP-82 \\
41 & 6003809889735481856 & 9.92 & WASP-178 \\
42 & 6518399301667782016 & 9.95 & WASP-95 \\
43 & 727624020367528576 & 9.98 & KELT-4 A \\
44 & 4884779765893739904 & 9.99 & WASP-79 \\
45 & 3778075717162985600 & 10.07 & WASP-127 \\
46 & 3126717023056016256 & 10.08 & TOI-628 \\
47 & 5178405479961698048 & 10.11 & WASP-77 A \\
48 & 1612165353793791488 & 10.12 & KELT-18 \\
49 & 4558177980124887936 & 10.13 & TOI-2109 \\
50 & 1891507552826485632 & 10.17 & HAT-P-8 \\
51 & 1644692064543192704 & 10.20 & KELT-23 A \\
52 & 1464700950221781504 & 10.21 & KELT-6 \\
53 & 1835842749465226368 & 10.22 & HAT-P-49 \\
54 & 3661983850663908608 & 10.26 & WASP-54 \\
55 & 6491962300492857472 & 10.27 & L 168-9 \\
56 & 1925321658551399040 & 10.32 & HAT-P-6 \\
57 & 2129256395211984000 & 10.38 & HAT-P-7 \\
58 & 5565050255701441664 & 10.39 & WASP-121 \\
59 & 5192364501633274880 & 10.39 & TOI-1107 \\
60 & 702295464353437952 & 10.40 & WASP-13 \\
61 & 1014520826353577088 & 10.43 & HAT-P-13 \\
62 & 4911563216311083392 & 10.44 & WASP-97 \\
63 & 2245652826430109184 & 10.47 & TOI-1288 \\
64 & 2095108312831835648 & 10.47 & WASP-3 \\
65 & 2241587416547315584 & 10.49 & TOI-1181 \\
66 & 4608935250790855296 & 10.50 & KELT-12 \\
67 & 990291507088739072 & 10.53 & XO-4 \\
68 & 338382713564401920 & 10.54 & TOI-1601 \\
69 & 2054523105274216704 & 10.55 & KELT-21 \\
70 & 131624808999798656 & 10.56 & HAT-P-47 \\
71 & 2507901914613201024 & 10.58 & WASP-71 \\
72 & 5524780333100885888 & 10.59 & TOI-615 \\
73 & 6154982877300947840 & 10.59 & WASP-167 \\
74 & 2881784280929695360 & 10.61 & KELT-1 \\
75 & 2100451630105041152 & 10.65 & Kepler-25 \\
76 & 2790691147020786816 & 10.66 & WASP-186 \\
77 & 4534144923690481408 & 10.69 & KELT-8 \\
78 & 4525545299652540672 & 10.69 & TOI-2158 \\
79 & 6710517793025165696 & 10.72 & KELT-10 \\
80 & 6077185317188247936 & 10.72 & WASP-87 \\
81 & 3597570989175080576 & 10.76 & K2-243 \\
82 & 6171009049549197824 & 10.81 & WASP-15 \\
83 & 1686171213716517504 & 10.82 & TOI-1173 \\
84 & 6253844468883543680 & 10.84 & K2-290 \\
85 & 3385777286999240576 & 10.84 & HAT-P-56 \\
\bottomrule
\end{tabularx}
\end{minipage}}\typeout{APPENDIX BLOCK 1-1: \the\ht0 + \the\dp0}\box0\hfill\setbox0=\hbox{\begin{minipage}[t]{0.326\textwidth}
\vspace{0pt}
\centering
\begin{tabularx}{\linewidth}{@{}r@{\hspace{2.2pt}}l@{\hspace{2.2pt}}r@{\hspace{4.0pt}}>{\raggedright\arraybackslash}X@{}}
\hline\hline
\multicolumn{1}{r@{\hspace{2.2pt}}}{\#} & \multicolumn{1}{c@{\hspace{4.0pt}}}{\gaia DR4 source ID} & \multicolumn{1}{c@{\hspace{5.0pt}}}{$G$ [mag]} & Host \\
\summarycategory{Known-planet reference group (cont.)}
86 & 5560886336446650240 & 10.85 & KELT-14 \\
87 & 6356417496318028928 & 10.86 & TOI-1113 (FP)\textsuperscript{a} \\
88 & 3211188618762023424 & 10.87 & WASP-35 \\
89 & 5244434756689177088 & 10.87 & TOI-2000 \\
90 & 6220602384081327104 & 10.88 & NGTS-2 \\
91 & 2696613294311603584 & 10.90 & WASP-134 \\
92 & 4837286842168217088 & 10.91 & WASP-120 \\
93 & 5751177095877066496 & 10.91 & WASP-161 \\
94 & 6756148659453907200 & 10.91 & WASP-123 \\
95 & 6715688452614516736 & 10.92 & TOI-1130 \\
96 & 2562569564026683520 & 10.93 & WASP-118 \\
97 & 5574766468155514752 & 10.93 & WASP-63 \\
98 & 4524517290642206336 & 10.97 & TOI-4463 A \\
99 & 2736716262948031872 & 10.99 & TOI-6130 \\
100 & 5057924844082070016 & 10.99 & TOI-559 \\
101 & 1316708918505350528 & 11.02 & XO-1 \\
102 & 893550942158776832 & 11.04 & HAT-P-33 \\
103 & 6888469489370835840 & 11.05 & WASP-70 A \\
104 & 570653411060484480 & 11.05 & TOI-2154 \\
105 & 1291120362349158016 & 11.08 & HAT-P-4 \\
106 & 5489780919480009472 & 11.08 & KELT-15 \\
107 & 5795534040654879744 & 11.10 & TOI-905 \\
108 & 6084610491000838144 & 11.12 & WASP-108 \\
109 & 2299101254886404608 & 11.13 & TOI-2031 A \\
110 & 2101733244046205568 & 11.14 & Kepler-100 \\
111 & 356348286886230272 & 11.14 & HAT-P-32 \\
112 & 513218084729328512 & 11.18 & TOI-4081\textsuperscript{a} \\
113 & 1107980654748582144 & 11.21 & Gaia-2 \\
114 & 562109759036198272 & 11.26 & TOI-2152 A \\
115 & 2912264564319611136 & 11.26 & TOI-470 \\
116 & 490410811948906752 & 11.27 & TOI-2580 \\
117 & 3062565055055954304 & 11.28 & WASP-149 \\
118 & 1510191594552968832 & 11.30 & HAT-P-3 \\
119 & 1650851223740149504 & 11.30 & TOI-1296 \\
120 & 2991284369063612928 & 11.30 & WASP-49 \\
121 & 5409268527708808320 & 11.31 & TOI-3364 \\
122 & 1404488390652463872 & 11.33 & TOI-2048 \\
123 & 2514360548993901312 & 11.34 & WASP-156 \\
124 & 2605161444735454464 & 11.34 & WASP-75 \\
125 & 5262709709389254528 & 11.35 & TOI-150 \\
126 & 6258770762010361728 & 11.35 & WASP-109 \\
127 & 6042793005779654656 & 11.40 & WASP-17 \\
128 & 1153682508388170112 & 11.40 & WASP-24 \\
129 & 5590415817155428224 & 11.41 & NGTS-33 \\
130 & 538759464958942208 & 11.42 & TOI-2046 \\
131 & 2052136752727511552 & 11.47 & Kepler-1171 \\
132 & 1737061349198867456 & 11.47 & WASP-90 \\
133 & 5197568146570178176 & 11.47 & TOI-4377 \\
134 & 6032746832450438400 & 11.48 & K2-237 \\
135 & 4609062308806929152 & 11.48 & TrES-4 \\
136 & 3435282862461427072 & 11.51 & WASP-12 \\
137 & 2141754578242371584 & 11.53 & WASP-48 \\
138 & 2862548428079638912 & 11.55 & WASP-1 \\
139 & 5160557726183065984 & 11.56 & WASP-50 \\
140 & 2299246592282070400 & 11.57 & TOI-4153 \\
141 & 5086537022856406272 & 11.60 & WASP-22 \\
142 & 3868603216762016256 & 11.60 & WASP-104 \\
143 & 3632489004572617088 & 11.60 & K2-279 \\
144 & 1587399232335653760 & 11.61 & WASP-113 \\
145 & 6386751579018596864 & 11.63 & WASP-91 \\
146 & 4994237247949280000 & 11.64 & WASP-190 \\
147 & 3167323052618369408 & 11.65 & HAT-P-24 \\
148 & 2135590578620605568 & 11.67 & Kepler-450 \\
149 & 2241743203599727744 & 11.68 & HAT-P-59 \\
150 & 2498515516990171392 & 11.69 & WASP-138 \\
151 & 4177560894633502720 & 11.69 & HAT-P-46 \\
152 & 6186950525042445824 & 11.70 & WASP-25 \\
153 & 1562935820172427392 & 11.70 & TOI-3894 \\
154 & 5723772524469252096 & 11.73 & WASP-169 \\
155 & 2221164434736927360 & 11.75 & TOI-1420 \\
156 & 596931979481073152 & 11.76 & WASP-65 \\
157 & 2077203178296653056 & 11.76 & Kepler-136 \\
158 & 3594882751966012160 & 11.77 & K2-241 \\
159 & 3603529272750802560 & 11.78 & WASP-55 \\
160 & 2613413008919918976 & 11.80 & WASP-47 \\
161 & 1864885215233116032 & 11.80 & KELT-16 \\
162 & 2657374606238804992 & 11.82 & K2-285 \\
163 & 5380888758195682944 & 11.82 & WASP-129 \\
164 & 3545873945303316224 & 11.82 & WASP-31 \\
165 & 4606030169272920320 & 11.83 & HAT-P-5 \\
166 & 2101305259145506816 & 11.83 & Kepler-130 \\
167 & 5545555570947605376 & 11.84 & TOI-2818 \\
168 & 6805886373600546176 & 11.90 & HATS-3 \\
169 & 6677909439240233472 & 11.92 & WASP-182 \\
170 & 428360006379022592 & 11.93 & TOI-6016 \\
\bottomrule
\end{tabularx}
\end{minipage}}\typeout{APPENDIX BLOCK 1-2: \the\ht0 + \the\dp0}\box0\hfill\setbox0=\hbox{\begin{minipage}[t]{0.326\textwidth}
\vspace{0pt}
\centering
\begin{tabularx}{\linewidth}{@{}r@{\hspace{2.2pt}}l@{\hspace{2.2pt}}r@{\hspace{4.0pt}}>{\raggedright\arraybackslash}X@{}}
\hline\hline
\multicolumn{1}{r@{\hspace{2.2pt}}}{\#} & \multicolumn{1}{c@{\hspace{4.0pt}}}{\gaia DR4 source ID} & \multicolumn{1}{c@{\hspace{5.0pt}}}{$G$ [mag]} & Host \\
\summarycategory{Known-planet reference group (cont.)}
171 & 1750321012752775040 & 11.95 & WASP-176 \\
172 & 2582617711154563968 & 11.96 & EPIC 220674823 \\
173 & 3694878833385971840 & 11.98 & K2-162 \\
174 & 2385171398768647552 & 11.98 & WASP-6 \\
175 & 135197672034753920 & 12.00 & HAT-P-48 \\
176 & 6533307957785865856 & 12.00 & WASP-5 \\
177 & 3515865416826633984 & 12.02 & WASP-83 \\
178 & 2095929368839731072 & 12.03 & WASP-188 \\
179 & 2868528637464028160 & 12.03 & WASP-60 \\
180 & 1117620107545810944 & 12.04 & TOI-3807 \\
181 & 5227928170880093568 & 12.04 & TOI-3023 \\
182 & 5453063823882876032 & 12.05 & WASP-193 \\
183 & 2308834780352875904 & 12.06 & WASP-45 \\
184 & 3558354604869150208 & 12.07 & WASP-162 \\
185 & 5023809953208388352 & 12.07 & TOI-849 \\
186 & 2959177048983750016 & 12.07 & WASP-61 \\
187 & 4906145613282734208 & 12.09 & HATS-30 \\
188 & 1541532207133249920 & 12.10 & HAT-P-36 \\
189 & 525352325110310400 & 12.13 & TOI-4010 \\
190 & 3464620139089832960 & 12.13 & NGTS-12 \\
191 & 4904279261014267648 & 12.17 & HATS-68 \\
192 & 2048174967505679488 & 12.18 & TOI-5232 \\
193 & 2340919358581488768 & 12.19 & WASP-147 \\
194 & 3630269399833507200 & 12.19 & WASP-157 \\
195 & 5089851638095503616 & 12.19 & WASP-78 \\
196 & 2076970047474270208 & 12.19 & KOI-94 \\
197 & 3046930579529070464 & 12.20 & TOI-2886 \\
198 & 150054788545735424 & 12.21 & K2-29 \\
199 & 2254929887069708160 & 12.22 & TOI-2567 \\
200 & 1585783740516554624 & 12.23 & TOI-3976 A \\
201 & 457317534880081152 & 12.23 & GPX-1 \\
202 & 3169391577586325120 & 12.23 & HAT-P-39 \\
203 & 1685195530290375168 & 12.23 & TOI-1238 \\
204 & 4684513614202233728 & 12.24 & TOI-169 \\
205 & 4334991786994866304 & 12.25 & WASP-163 \\
206 & 2493785078665571200 & 12.26 & WASP-116 \\
207 & 6049595065740634624 & 12.27 & K2-37 \\
208 & 5342880462319699200 & 12.28 & TOI-3071 \\
209 & 5472386851683941376 & 12.28 & HATS-38 \\
210 & 3094733088793018240 & 12.29 & HAT-P-35 \\
211 & 4864759888238232320 & 12.30 & WASP-159 \\
212 & 324889227693298560 & 12.31 & HAT-P-38 \\
213 & 1255520718461480960 & 12.31 & TOI-3912 \\
214 & 5557345496687437696 & 12.33 & WASP-23 \\
215 & 5608644895310998272 & 12.34 & HATS-51 \\
216 & 4244243354278985472 & 12.34 & WASP-81 \\
217 & 5136559128264765184 & 12.35 & WASP-53 \\
218 & 4087782677845919744 & 12.36 & BD EPIC 219388192\textsuperscript{a} \\
219 & 454187981188647168 & 12.37 & TOI-3688 A \\
220 & 1334573817793362560 & 12.38 & HAT-P-18 \\
221 & 663843343706623232 & 12.38 & K2-122 \\
222 & 6766134630213144704 & 12.38 & HATS-65 \\
223 & 4990044668377961984 & 12.39 & WASP-96 \\
224 & 5450366519997969536 & 12.40 & TOI-2992 \\
225 & 4270547520706275328 & 12.41 & HAT-P-45 \\
226 & 6027376203516634112 & 12.41 & TOI-4379 \\
227 & 876608292608416512 & 12.42 & TOI-3819 \\
228 & 1499514786891168640 & 12.43 & HAT-P-12 \\
229 & 2913482170369046656 & 12.43 & TOI-2803 A \\
230 & 255397142179844224 & 12.44 & HAT-P-62 \\
231 & 5376137837173646208 & 12.45 & WASP-171 \\
232 & 5986650013613194624 & 12.45 & TOI-3474 \\
233 & 3034394776886475520 & 12.45 & TOI-4794 \\
234 & 6441034841743467776 & 12.46 & HATS-35 \\
235 & 2115776451371641984 & 12.47 & TOI-2583 A \\
236 & 6638230431120193280 & 12.47 & HATS-29 \\
237 & 3445148131761842944 & 12.47 & TOI-2570 \\
238 & 3046327742219111808 & 12.47 & TOI-2842 \\
239 & 6491038642006989056 & 12.47 & WASP-164 \\
240 & 3394923127797114496 & 12.47 & K2-260 \\
241 & 2224458777730383616 & 12.48 & TOI-4329 \\
242 & 2980392087185289216 & 12.49 & WASP-141 \\
243 & 2110106372987465216 & 12.50 & WASP-153 \\
244 & 382111248777193216 & 12.53 & Qatar-5 \\
245 & 2726339892542980864 & 12.53 & WASP-114 \\
246 & 5583523425437258240 & 12.53 & WASP-64 \\
247 & 365426679516816512 & 12.56 & HAT-P-19 \\
248 & 2736318583335936128 & 12.57 & WASP-102 \\
249 & 3694743765254445312 & 12.57 & K2-245 \\
250 & 6173435259395017344 & 12.57 & WASP-184 \\
251 & 5385076140853434752 & 12.57 & NGTS-13 \\
252 & 6614751532833886464 & 12.58 & WASP-124 \\
253 & 5605119586158973440 & 12.59 & HATS-70 \\
254 & 2597973387468989568 & 12.62 & K2-60 \\
255 & 3582392123779246336 & 12.63 & K2-252 \\
\bottomrule
\end{tabularx}
\end{minipage}}\typeout{APPENDIX BLOCK 1-3: \the\ht0 + \the\dp0}\box0}\par
}
\tablefoot{Columns give the \gaia source identifier, $G$ magnitude, and one host name or TOI, CTOI, or TIC identifier. FP denotes a reported false positive. Sample definitions are given in Sect.~\ref{subsec:crossmatch}. \textsuperscript{a} Not a confirmed planet host;
see Sect.~\ref{subsec:known_recovery}.}
\end{table*}
\clearpage
\begin{table*}[!t]
\centering
{\summarytablefont
\setlength{\tabcolsep}{0pt}
\renewcommand{\arraystretch}{0.94}
\noindent Table~\ref{tab:master_df_summary}. continued.
\vspace{2pt}\noindent\makebox[\textwidth][s]{\setbox0=\hbox{\begin{minipage}[t]{0.326\textwidth}
\vspace{0pt}
\centering
\begin{tabularx}{\linewidth}{@{}r@{\hspace{2.2pt}}l@{\hspace{2.2pt}}r@{\hspace{4.0pt}}>{\raggedright\arraybackslash}X@{}}
\hline\hline
\multicolumn{1}{r@{\hspace{2.2pt}}}{\#} & \multicolumn{1}{c@{\hspace{4.0pt}}}{\gaia DR4 source ID} & \multicolumn{1}{c@{\hspace{5.0pt}}}{$G$ [mag]} & Host \\
\summarycategory{Known-planet reference group (cont.)}
256 & 3279418602369232000 & 12.63 & HAT-P-64 \\
257 & 3802583419029393152 & 12.63 & TOI-2524 \\
258 & 2657135741633337088 & 12.63 & WASP-151 \\
259 & 483359575160953728 & 12.63 & TOI-3755\textsuperscript{a} \\
260 & 5750936092375254016 & 12.63 & WASP-36 \\
261 & 6134228079203074176 & 12.68 & HATS-27 \\
262 & 3845564977826477056 & 12.68 & WASP-143 \\
263 & 2052857860550101376 & 12.68 & Kepler-135 \\
264 & 5911182735242698496 & 12.69 & HATS-24 \\
265 & 2262322556576778752 & 12.70 & Qatar-10 \\
266 & 1950477552581609984 & 12.71 & TOI-3568 \\
267 & 5401743332678544640 & 12.71 & WASP-175 \\
268 & 6778662809294560896 & 12.72 & WASP-133 \\
269 & 5674618444832114304 & 12.76 & WASP-142 \\
270 & 4081684580199958528 & 12.77 & K2-107 \\
271 & 1424011082893734272 & 12.82 & WASP-92 \\
272 & 5632704511826797824 & 12.84 & HATS-64 \\
273 & 2082074942519913344 & 12.84 & Kepler-106 \\
274 & 5656896924435896832 & 12.85 & HATS-26 \\
275 & 4285511294172309504 & 12.85 & CoRoT-11 \\
276 & 111322601672419712 & 12.85 & HAT-P-25 \\
277 & 6462994429708755072 & 12.86 & WASP-46 \\
278 & 2102117871259036672 & 12.87 & Kepler-7 \\
279 & 689268759823937280 & 12.87 & K2-187 \\
280 & 363702817083391232 & 12.88 & HAT-P-28 \\
281 & 5438787082011390208 & 12.88 & HATS-19 \\
282 & 2910755484609597312 & 12.89 & WASP-160 B \\
283 & 852608874351434752 & 12.89 & HAT-P-66 \\
284 & 4680527991927519744 & 12.90 & TOI-2416 \\
285 & 2878923523472328704 & 12.93 & Qatar-7 \\
286 & 2104847370214740352 & 12.95 & Kepler-137 \\
287 & 2100959501399885696 & 12.96 & Kepler-1513 \\
288 & 1506159170017461888 & 12.98 & HAT-P-44 \\
289 & 6771939433131924096 & 12.99 & HATS-10 \\
290 & 1757302881526250496 & 13.00 & HAT-P-65 \\
291 & 3026325426682637824 & 13.01 & Gaia-1 \\
292 & 2133263737136893696 & 13.07 & Kepler-537 \\
293 & 6825931948041984256 & 13.07 & K2-55 \\
294 & 5097529733950580736 & 13.07 & TOI-2373 \\
295 & 2075112109039378688 & 13.08 & Kepler-48 \\
296 & 5400949450924312576 & 13.10 & TOI-674 \\
297 & 4593808272896243328 & 13.10 & HAT-P-55 \\
298 & 4083159643769233408 & 13.10 & HATS-9 \\
299 & 2086636884980514304 & 13.17 & Kepler-6 \\
300 & 5458258092906639232 & 13.19 & TOI-2981 \\
301 & 6596925769287980416 & 13.21 & WASP-112 \\
302 & 2079018300195390464 & 13.23 & Kepler-5 \\
303 & 2926039005480063616 & 13.24 & HATS-45 \\
304 & 5098036746249924224 & 13.26 & TOI-2714 \\
305 & 3606596502170799104 & 13.26 & K2-278 \\
306 & 2052441008208934144 & 13.28 & Kepler-76 \\
307 & 2894378838731535872 & 13.29 & HATS-40 \\
308 & 316706322857704960 & 13.29 & HAT-P-51 \\
309 & 2937583121652951936 & 13.29 & HATS-4 \\
310 & 3682825883842696832 & 13.32 & K2-255 \\
311 & 2127749342727327616 & 13.32 & Kepler-1012 \\
312 & 2133138942567823744 & 13.35 & Kepler-1213 \\
313 & 2086419903235549312 & 13.35 & Kepler-1622 \\
314 & 5592019557950033536 & 13.35 & HATS-55 \\
315 & 2133599775377340672 & 13.36 & Kepler-12 \\
316 & 2079368391569401600 & 13.40 & Kepler-115 \\
317 & 4284680029006075648 & 13.42 & CoRoT-28 \\
318 & 3105507886130792448 & 13.46 & CoRoT-1 \\
319 & 608395625151767680 & 13.47 & K2-270 \\
320 & 2101711155037463040 & 13.47 & Kepler-775 \\
321 & 2125972321478224896 & 13.47 & Kepler-474 \\
322 & 6840435777723109888 & 13.51 & NGTS-8 \\
323 & 4474644332250439552 & 13.52 & HAT-P-63 \\
324 & 2564784633279953536 & 13.52 & K2-295 \\
325 & 2104054832788419072 & 13.52 & Kepler-638 \\
326 & 323386882492982144 & 13.53 & HAT-P-53 \\
327 & 4919771654727611008 & 13.53 & HATS-46 \\
328 & 1159042833731813760 & 13.53 & NGTS-5 \\
329 & 2080340222407746816 & 13.55 & Kepler-361 \\
330 & 6144060260072337024 & 13.56 & HATS-67 \\
331 & 5603100779728361088 & 13.57 & HATS-42 \\
332 & 2131709921047710336 & 13.57 & Kepler-101 \\
333 & 6086538450276352512 & 13.57 & HATS-20 \\
334 & 2103743018162573952 & 13.58 & Kepler-1338 \\
335 & 2125913531966017408 & 13.61 & Kepler-435 \\
336 & 5631530950664938240 & 13.63 & HATS-52 \\
337 & 3465357945752055040 & 13.66 & HATS-53 \\
338 & 3340265717587057536 & 13.67 & TOI-532 \\
339 & 659826037455527040 & 13.67 & K2-272 \\
340 & 1048109222955337600 & 13.69 & Qatar-9 \\
341 & 2078785787845558656 & 13.71 & Kepler-1375 \\
342 & 4891362198412001408 & 13.72 & HATS-63 \\
343 & 2130979570450326912 & 13.73 & Kepler-969 \\
344 & 3596876269626641664 & 13.75 & K2-254 \\
345 & 6657994706683397504 & 13.76 & HATS-23 \\
346 & 6445881974332225536 & 13.77 & HATS-69 \\
\bottomrule
\end{tabularx}
\end{minipage}}\typeout{APPENDIX BLOCK 2-1: \the\ht0 + \the\dp0}\box0\hfill\setbox0=\hbox{\begin{minipage}[t]{0.326\textwidth}
\vspace{0pt}
\centering
\begin{tabularx}{\linewidth}{@{}r@{\hspace{2.2pt}}l@{\hspace{2.2pt}}r@{\hspace{4.0pt}}>{\raggedright\arraybackslash}X@{}}
\hline\hline
\multicolumn{1}{r@{\hspace{2.2pt}}}{\#} & \multicolumn{1}{c@{\hspace{4.0pt}}}{\gaia DR4 source ID} & \multicolumn{1}{c@{\hspace{5.0pt}}}{$G$ [mag]} & Host \\
\summarycategory{Known-planet reference group (cont.)}
347 & 6805149288493408640 & 13.78 & HATS-14 \\
348 & 3120002649138831360 & 13.79 & CoRoT-19 \\
349 & 3538256769264276480 & 13.79 & HATS-59 \\
350 & 128623485853170432 & 13.79 & HAT-P-52 \\
351 & 2131643641112197888 & 13.80 & Kepler-1541 \\
352 & 6661242835829891584 & 13.80 & HATS-28 \\
353 & 2052185062520374272 & 13.81 & Kepler-146 \\
354 & 6771149120491232768 & 13.84 & HATS-11 \\
355 & 6806639397331208320 & 13.84 & HATS-62 \\
356 & 2086827237930612096 & 13.89 & Kepler-524 \\
357 & 2107314266289095296 & 13.89 & Kepler-43 \\
358 & 6850309426503755520 & 13.90 & HATS-50 \\
359 & 6638412919991750912 & 13.90 & HATS-48 A \\
360 & 3125611120515388800 & 13.90 & CoRoT-5 \\
361 & 2126912305142208384 & 13.92 & Kepler-77 \\
362 & 2634046753364013440 & 13.95 & K2-414 \\
363 & 2127811705651952000 & 13.95 & Kepler-905 \\
364 & 2101964558106974848 & 13.96 & Kepler-209 \\
365 & 2128067720065692672 & 13.96 & Kepler-216 \\
366 & 2130683904901068800 & 14.01 & Kepler-332 \\
367 & 2130991596358782464 & 14.01 & Kepler-1530 \\
368 & 2052941389074846336 & 14.04 & Kepler-157 \\
369 & 2131625808407771520 & 14.07 & Kepler-1179 \\
370 & 6682513094425008640 & 14.09 & NGTS-25 \\
371 & 2132078120004385152 & 14.09 & Kepler-324 \\
372 & 2130243550494676480 & 14.11 & Kepler-192 \\
373 & 2131287021388901504 & 14.13 & Kepler-124 \\
374 & 2907577758566408960 & 14.17 & HATS-44 \\
375 & 2102046952760377728 & 14.20 & Kepler-161 \\
376 & 4873225513593736960 & 14.22 & NGTS-17 \\
377 & 2398227794405981568 & 14.22 & HATS-32 \\
378 & 4287832775526476800 & 14.23 & CoRoT-8 \\
379 & 2130889204338693504 & 14.24 & Kepler-164 \\
380 & 2130959744881558272 & 14.25 & Kepler-117 \\
381 & 3817000078053804672 & 14.27 & K2-50 \\
382 & 3700937760929835648 & 14.28 & K2-153 \\
383 & 2130625287187139072 & 14.28 & Kepler-59 \\
384 & 2128273225659492608 & 14.28 & Kepler-423 \\
385 & 6767008363999712512 & 14.34 & HATS-8 \\
386 & 2104098950692667264 & 14.35 & Kepler-170 \\
387 & 2101298357139960576 & 14.40 & Kepler-904 \\
388 & 2080061942886335744 & 14.42 & Kepler-41 \\
389 & 2077858143627173504 & 14.43 & Kepler-1483 \\
390 & 4873830691665395584 & 14.43 & NGTS-15 \\
391 & 2885350546895266432 & 14.49 & NGTS-3 A \\
392 & 2104506319750394624 & 14.54 & Kepler-172 \\
393 & 2076947266967292928 & 14.55 & Kepler-797 \\
394 & 2102506239381138432 & 14.56 & Kepler-163 \\
395 & 5337273743301313536 & 14.57 & OGLE2-TR-L9 \\
396 & 2130282789316404736 & 14.59 & Kepler-836 \\
397 & 2102587087846067712 & 14.62 & Kepler-160 \\
398 & 2100654421280638976 & 14.68 & Kepler-121 \\
399 & 2129025841368107136 & 14.69 & Kepler-166 \\
400 & 4285689616891369600 & 14.72 & CoRoT-25 \\
401 & 2127432099262972416 & 14.72 & Kepler-1612 \\
402 & 2075162656527684864 & 14.73 & Kepler-118 \\
403 & 2053581167404822272 & 14.73 & Kepler-333 \\
404 & 6216644481523819776 & 14.73 & NGTS-26 \\
405 & 2099527421862552832 & 14.75 & Kepler-771 \\
406 & 2086439488284337536 & 14.77 & Kepler-125 \\
407 & 2127398083121764736 & 14.77 & Kepler-85 \\
408 & 2126418658780855296 & 14.78 & Kepler-57 \\
409 & 2052085934674652544 & 14.79 & Kepler-1592 \\
410 & 2119814820141727232 & 14.80 & Kepler-165 \\
411 & 4821739369794767744 & 14.87 & NGTS-1 \\
412 & 2076955822541823744 & 14.90 & Kepler-171 \\
413 & 5082914338199586560 & 14.91 & HATS-75 \\
414 & 407530931116600320 & 14.94 & TOI-6330 \\
415 & 2102063136195478656 & 14.98 & Kepler-150 \\
416 & 2128250926189039488 & 15.02 & Kepler-256 \\
417 & 2078003897636955008 & 15.03 & Kepler-713 \\
418 & 1820530778750452096 & 15.04 & Wendelstein-1 \\
419 & 2130460394803778816 & 15.07 & Kepler-222 \\
420 & 3105404467618982272 & 15.19 & CoRoT-24 \\
421 & 2128152897857003264 & 15.20 & Kepler-937 \\
422 & 2101186168296277376 & 15.23 & Kepler-428 \\
423 & 4213081309275729792 & 15.27 & CoRoT-35 \\
424 & 2128204815421600512 & 15.30 & Kepler-1557 \\
425 & 2129250313538148736 & 15.32 & Kepler-1191 \\
426 & 3107255598526406912 & 15.35 & CoRoT-12 \\
427 & 4284721191974346752 & 15.40 & CoRoT-27 \\
428 & 2127812564645370880 & 15.50 & Kepler-1282 \\
429 & 2107644527795544832 & 15.50 & Kepler-658 \\
430 & 2080018374737161984 & 15.56 & Kepler-1086 \\
431 & 2086660283961964416 & 15.71 & Kepler-228 \\
432 & 2102794517586604288 & 15.80 & Kepler-866 \\
433 & 2128129876831370880 & 15.84 & Kepler-1068 \\
434 & 2079804588446924672 & 15.87 & Kepler-832 \\
435 & 2107026778358609792 & 15.90 & Kepler-835 \\
436 & 2103572731299093376 & 16.42 & Kepler-693 \\
\bottomrule
\end{tabularx}
\end{minipage}}\typeout{APPENDIX BLOCK 2-2: \the\ht0 + \the\dp0}\box0\hfill\setbox0=\hbox{\begin{minipage}[t]{0.326\textwidth}
\vspace{0pt}
\centering
\begin{tabularx}{\linewidth}{@{}r@{\hspace{2.2pt}}l@{\hspace{2.2pt}}r@{\hspace{4.0pt}}>{\raggedright\arraybackslash}X@{}}
\hline\hline
\multicolumn{1}{r@{\hspace{2.2pt}}}{\#} & \multicolumn{1}{c@{\hspace{4.0pt}}}{\gaia DR4 source ID} & \multicolumn{1}{c@{\hspace{5.0pt}}}{$G$ [mag]} & Host \\
\summarycategory{Previously reported hosts}
437 & 3607877948613218304 & 9.01 & TOI-778 \\
438 & 1723715034679751168 & 9.32 & TOI-6085 \\
439 & 6125143368687887488 & 9.74 & TOI-1949 \\
440 & 6064308867810722560 & 10.05 & TOI-6564 \\
441 & 1857593254122163712 & 10.11 & TOI-4492 \\
442 & 1849786481032616960 & 10.29 & TOI-1283 \\
443 & 6571502449115103232 & 10.34 & TOI-121 \\
444 & 1676299557803904000 & 10.41 & TOI-1823 \\
445 & 2246355002042750976 & 10.50 & TOI-1455 \\
446 & 5455331777070936832 & 10.68 & TIC-193271278 \\
447 & 3081299079629656576 & 10.70 & TOI-978 \\
448 & 1711633081221292800 & 10.74 & TOI-2007 \\
449 & 4536923904960152576 & 10.79 & TOI-4449 \\
450 & 6112606840179716096 & 10.99 & TOI-826 \\
451 & 143485034771280512 & 11.03 & TOI-6033 \\
452 & 4006365456717537024 & 11.04 & TIC-138906428 \\
453 & 4666498154837086208 & 11.08 & TOI-114 \\
454 & 5478288617784841216 & 11.10 & TIC-372850612 \\
455 & 1636690613486307840 & 11.14 & TOI-1295 \\
456 & 5534405457891491456 & 11.14 & TOI-6550 \\
457 & 3331155817074924288 & 11.16 & TOI-2591 \\
458 & 6781774908237245312 & 11.17 & CTOI-92349924.01 \\
459 & 1018729069670619520 & 11.17 & TOI-5746 \\
460 & 3578638842054261248 & 11.20 & TOI-1905 \\
461 & 494348575405080448 & 11.21 & TOI-4015 \\
462 & 427232186629403264 & 11.29 & TOI-3972 \\
463 & 5322083917107299712 & 11.36 & CTOI-92896631.01 \\
464 & 2999907976198598784 & 11.42 & CTOI-34371411.01 \\
465 & 2227309055469504640 & 11.43 & TOI-2040 \\
466 & 2970781118606872192 & 11.43 & CTOI-46627823.01 \\
467 & 1994406413668647936 & 11.47 & TIC-344947332 \\
468 & 6413281828228866432 & 11.56 & TOI-4283 \\
469 & 5901897217804579200 & 11.59 & TOI-6610 \\
470 & 5516495474321863296 & 11.60 & TOI-4262 \\
471 & 203681196155109120 & 11.65 & CTOI-391839433.01 \\
472 & 5706705698825315584 & 11.69 & CTOI-413162396.01 \\
473 & 6652378156475401216 & 11.80 & TOI-7510 \\
474 & 6659033156756198016 & 11.81 & TIC-404124262 \\
475 & 5595993948897473280 & 11.82 & TOI-2836 \\
476 & 1954059009851797248 & 11.83 & TOI-3589 \\
477 & 2153863465438489600 & 11.85 & TOI-1874 \\
478 & 117190351631297152 & 11.88 & TOI-3682 \\
479 & 2988427421239442432 & 11.89 & TOI-425 \\
480 & 4132626671902502400 & 11.92 & TOI-7779 \\
481 & 2139082524468869248 & 11.93 & TOI-3791 \\
482 & 3382741599816526080 & 11.93 & TOI-5432 \\
483 & 2060074951825731712 & 11.95 & TOI-3545 \\
484 & 3128180541749557632 & 11.95 & TOI-2746 \\
485 & 4502781457581920256 & 11.96 & TOI-4121 \\
486 & 2185954705163468160 & 11.97 & TOI-4478 \\
487 & 3031603769699960960 & 11.97 & CTOI-385921743.01 \\
488 & 5927126130577491968 & 12.01 & TOI-3484 \\
489 & 4188350200376918784 & 12.01 & TOI-5826 \\
490 & 1259922196651254272 & 12.02 & TOI-2533 \\
491 & 2641087471777046016 & 12.03 & TOI-4518 \\
492 & 1900293230549817856 & 12.04 & TOI-3593 \\
493 & 1844515284848217472 & 12.05 & TOI-3551 \\
494 & 5776076911079340672 & 12.08 & TOI-3329 \\
495 & 1741975895592241920 & 12.09 & TOI-7312 \\
496 & 378265951674712448 & 12.10 & TOI-3628 \\
497 & 5807071761612018944 & 12.11 & CTOI-362548828.01 \\
498 & 245306236779060608 & 12.12 & TOI-3765 \\
499 & 2294089539151260800 & 12.16 & TOI-1890 \\
500 & 2174318981622547712 & 12.16 & TOI-3602 \\
501 & 3323055543114557184 & 12.16 & TOI-7936 \\
502 & 6128793231888288512 & 12.20 & CTOI-72757019.01 \\
503 & 2005478766340079616 & 12.21 & TOI-3605 \\
504 & 6487199834596003840 & 12.21 & CTOI-235009317.01 \\
505 & 6073589158249558400 & 12.22 & TOI-3163 \\
506 & 5803338992653301120 & 12.25 & TOI-3315 \\
507 & 3485624792613332480 & 12.25 & TOI-2398 \\
508 & 5397478769455176960 & 12.30 & TOI-673 \\
509 & 5846166963439729024 & 12.34 & TOI-4951 \\
510 & 2222159767637696896 & 12.34 & TOI-3952 \\
511 & 6757848366990999040 & 12.36 & TOI-6777 \\
512 & 1913763798475865344 & 12.38 & TOI-7169 \\
513 & 5814847580871813120 & 12.41 & TIC-301397538 \\
514 & 2164885691563277824 & 12.41 & TOI-7093 \\
515 & 2304912861032546304 & 12.41 & TOI-4436 \\
516 & 1362528041935608192 & 12.42 & TOI-5198 \\
517 & 915327113543593728 & 12.42 & TIC-409235239 \\
518 & 2441607616931240448 & 12.43 & TOI-5289 \\
519 & 502876967407491328 & 12.44 & TOI-4144 \\
520 & 4472639858134243712 & 12.45 & TOI-7193 \\
521 & 5413705469439923712 & 12.47 & CTOI-375477302.01 \\
522 & 1866383707833637248 & 12.49 & TOI-5927 \\
523 & 2780169409154216448 & 12.49 & TOI-5322 \\
524 & 4630347312027956480 & 12.49 & TOI-2223 \\
525 & 5780177397958952320 & 12.49 & TOI-3475 \\
\bottomrule
\end{tabularx}
\end{minipage}}\typeout{APPENDIX BLOCK 2-3: \the\ht0 + \the\dp0}\box0}\par
}
\end{table*}
\clearpage
\begin{table*}[!t]
\centering
{\summarytablefont
\setlength{\tabcolsep}{0pt}
\renewcommand{\arraystretch}{0.94}
\noindent Table~\ref{tab:master_df_summary}. continued.
\vspace{2pt}\noindent\makebox[\textwidth][s]{\setbox0=\hbox{\begin{minipage}[t]{0.326\textwidth}
\vspace{0pt}
\centering
\begin{tabularx}{\linewidth}{@{}r@{\hspace{2.2pt}}l@{\hspace{2.2pt}}r@{\hspace{4.0pt}}>{\raggedright\arraybackslash}X@{}}
\hline\hline
\multicolumn{1}{r@{\hspace{2.2pt}}}{\#} & \multicolumn{1}{c@{\hspace{4.0pt}}}{\gaia DR4 source ID} & \multicolumn{1}{c@{\hspace{5.0pt}}}{$G$ [mag]} & Host \\
\summarycategory{Previously reported hosts (cont.)}
526 & 1101653957463314688 & 12.50 & TOI-5592 \\
527 & 1910906408272899328 & 12.50 & TOI-6135 \\
528 & 1818385764677637376 & 12.51 & TOI-3519 \\
529 & 3382743287742450176 & 12.51 & TIC-86898565 \\
530 & 369758068136114816 & 12.51 & TOI-3632 \\
531 & 402607451188257152 & 12.51 & TOI-6326 \\
532 & 4537654835377535360 & 12.52 & TOI-4085 \\
533 & 6897451365497945984 & 12.54 & TOI-5914 \\
534 & 6422566276211752960 & 12.54 & TOI-4282 \\
535 & 461329240495072256 & 12.56 & TOI-3708 \\
536 & 2015499135507395328 & 12.56 & TIC 279773873 \\
537 & 5052476076771663616 & 12.56 & TOI-2681 \\
538 & 6035444660343695616 & 12.56 & TOI-5001 \\
539 & 728142985560329984 & 12.57 & TOI-5620 \\
540 & 5249836180589301248 & 12.57 & TOI-6586 \\
541 & 6081267254094015616 & 12.57 & TIC 169468881 \\
542 & 1974640218262906880 & 12.58 & TOI-6166 \\
543 & 2264848542807056896 & 12.58 & TOI-4162 \\
544 & 5358915190124718464 & 12.58 & TOI-2961 \\
545 & 1150880884042264448 & 12.58 & TOI-4086 \\
546 & 5345417757181174144 & 12.58 & TIC 93622019 \\
547 & 4322558170220618624 & 12.59 & TOI-5186 \\
548 & 4726075810863404032 & 12.59 & TOI-7046 \\
549 & 2109715599683417088 & 12.60 & TOI-5194 \\
550 & 2668799803361636480 & 12.60 & TIC-241010085 \\
551 & 4535127268607000320 & 12.60 & TIC 470993218 \\
552 & 6544100317248939264 & 12.60 & TIC-117516791 \\
553 & 2788965223002801920 & 12.61 & TOI-5318 \\
554 & 2083030727367484928 & 12.61 & TOI-3564 \\
555 & 524207836587213184 & 12.61 & TOI-7425 \\
556 & 1778204735007954432 & 12.62 & TOI-6175 \\
557 & 1998935851819873664 & 12.63 & TOI-7126 \\
558 & 2019987445050159744 & 12.63 & TOI-5241 \\
559 & 4555478713436690176 & 12.64 & TOI-5776 \\
560 & 1861285895203504256 & 12.64 & TOI-5251 \\
561 & 5475265819801392128 & 12.64 & TOI-6268 \\
562 & 5578530470116727936 & 12.65 & TOI-6409 \\
563 & 2994754462121944448 & 12.66 & TOI-4726 \\
564 & 2064528725499724800 & 12.67 & TOI-5902 \\
565 & 1111445800000833408 & 12.69 & TOI-4160 \\
566 & 3791510443584882944 & 12.69 & CTOI-443618156.01 \\
567 & 2187713477091225088 & 12.70 & TOI-7021 \\
568 & 6357910530029108480 & 12.70 & TIC-325280301 \\
569 & 1756550162736990720 & 12.70 & TOI-7250 \\
570 & 5794847563135826176 & 12.70 & TOI-5037 \\
571 & 5521987642291748608 & 12.71 & TOI-4244 \\
572 & 566290926878456832 & 12.71 & TOI-7146 \\
573 & 1258289082581819392 & 12.72 & TIC-28170954 \\
574 & 460247011812682752 & 12.73 & TOI-6370 \\
575 & 5811752971032368128 & 12.75 & TOI-3478 \\
576 & 1115757466129413760 & 12.75 & TOI-4088 \\
577 & 6117705344316886016 & 12.76 & TOI-3246 \\
578 & 5548213262358554880 & 12.77 & TOI-3416 \\
579 & 6668895608555566208 & 12.78 & TOI-6803 \\
580 & 1968040056120846848 & 12.78 & TOI-7367 \\
581 & 2044347228237718528 & 12.79 & TOI-7242 \\
582 & 6400972284456171520 & 12.79 & TOI-3273 \\
583 & 5431056347037926784 & 12.80 & TIC 4638108 \\
584 & 2065276947465409920 & 12.81 & TOI-5204 \\
585 & 1145519527905463168 & 12.81 & TOI-4128 \\
586 & 1742041488332918400 & 12.82 & TOI-7289 \\
587 & 5306979444842652032 & 12.82 & TOI-2964 \\
588 & 5534332306009877504 & 12.82 & TOI-6475 \\
589 & 4086789788819644544 & 12.82 & TOI-7794 \\
590 & 4113348114225628800 & 12.83 & TOI-7787 \\
591 & 1812426141073281408 & 12.84 & TOI-7293 \\
592 & 5655715469129093760 & 12.84 & TOI-577 \\
593 & 5836096154165283712 & 12.84 & TIC 87433458 \\
594 & 621077460985412480 & 12.85 & CTOI-258672680.01 \\
595 & 4019074230586116608 & 12.85 & TOI-3871 \\
596 & 5418137051052682880 & 12.85 & TOI-2997 \\
597 & 5735158757648658048 & 12.85 & TOI-572 \\
598 & 1827313459827876096 & 12.86 & TOI-5858 \\
599 & 1975859950308187648 & 12.86 & TOI-6213 \\
600 & 6366443869835695872 & 12.86 & TOI-6687 \\
601 & 113814537400016768 & 12.87 & TOI-5330 \\
602 & 1002542261348598528 & 12.87 & TOI-3822 \\
603 & 2009872831419511168 & 12.88 & TOI-3955 \\
604 & 5831594964073020032 & 12.88 & TOI-5052 \\
605 & 5089893174722445312 & 12.89 & TOI-4695 \\
606 & 3126471694522474752 & 12.89 & TOI-7548 \\
607 & 5563853024976290816 & 12.90 & TOI-4788 \\
608 & 6138710002131106688 & 12.90 & TOI-7824 \\
609 & 4217243407446969344 & 12.90 & TOI-7217 \\
610 & 6128041165934839552 & 12.90 & TOI-7721 \\
611 & 6787513534299672576 & 12.90 & TIC-89358360 \\
612 & 3024850191316113664 & 12.91 & TOI-7577 \\
613 & 5809377338723427328 & 12.91 & TOI-3449 \\
614 & 1806334056396416640 & 12.91 & TOI-7208 \\
\bottomrule
\end{tabularx}
\end{minipage}}\typeout{APPENDIX BLOCK 3-1: \the\ht0 + \the\dp0}\box0\hfill\setbox0=\hbox{\begin{minipage}[t]{0.326\textwidth}
\vspace{0pt}
\centering
\begin{tabularx}{\linewidth}{@{}r@{\hspace{2.2pt}}l@{\hspace{2.2pt}}r@{\hspace{4.0pt}}>{\raggedright\arraybackslash}X@{}}
\hline\hline
\multicolumn{1}{r@{\hspace{2.2pt}}}{\#} & \multicolumn{1}{c@{\hspace{4.0pt}}}{\gaia DR4 source ID} & \multicolumn{1}{c@{\hspace{5.0pt}}}{$G$ [mag]} & Host \\
\summarycategory{Previously reported hosts (cont.)}
615 & 5305087361443213696 & 12.91 & TOI-3017 \\
616 & 5914280643619880704 & 12.92 & TOI-5063 \\
617 & 2811867126792073856 & 12.93 & TOI-6141 \\
618 & 5714126504665298176 & 12.95 & TOI-4787 \\
619 & 486260533510896640 & 12.95 & TOI-4141 \\
620 & 3498553232585634816 & 12.96 & TOI-6546 \\
621 & 6076338109120572032 & 12.98 & TIC 15442434 \\
622 & 957263174222479360 & 12.98 & TOI-6394 \\
623 & 6731376215802569856 & 12.98 & TOI-3264 \\
624 & 4198390386506846720 & 12.99 & TOI-7186 \\
625 & 893731777461926784 & 13.00 & TOI-3812 \\
626 & 5891707395050761216 & 13.00 & TOI-3167 \\
627 & 2949307897034579072 & 13.01 & TOI-2757 \\
628 & 5701554727373344640 & 13.01 & TOI-3400 \\
629 & 3155780894945820160 & 13.02 & TOI-7558 \\
630 & 1202183752996589568 & 13.03 & TOI-5754 \\
631 & 432141093729340544 & 13.03 & TOI-4000 \\
632 & 5881599241080990336 & 13.04 & TOI-3151 \\
633 & 1828407095924880128 & 13.04 & TOI-5861 \\
634 & 4300886727318582144 & 13.05 & TOI-7234 \\
635 & 2172227336856431360 & 13.05 & TOI-7290 \\
636 & 375748929038605184 & 13.05 & TOI-6197 \\
637 & 6061984878216187904 & 13.07 & TOI-4968 \\
638 & 282930940561892992 & 13.07 & TOI-6373 \\
639 & 4088536603554498048 & 13.07 & TOI-7800 \\
640 & 1130055687134948224 & 13.07 & TOI-4173 \\
641 & 1764857415467849984 & 13.08 & TOI-5928 \\
642 & 325628477465005824 & 13.08 & TOI-6323 \\
643 & 5711409886308248320 & 13.09 & TOI-4218 \\
644 & 6668794109888450304 & 13.09 & TOI-4293 \\
645 & 1982512068675148032 & 13.10 & TOI-5964 \\
646 & 5274560623672709120 & 13.11 & TOI-2222 \\
647 & 2167673194053779200 & 13.11 & TOI-5243 \\
648 & 4348540454609159040 & 13.12 & TOI-7773 \\
649 & 5797412865505271936 & 13.14 & TOI-5035 \\
650 & 2123995644386597888 & 13.14 & TOI-7019 \\
651 & 5231168530422708736 & 13.15 & TOI-6619 \\
652 & 1102264499950950016 & 13.15 & TOI-6392 \\
653 & 410227861340895488 & 13.17 & TOI-3691 \\
654 & 6161930278959723520 & 13.18 & TOI-3248 \\
655 & 5624924745508375808 & 13.18 & TOI-3404 \\
656 & 886416864041744384 & 13.18 & TOI-5451 \\
657 & 5871900552072561024 & 13.19 & TOI-6631 \\
658 & 5265850052042601600 & 13.20 & TOI-842 \\
659 & 1823847008894119680 & 13.20 & TOI-5832 \\
660 & 1784704738514248960 & 13.21 & TOI-5923 \\
661 & 4535575800631033216 & 13.21 & TOI-5768 \\
662 & 61607255708760960 & 13.21 & TOI-4535 \\
663 & 3156132395070341632 & 13.22 & TOI-6916 \\
664 & 6702183151292219904 & 13.22 & TOI-3334 \\
665 & 6773750534938711040 & 13.23 & TOI-2185 \\
666 & 2032206627049041280 & 13.24 & TOI-3510 \\
667 & 5729722462923149696 & 13.25 & TOI-3406 \\
668 & 553712101540630016 & 13.26 & TOI-4147 \\
669 & 1958936615230367104 & 13.26 & TOI-6134 \\
670 & 5367144656692497024 & 13.26 & TOI-4272 \\
671 & 304005073771255296 & 13.26 & TOI-7443 \\
672 & 3476765172730732032 & 13.27 & TOI-2535 \\
673 & 5840965586242515456 & 13.27 & TOI-3458 \\
674 & 3428182667344790144 & 13.27 & TOI-5472 \\
675 & 1695275135634984576 & 13.28 & TOI-4429 \\
676 & 4619775061049918464 & 13.28 & TOI-2487 \\
677 & 5302755469068231168 & 13.29 & TOI-2923 \\
678 & 5302912493073731712 & 13.30 & TOI-2921 \\
679 & 247553054430037760 & 13.30 & TOI-3699 \\
680 & 705868499185659904 & 13.31 & TOI-3842 \\
681 & 5229693196279365504 & 13.31 & TOI-3026 \\
682 & 4066875983966207488 & 13.31 & TOI-7797 \\
683 & 6067397705188000896 & 13.31 & TOI-3161 \\
684 & 4921156901939897856 & 13.32 & TOI-6730 \\
685 & 4764552155126091264 & 13.32 & TOI-934 \\
686 & 5800043202253431552 & 13.33 & TOI-6625 \\
687 & 529621316442095488 & 13.34 & TOI-4017 \\
688 & 329605857698382464 & 13.34 & TOI-3645 \\
689 & 2206775916340558848 & 13.34 & TOI-3927 \\
690 & 4538128591754429952 & 13.35 & TOI-7248 \\
691 & 1804622769611048704 & 13.36 & TOI-5918 \\
692 & 1959838146046295808 & 13.38 & TOI-6136 \\
693 & 2089213384322221056 & 13.39 & TOI-3576 \\
694 & 5424843625308914688 & 13.40 & TOI-2928 \\
695 & 5408411351009001728 & 13.40 & TOI-6503 \\
696 & 5351911644657915648 & 13.41 & TOI-6533 \\
697 & 3478510166405404544 & 13.42 & TOI-3119 \\
698 & 5924969271042860288 & 13.42 & TOI-5061 \\
699 & 2289840446402137088 & 13.43 & TOI-4437 \\
700 & 6097353006126482432 & 13.44 & TOI-3237 \\
701 & 5617126180115568256 & 13.44 & TOI-4799 \\
702 & 5401487730585177344 & 13.44 & TOI-2991 \\
703 & 6096684773634271616 & 13.44 & TOI-3236 \\
\bottomrule
\end{tabularx}
\end{minipage}}\typeout{APPENDIX BLOCK 3-2: \the\ht0 + \the\dp0}\box0\hfill\setbox0=\hbox{\begin{minipage}[t]{0.326\textwidth}
\vspace{0pt}
\centering
\begin{tabularx}{\linewidth}{@{}r@{\hspace{2.2pt}}l@{\hspace{2.2pt}}r@{\hspace{4.0pt}}>{\raggedright\arraybackslash}X@{}}
\hline\hline
\multicolumn{1}{r@{\hspace{2.2pt}}}{\#} & \multicolumn{1}{c@{\hspace{4.0pt}}}{\gaia DR4 source ID} & \multicolumn{1}{c@{\hspace{5.0pt}}}{$G$ [mag]} & Host \\
\summarycategory{Previously reported hosts (cont.)}
704 & 5921033466076731776 & 13.45 & TOI-3310 \\
705 & 1761329598050642432 & 13.45 & TOI-5905 \\
706 & 2950915318615837184 & 13.46 & TOI-4754 \\
707 & 4539420758433697664 & 13.47 & TOI-7198 \\
708 & 203765691047891968 & 13.47 & TOI-6987 \\
709 & 5343554188062016512 & 13.47 & TOI-3037 \\
710 & 1238155753366801280 & 13.48 & TOI-5661 \\
711 & 3480538421761299456 & 13.48 & TOI-3121 \\
712 & 4968517300154883328 & 13.49 & TOI-7705 \\
713 & 5545048318136386176 & 13.49 & TOI-4778 \\
714 & 5565890420024523776 & 13.50 & TOI-2861 \\
715 & 1954066775152646528 & 13.50 & TOI-5957 \\
716 & 6073540711016651008 & 13.51 & TOI-4936 \\
717 & 2056252873279071360 & 13.52 & TOI-3570 \\
718 & 238078700171208320 & 13.52 & TOI-7520 \\
719 & 4832095291858975744 & 13.52 & TOI-2661 \\
720 & 399425262676740864 & 13.53 & TOI-6344 \\
721 & 5609865215783605888 & 13.53 & TOI-4796 \\
722 & 925553396315666816 & 13.53 & TOI-3793 \\
723 & 2930070089987088384 & 13.54 & TIC 5045757 \\
724 & 6508105605089315200 & 13.54 & TOI-1886 \\
725 & 459319848632063360 & 13.55 & TOI-3664 \\
726 & 2192872282571328256 & 13.55 & TOI-3928 \\
727 & 5856093216975979776 & 13.56 & TOI-3224 \\
728 & 6467553309858871808 & 13.56 & TOI-4280 \\
729 & 5821599372547235200 & 13.57 & TOI-4992 \\
730 & 4558968941300384640 & 13.60 & TOI-4069 \\
731 & 4310792708625045760 & 13.61 & TOI-5838 \\
732 & 5616661434595793408 & 13.62 & TOI-6421 \\
733 & 3466277137473009408 & 13.62 & TOI-3073 \\
734 & 5555734265475443968 & 13.62 & TOI-2799 \\
735 & 371385688942395264 & 13.64 & TOI-3623 \\
736 & 1440768705252264448 & 13.64 & TOI-4055 \\
737 & 1761053934164446080 & 13.65 & TOI-5894 \\
738 & 2962397858462848 & 13.66 & CTOI-343813363.01 \\
739 & 427311798141230208 & 13.66 & TOI-6341 \\
740 & 3324695700927145600 & 13.68 & TOI-2797 \\
741 & 467491114115123456 & 13.68 & TOI-6375 \\
742 & 921950434150992384 & 13.68 & TOI-3818 \\
743 & 2091950824677731328 & 13.69 & TOI-5196 \\
744 & 1871336732842742656 & 13.69 & TOI-3558 \\
745 & 6743103916061378560 & 13.69 & TOI-6782 \\
746 & 5346038637667148288 & 13.70 & TOI-3072 \\
747 & 2866059203068680192 & 13.71 & TOI-7365 \\
748 & 2179916874503416192 & 13.73 & TOI-6119 \\
749 & 3038586424444734080 & 13.74 & TOI-4777 \\
750 & 5199068842503559168 & 13.76 & TOI-3441 \\
751 & 4290813001791805568 & 13.76 & TOI-5833 \\
752 & 1605040587165425152 & 13.76 & TOI-3901 \\
753 & 5348137193037641088 & 13.77 & TOI-6589 \\
754 & 5413173683768945024 & 13.77 & TOI-2927 \\
755 & 1957252060336151296 & 13.77 & TOI-6115 \\
756 & 6878699332129026816 & 13.80 & TOI-7813 \\
757 & 3767104206025777664 & 13.80 & TOI-3401 \\
758 & 5608352631375782400 & 13.81 & TOI-7637 \\
759 & 947367122895756288 & 13.81 & TOI-6385 \\
760 & 2047896829742540928 & 13.81 & TOI-5880 \\
761 & 379554918601847296 & 13.82 & TOI-3599 \\
762 & 6723733682285020160 & 13.83 & TOI-6756 \\
763 & 960704473820081536 & 13.83 & TOI-3710 \\
764 & 5827826353571573248 & 13.84 & TOI-3477 \\
765 & 2947615168824073984 & 13.87 & TOI-2758 \\
766 & 592933601151040384 & 13.87 & TOI-5508 \\
767 & 1651960184296418944 & 13.87 & TOI-4468 \\
768 & 6739481093964435328 & 13.87 & TOI-6795 \\
769 & 1730313822433199872 & 13.88 & TOI-7277 \\
770 & 6059764380103881344 & 13.88 & TOI-4953 \\
771 & 2109583039813060736 & 13.89 & TOI-7243 \\
772 & 2212337005634889088 & 13.90 & TOI-3929 \\
773 & 2235987191508939904 & 13.91 & TOI-3931 \\
774 & 2102562864229866240 & 13.91 & TOI-5937 \\
775 & 1789907490098271488 & 13.91 & TOI-7327 \\
776 & 4236947995850663296 & 13.93 & TOI-5848 \\
777 & 121814107263628416 & 13.94 & TOI-6293 \\
778 & 5792789316026988032 & 13.96 & TOI-3479 \\
779 & 5673943894447854592 & 13.97 & TOI-3417 \\
780 & 1042956705309349760 & 13.97 & TOI-3787 \\
781 & 980773034927503104 & 14.00 & TIC 252932222 \\
782 & 6093742381743337216 & 14.01 & TOI-3239 \\
783 & 1740025701266198784 & 14.02 & TOI-7305 \\
784 & 115780949525272192 & 14.06 & TOI-3675 \\
785 & 493629288644125568 & 14.08 & TOI-4014 \\
786 & 2274917290474349440 & 14.13 & TOI-7438 \\
787 & 5584762987359863168 & 14.13 & TOI-3393 \\
788 & 4721402508488386048 & 14.16 & TOI-6722 \\
789 & 2269796486866520704 & 14.21 & TOI-6910 \\
790 & 4671757290751410816 & 14.32 & TOI-6723 \\
791 & 2131765583823450112 & 14.36 & TOI-4439 \\
\bottomrule
\end{tabularx}
\end{minipage}}\typeout{APPENDIX BLOCK 3-3: \the\ht0 + \the\dp0}\box0}\par
}
\end{table*}
\clearpage
\section{Sources excluded from our candidate sample}
\label{app:spectroscopic_false_positives}

\begin{center}
\sbox0{{\fontsize{8}{9.2}\selectfont
\renewcommand{\arraystretch}{1.0}
\setlength{\tabcolsep}{2pt}
\begin{tabular}{@{}rl l@{\hspace{12pt}}rl l@{}}
\hline\hline
\multicolumn{1}{c}{\#} &
\multicolumn{1}{c}{\gaia DR4 source ID} &
\multicolumn{1}{l}{Reason} &
\multicolumn{1}{c}{\#} &
\multicolumn{1}{c}{\gaia DR4 source ID} &
\multicolumn{1}{l}{Reason} \\
\hline
1 & 1090946539571518592 & \gaia RVs &
44 & 5512492672181180160 & \gaia RVs \\
2 & 1137115269043325568 & Secondary eclipse\textsuperscript{a} &
45 & 551834303181377152 & Known SB \\
3 & 1758849928745507584 & \gaia RVs &
46 & 5521128820630448000 & \gaia RVs \\
4 & 1796571252117605888 & \gaia RVs &
47 & 5554519820522243712 & V-shaped eclipse\textsuperscript{a} \\
5 & 1834764540878064640 & \gaia RVs &
48 & 5585753819135317504 & Known EB \\
6 & 1835834503128421760 & \gaia RVs &
49 & 5615242068166737280 & Known SB \\
7 & 1858402838272166016 & \gaia RVs &
50 & 5653462187551231616 & Secondary eclipse\textsuperscript{a} \\
8 & 1870242173326071680 & \gaia RVs &
51 & 5700265549989891584 & Secondary eclipse\textsuperscript{b} \\
9 & 1928355039331308544 & \gaia RVs &
52 & 5732430143449249408 & \gaia RVs \\
10 & 1939475667438029568 & \gaia RVs &
53 & 5783742809228662272 & \gaia RVs \\
11 & 1946093322984580736 & \gaia RVs &
54 & 5824038398587216640 & \gaia RVs \\
12 & 2001506716172378496 & V-shaped eclipse\textsuperscript{a} &
55 & 5839907375013334144 & \gaia RVs \\
13 & 2043018124839163264 & \gaia RVs &
56 & 5846349276209786752 & \gaia RVs \\
14 & 2080927361620287616 & \gaia RVs &
57 & 5871939649115083136 & \gaia RVs \\
15 & 2092496903998348032 & Known EB &
58 & 6076592130667474560 & Secondary eclipse\textsuperscript{a} \\
16 & 2114337156290682752 & \gaia RVs &
59 & 641963195455510656 & Known SB \\
17 & 2126832075152553472 & Known EB &
60 & 915746676013458048 & \gaia RVs \\
18 & 2197495930821822848 & Secondary eclipse\textsuperscript{a} &
61 & 988866230781262336 & \gaia RVs \\
19 & 232046298349596544 & \gaia RVs &
62 & 1826254664498746624 & \gaia RVs \\
20 & 2919051402923769728 & \gaia RVs &
63 & 1907505000333871104 & \gaia RVs \\
21 & 2937994579521767552 & \gaia RVs &
64 & 1976177090695079808 & \gaia RVs \\
22 & 3065365025838334080 & Secondary eclipse\textsuperscript{a} &
65 & 2077494651956215424 & Odd--even depths\textsuperscript{a} \\
23 & 3099163807117757312 & \gaia RVs &
66 & 2081921904248304128 & Secondary eclipse\textsuperscript{a} \\
24 & 3384326958147423104 & \gaia RVs &
67 & 2278490222226581504 & Inconsistent photometry \\
25 & 3546690504485518848 & Known SB &
68 & 2911916568889116800 & Secondary eclipse\textsuperscript{a} \\
26 & 4297015995401523072 & Known SB &
69 & 2931066178799941888 & \gaia RVs \\
27 & 435124687248862592 & \gaia RVs &
70 & 3034539225227504768 & Additional dips\textsuperscript{a} \\
28 & 4445901517752872832 & \gaia RVs &
71 & 411975741239131264 & \gaia RVs \\
29 & 4503888768896584960 & \gaia RVs &
72 & 4510387397995890432 & \gaia RVs \\
30 & 4530946925401180928 & Known SB &
73 & 4759044598303346816 & Secondary eclipse\textsuperscript{a} \\
31 & 4536078311806524032 & \gaia RVs &
74 & 4808547394924678784 & Known EB \\
32 & 458650181638441344 & \gaia RVs &
75 & 491074569076092928 & \gaia RVs \\
33 & 464295963381811200 & \gaia RVs &
76 & 5210644054243209472 & Odd--even depths\textsuperscript{a} \\
34 & 465412654879393280 & \gaia RVs &
77 & 5391265502266355328 & \gaia RVs \\
35 & 471165407098207744 & \gaia RVs &
78 & 5426069546414402816 & \gaia RVs \\
36 & 4716738242723971840 & Known EB &
79 & 5442882144348901632 & \gaia RVs \\
37 & 4818870778317785216 & \gaia RVs &
80 & 5603802405585586688 & Additional dips\textsuperscript{a} \\
38 & 4819708365660085760 & Known SB &
81 & 5614869299362677632 & \gaia RVs \\
39 & 511624617501367680 & Secondary eclipse\textsuperscript{a} &
82 & 5779142864896576000 & Secondary eclipse\textsuperscript{a} \\
40 & 5250561549021703808 & \gaia RVs &
83 & 6024530113335401344 & \gaia RVs \\
41 & 5357725617321240064 & \gaia RVs &
84 & 6061503051568617472 & \gaia RVs \\
42 & 542172589568412416 & \gaia RVs &
85 & 6418630681717843968 & \gaia RVs \\
43 & 550219949531345792 & \gaia RVs &
86 & 6520882033288123520 & Inconsistent photometry \\
\hline
\end{tabular}}
}
\typeout{COMPACT REJECTION TABLE WIDTH: \the\wd0}
\begin{minipage}{\wd0}
\captionof{table}{86 sources excluded from the 448-source new-candidate group.}
\label{tab:false_positives}
\vspace{3pt}
\centering\usebox0
\par\smallskip
{\footnotesize\raggedright
\textit{Notes.} Exclusion reasons are based on RV, photometric, or published evidence (Sect.~\ref{subsec:new_candidate_population}).
``\gaia RVs'' denotes RV evidence for a stellar-mass companion.
EB and SB denote eclipsing and spectroscopic binaries, respectively; ``Known'' indicates a published classification.
``Odd--even depths'' means unequal alternating eclipse depths; ``Additional dips'' means a second recurring dip sequence.
``Inconsistent photometry'' indicates a weak chromatic or baseline-sensitive signal.
Photometric data: \textsuperscript{a} TESS; \textsuperscript{b} \gaia.\par}
\end{minipage}
\end{center}
\end{appendix}

\end{document}